\pdfoutput=1
\documentclass[11pt]{article}

\usepackage[margin=1in]{geometry}
\usepackage{amsmath,amssymb,amsthm}
\usepackage{booktabs}
\usepackage{graphicx}
\graphicspath{{Output/}}
\usepackage{float}
\usepackage{enumitem}
\usepackage[expansion=false]{microtype}
\usepackage[authoryear,round]{natbib}
\usepackage{xcolor}
\usepackage[colorlinks=true,citecolor=blue,linkcolor=blue!60!black,urlcolor=blue]{hyperref}
\usepackage[skip=10pt,font=small,labelfont=bf,labelsep=period,width=0.85\textwidth,justification=centering]{caption}

\newcommand{\tablegap}{\vspace{6pt}}
\newcommand{\replication}[1]{\footnote{Replication package: \texttt{#1}.}}
\let\oldtable\table
\let\endoldtable\endtable
\renewenvironment{table}{\tablegap\oldtable}{\endoldtable\tablegap}
\let\oldfigure\figure
\let\endoldfigure\endfigure
\renewenvironment{figure}{\tablegap\oldfigure}{\endoldfigure\tablegap}

\newtheorem{theorem}{Theorem}[section]
\newtheorem{lemma}[theorem]{Lemma}
\newtheorem{proposition}[theorem]{Proposition}
\newtheorem{corollary}[theorem]{Corollary}
\newtheorem{assumption}[theorem]{Assumption}
\theoremstyle{definition}
\newtheorem{definition}[theorem]{Definition}
\newtheorem{example}[theorem]{Example}
\theoremstyle{remark}
\newtheorem{remark}[theorem]{Remark}
\theoremstyle{plain}

\makeatletter
\renewenvironment{proof}[1][\proofname]{\par\vspace{4pt}\pushQED{\qed}%
  \normalfont \topsep6\p@\@plus6\p@\relax
  \trivlist
  \item[\hskip\labelsep
        \bfseries\itshape #1\@addpunct{.}]\ignorespaces
}{%
  \popQED\endtrivlist\@endpefalse
}
\makeatother

\title{\textbf{What Staggered Difference-in-Differences\\Summaries Estimate}\\[6pt]
\large Aggregation, Binning, and Composition}
\author{Subhendu Bhowal}
\date{}

\begin{document}
\maketitle

\begin{abstract}
Heterogeneity-robust difference-in-differences estimators for staggered adoption
\citep{CallawaySantAnna2021,SunAbraham2021,BorusyakJaravelSpiess2024,Wooldridge2025} estimate one treatment effect for each
treated cohort-by-treatment period cell. Applied work reports summaries of these cell estimates: an event-study path, an overall
effect, or short-run and long-run bins estimated inside the regression. We ask two questions. What does each summary estimate
when treatment effects are heterogeneous? How can a researcher tell from the data whether a summary describes the treated
cohorts that it averages? Every summary is either a weighted average of the cell estimates or a restricted least-squares
coefficient. Two results follow. First, each step of an event-study path splits exactly into dynamics and composition.
Dynamics is the change in the treatment effects of the cohorts that stay in the average. Composition is the change that
arises when a cohort leaves the average. A path
can move although no treatment effect changes. Second, a bin imposed inside the regression moves the estimates of cohorts that
the bin does not restrict. This leakage passes through the period effects, which all cohorts share. The leakage is bounded by
the misfit of the bin, its distance from the cell estimates, times the size of the binned cohorts relative to the never-treated
group. Leakage therefore vanishes as the never-treated group grows. The bias of the event-study regression coefficients does
not vanish. Each summary describes every treated cohort only under a restriction
that can be tested. When few states adopt, we test this restriction at the level of assignment. Applied work should report the cell
estimates, summaries as pre-specified averages of them, and, for each summary, the test of the restriction that it requires.
\end{abstract}

\medskip
\noindent\textbf{JEL classification:} C12, C18, C23.\\
\textbf{Keywords:} difference-in-differences, staggered adoption,
two-way fixed effects, event-study aggregation, treatment effect
heterogeneity, aggregation bias.

\medskip
\noindent\textbf{Replication.} Every number, table, and figure below is
generated by a script in the single accompanying folder
\texttt{Bhowal\_\allowbreak What\_\allowbreak DiD\_\allowbreak Summaries\_\allowbreak Estimate\_\allowbreak Replication/}. A script cited
by name (for example, \texttt{1\_running\_example.py}) is a file in that folder,
and its README indexes every script against the results it produces.

\clearpage
{\small\tableofcontents}
\clearpage

\section{Introduction}
\label{sec:intro}

Recent difference-in-differences estimators for staggered adoption deliver one treatment effect for each treated
cohort-by-treatment period cell. Applied work rarely reports these cell estimates. It reports summaries: an event-study path,
an overall treatment effect, or short-run and long-run treatment effects estimated inside the regression as bins of treatment
periods. This paper asks two questions. What does each summary estimate when the treatment effects are heterogeneous across
treated cohorts and treatment periods? How can a researcher tell from the data whether a summary describes the treated cohorts
that it averages?

The questions arise from the answer the literature gave to an earlier problem. With heterogeneous treatment effects, the
two-way fixed-effects (TWFE) regression on a single treatment dummy is not, in general, a nonnegatively weighted average of
the treatment effects \citep{GoodmanBacon2021,deChaisemartinDHaultfoeuille2020}. Throughout, a \emph{treated cohort} is the
set of units first treated in the same period. Its \emph{treatment periods} are the periods from adoption on. A \emph{cell} is
a treated cohort-by-treatment period pair. The estimators that replaced the TWFE regression target the average treatment
effect in each cell \citep{CallawaySantAnna2021,SunAbraham2021,
BorusyakJaravelSpiess2024,gardner2022,deChaisemartinDHaultfoeuille2026}. In a balanced panel without covariates, they form two
classes, and the estimators within a class give identical estimates \citep{Wooldridge2025}. The first class contains the
extended TWFE (ETWFE) regression, with one dummy per cell, and the imputation estimator of \citet{BorusyakJaravelSpiess2024}.
The second class contains ETWFE with leads, which is the regression of \citet{SunAbraham2021}, and the never-treated estimator
of \citet{CallawaySantAnna2021}.

These estimators handle heterogeneity at the level of the cells. The heterogeneity matters again when the cells are condensed
for reporting, and two cases have been studied. First, the set of treated cohorts in an event-study average changes with the
time since adoption. \citet{CallawaySantAnna2021} therefore propose a balanced event study, which holds this set fixed. Second,
the event-study regression has one coefficient for each time since adoption, common to all treated cohorts.
\citet{SunAbraham2021} show that each coefficient is contaminated by the treatment effects at other times since adoption.

We study all such summaries in one framework. Every summary is of one of two types. The first is a weighted average of the cell
estimates. The second is a coefficient of the same regression under a linear restriction on the cells, such as equal treatment
effects within a bin. Both types are linear in the cell estimates, so each result holds in every sample, for conditional means
and for probability limits. For each summary there is a linear restriction on the cells under which it describes every treated
cohort that it averages, and this restriction can be tested.

Our first result concerns the event-study path. As the time since adoption grows, treated cohorts leave the average. We call
the cohorts that remain the \emph{stayers}. We decompose each step of the path exactly into two terms. The \emph{dynamics
term} is the change in the stayers' treatment effects. The \emph{composition term} comes from the treated cohort that leaves
the average. The composition term is zero if the treatment effect of the leaving cohort equals the stayers' average, and this hypothesis can be
tested. The composition term can account for the entire movement of a path. Suppose that two treated cohorts have equal size,
and that their treatment effects are one and minus one in every treatment period. The path is zero while it averages both
cohorts. When the second cohort leaves, the path jumps to one, although no treatment effect changes.

Our second result concerns bins. Binning inside the regression is restricted least squares, and the bias of restricted least-squares estimates is classical
\citep{TheilGoldberger1961,Greene2018}. But the classical formula does not show which coefficients a bin moves, or by how much.
We show that a bin also moves the estimates of treated cohorts that it does not restrict, and we call this movement
\emph{leakage}. Leakage passes through the period effects, which are common to all cohorts. The period effects adjust to reduce the
\emph{misfit} of the bin, its distance from the cell estimates, and the estimates of the other cohorts move with them. The
period effects move by at most $n_R/n_U$ times the misfit, where $n_R$ is the size of the binned treated cohorts and $n_U$ the
size of the never-treated group. If the binned treated cohort is the last to adopt, the leakage has an exact form. From that
adoption on, the estimate of every other treated cohort shifts by $-n_R/(n_R+n_U)$ times the misfit in the same period. Every shift can be computed
from the cell estimates, with a standard error. Two-stage difference-in-differences \citep{gardner2022} has no leakage, because
it takes the period effects from the untreated observations. For cohort-specific bins, leakage is the only difference between
the binned regression and two-stage difference-in-differences.

Our third result concerns the size of the never-treated group. A larger never-treated group removes leakage, and it removes the
negative weights of the TWFE regression with a single dummy. But the contamination of the event-study regression
survives a never-treated group of any size.

Our fourth result concerns tests of the restrictions behind the summaries when states adopt a policy and some treated cohorts are
single states, as four of ten are in the divorce-law panel below. The usual tests then fail. The $F$ test requires serially uncorrelated errors.
The Wald test clustered by county omits shocks common to a state. The Wald test clustered by state omits the noise of a
one-state cohort. We therefore test the restrictions at the level of assignment, with a covariance matrix of the states' mean
errors pooled across treated cohorts. In leading cases, this is Hotelling's test of a linear hypothesis in a multivariate
analysis of variance, which is exact under any serial correlation and with one state per treated cohort. \citet{DonaldLang2007}
use its scalar version for difference-in-differences with few groups.

Exactness depends on the source of a state's noise. The \emph{pooled} version of the test is exact if the noise is a state-wide
shock. The \emph{size-weighted} version is exact if the noise comes from independent errors of the state's units. If both
sources are present, the \emph{scaled} version estimates the share of the state-wide shock from the data. The scaled version is not exact, and
we study its size by simulation. In a design calibrated to a county minimum-wage panel, the scaled version rejects a true
restriction in 4.5 to 5.7 percent of samples, whatever the share. The $F$ test rejects in up to 22 percent, and the Wald test
clustered by county in up to 42 percent. All three versions assume that a single-state cohort has the same covariance matrix as
the other states, up to the effect of its size, and a placebo check probes this assumption. If the covariance matrix of that
state is in fact twice as large, the three versions reject a true restriction on its path in 15 to 27 percent of samples.

We apply the results to the study of unilateral divorce laws by \citet{Wolfers2006}, whose headline results are two-year bins
estimated inside the regression. About two thirds of a typical state's noise is a state-wide shock. With the scaled version, we
do not reject equal treatment effects within any published bin at the 5 percent level. We reject that the event-study path is
flat over the first twelve years, in which its composition terms are zero. We do not reject that the first and last published
bins are equal. With state and year effects, the bins differ from the post-hoc averages of their cells by at most 0.05 divorces
per 1,000 people. With state linear trends, the author's second specification, the bins lie above these averages by 0.16 in the
first two years and by up to 1.09 later. In that specification, the binning restriction, together with the trends, shapes the reported
path. A second application, to the study of community health centers by \citet{BaileyGoodmanBacon2015}, yields an event-study
path whose end is mostly composition (Appendix~\ref{sec:applications}).

Applied work should therefore report three items (Table~\ref{tab:restrictions}): the cell estimates; any summary as a
pre-specified average of them, together with the composition terms of an event-study path; and the test of the restriction
under which the summary describes each treated cohort. \citet[Sect.~7]{Wooldridge2025} recommends aggregating rather than
restricting in the regression. Our results give the bias that each restriction causes in the reported estimates, and the part of a reported path that is due to
composition.

\subsection{Related literature and contribution}\label{sec:lit}

The paper relates to three strands of work. The first is on aggregation. It includes the surveys of \citet{RothEtAl2023},
\citet{Miller2023} and \citet{BakerLarckerWang2022}, the analysis of event-study plots, normalizations and binned endpoints by
\citet{FreyaldenhovenEtAl2025}, the trimmed aggregate of \citet{WingFreedmanHollingsworth2024}, and the local projections with
clean controls of \citet{DubeEtAl2025}. These papers propose how to construct, normalize or display aggregates. We take a given
average and decompose what it reports into dynamics and composition. We also test the composition.

The second strand is on restricted estimation. \citet[Theorem~1]{BorusyakJaravelSpiess2024} show that least squares under
known linear restrictions on the treatment effects is efficient. They caution against unjustified restrictions, including
binned lags. \citet{RothSantAnna2023} study efficient estimation under staggered adoption. We give the bias of such
restrictions in closed form. The tools are classical: restricted least squares \citep{TheilGoldberger1961,Rao1973,Greene2018},
mean-squared-error criteria for imposing a restriction \citep{ToroVizcarrondoWallace1968,Wallace1972}, and pre-test
estimation \citep{JudgeBock1978,LeebPoetscher2005,Roth2022}. Work on parallel trends in event-study specifications
\citep{MarcusSantAnna2021,RambachanRoth2023} is also related. We do not pursue shrinkage or adaptive estimators
\citep{Hansen2016,ArmstrongKlineSun2025}.

The third strand is on inference with few treated clusters
\citep{ConleyTaber2011,FermanPinto2019,MacKinnonWebb2020,Hagemann2025}. Our tests operate at the level of assignment, in the
spirit of design-based analysis \citep{AtheyImbens2022}. They rely on the Wishart approximations of \citet{NelvanderMerwe1986}
and \citet{PustejovskyTipton2018}. Their target is a restriction across treated cohorts, not a single treatment effect.

Section~\ref{sec:setup} sets out the model, the estimators and a running example, which Sections~\ref{sec:aggregation}
to~\ref{sec:what-to-report} use for aggregation, coarsening, and reporting and testing. Section~\ref{sec:app-divorce} presents
the application, and Section~\ref{sec:conclusion} concludes. Appendix~\ref{app:proofs} contains the proofs,
Appendix~\ref{sec:applications} the second application, and the Supplementary Appendix further examples and simulations.

\section{Setup and the two classes of estimators}
\label{sec:setup}

This section sets out the model, the estimators and their two classes,
and the running example.

\subsection{Notation}
\label{sec:notation}

\paragraph{Units, periods, and treated cohorts.} The data form a balanced panel:
units $i=1,\dots,N$ are observed in periods $t=1,\dots,T$. Treatment
is absorbing: a unit that adopts the policy stays treated. Unit $i$ is first treated in period $G_i$, its
\emph{adoption period}; never-treated units have $G_i=\infty$ and form the
group $U$. The units with the same adoption period $g$ form the
\emph{treated cohort} $g$, and we write $i\in g$ when $G_i=g$. The
periods $s\ge g$ are treated cohort $g$'s
\emph{treatment periods} and the periods $t<g$ its \emph{pre-treatment
periods}. A \emph{cell} $(g,s)$ is a treated cohort-by-treatment period
pair, and the \emph{relative period} $e=s-g$ counts the periods since
adoption, with $e=0$ in the adoption period. We write $n_g$ for the size
of treated cohort $g$, $n_U$ for the number of never-treated units, and
$K$ for the number of treated cohorts. In the examples we name the treated cohorts, such as $k$
and $\ell$. An inequality such as $g<h$ compares adoption periods, so
cohort $g$ adopts before cohort $h$.

\paragraph{Potential outcomes and treatment effects.} Let $y_{it}(g)$ be
unit $i$'s potential outcome in period $t$ if first treated in period
$g$, with $y_{it}(\infty)$ the untreated outcome and $y_{it}=y_{it}(G_i)$.
The \emph{treatment effect} of cohort $g$ in period $t$ is
\begin{equation}
\tau(g,t)=y_{it}(g)-y_{it}(\infty),\qquad i\in g,
\label{eq:tau-def}
\end{equation}
which \eqref{eq:outcome} below takes to be the same for every unit of the
cohort. Otherwise $\tau(g,t)$ is its average over the cohort, the
group-time average treatment effect $ATT(g,t)$ of Callaway and
Sant'Anna. We assume no anticipation, $\tau(g,t)=0$ for $t<g$. The
\emph{cohort average} $\bar\tau_g$ is the simple mean of treated cohort
$g$'s treatment effects over its treatment periods,
\begin{equation}
\bar\tau_g=\frac{1}{T-g+1}\sum_{t=g}^{T}\tau(g,t).
\label{eq:cohort-average}
\end{equation}

\begin{definition}[Unit and period fixed effects]
\label{def:fe}
Untreated outcomes follow
\begin{equation}
y_{it}(\infty)=c_i+f_t+u_{it},
\label{eq:untreated}
\end{equation}
with unit effects $c_i$, period effects $f_t$ and errors $u_{it}$. This is
equation~(2.1) of \citet{Wooldridge2025} without covariates. Every
regression we consider removes the unit effects with unit dummies, so
they may be fixed or random and depend on the cohort in any way.
\end{definition}

\paragraph{Cell indicators.} For a cell $(g,s)$, the \emph{cell
indicator} is
\[
\mathbf{1}_{it}(g,s)=\begin{cases}
1 & \text{if } G_i=g \text{ and } t=s,\\
0 & \text{otherwise.}
\end{cases}
\]
A treated observation has exactly one cell indicator equal to one, an
untreated observation none, and by \eqref{eq:tau-def}
and~\eqref{eq:untreated}
\begin{equation}
y_{it}=\sum_g\sum_{s\ge g}\tau(g,s)\,\mathbf{1}_{it}(g,s)+c_i+f_t+u_{it}.
\label{eq:outcome}
\end{equation}
We write the period of a cell as $s$, to keep it apart from the period
$t$ of the observation, and we normalize $f_1\equiv0$. Extended TWFE
(Section~\ref{sec:estimators}) estimates \eqref{eq:outcome} as it stands,
with one coefficient per cell. Coarsening (Section~\ref{sec:coarsening})
estimates it under linear restrictions on the cell effects. The single
treatment dummy of the TWFE literature appears only in restrictive TWFE,
which forces all cell effects to be equal.
\citet[p.~2558]{Wooldridge2025} notes that the dummy is redundant once
the cell indicators are included.

\paragraph{Estimates.} A hat marks an estimate from extended TWFE, the
reference estimator: $\hat\tau(g,t)$, $\hat c_i$ and $\hat f_t$. Another
estimator's estimate of the same cell carries its label as a subscript,
as in $\hat\tau_{CALSA}(g,t)$. A tilde marks an estimate from a
regression that restricts the cell effects: $\tilde\tau$ of restrictive
TWFE, and $\tilde\tau(g,t)$, $\tilde c_i$ and $\tilde f_t$ of the
coarsened regressions.

\paragraph{Matrix form.} The outcomes are stacked into $y$ unit by unit,
in calendar order within each unit. With $g_1<\dots<g_K$ the treated
cohorts, the \emph{vector of cell effects} stacks the treatment effects
cohort by cohort, in calendar order within each:
\begin{equation}
\boldsymbol\tau=\big(\underbrace{\tau(g_1,g_1),\dots,\tau(g_1,T)}_{\text{cohort }g_1},\
\underbrace{\tau(g_2,g_2),\dots,\tau(g_2,T)}_{\text{cohort }g_2},\ \dots,\
\underbrace{\tau(g_K,g_K),\dots,\tau(g_K,T)}_{\text{cohort }g_K}\big)'.
\label{eq:tau-vector}
\end{equation}
It has $\sum_g(T-g+1)$ entries, one per cell. The columns of $X$ hold
the cell indicators, so that $X\boldsymbol\tau$ stacks the first term of
\eqref{eq:outcome}, and
\[
M:=M_N\otimes M_T,\qquad M_N:=I_N-\boldsymbol\iota_N\boldsymbol\iota_N'/N,\qquad M_T:=I_T-\boldsymbol\iota\boldsymbol\iota'/T,
\]
with $\boldsymbol\iota_N$ and $\boldsymbol\iota$ the vectors of ones of lengths $N$ and $T$. $M_N$ demeans across units
and $M_T$ over periods. In $I_N\otimes M_T$, each unit's $T$-vector is demeaned over periods, which removes the unit effects.
In $M_N\otimes I_T$, each period is demeaned across units, which removes the period effects. Both are needed. Their
product $M$ is the $NT\times NT$ orthogonal projection onto the complement of the unit and period dummies, the two-way
within transformation. It maps $y_{it}$ to $y_{it}-\bar y_{i\cdot}-\bar y_{\cdot t}+\bar y_{\cdot\cdot}$. By the
Frisch--Waugh--Lovell theorem \citep{FrischWaugh1933}, extended TWFE
estimates the cell effects by
$\hat{\boldsymbol\tau}=(X'MX)^{-1}X'My$, a vector ordered as in
\eqref{eq:tau-vector}. It estimates the unit and period effects by
the two-way fixed-effects fit of $y-X\hat{\boldsymbol\tau}$. $X'MX$ is invertible under Assumption~\ref{ass:rank} below, and
$\sigma^2(X'MX)^{-1}$ is the covariance matrix of
$\hat{\boldsymbol\tau}$ when $\mathrm{E}[u\mid X]=0$ and
$\mathrm{Var}(u\mid X)=\sigma^2I$. Weighted sums of the cell effects are
written $\omega'\boldsymbol\tau$ (Section~\ref{sec:aggregation}) and
linear restrictions $R\boldsymbol\tau=0$ (Section~\ref{sec:rls}), with
$\omega$ and the columns of $R$ ordered as $\boldsymbol\tau$.

\begin{assumption}[Identification of the saturated model]
\label{ass:rank}
The regressors of the outcome equation \eqref{eq:outcome} are linearly independent. They are one
dummy per unit, one dummy per period except $t=1$ (the normalization
$f_1\equiv0$ above), and one cell indicator per cell. Equivalently, $X'MX$ is invertible.
\end{assumption}

Appendix~\ref{app:rank} shows that this assumption holds if and only if
at least one unit is never treated and every treated cohort adopts in period~$2$
or later. It holds for every panel used in this paper.

\paragraph{Conditioning and sampling.} In a balanced panel, conditioning
on $X$ is conditioning on the treated cohorts. Our finite-sample
statements assume
$\mathrm{E}[u_{it}\mid X]=0$, which combines no anticipation with
parallel trends for every pair of treated cohorts in every period, as in
\citet[Sect.~4]{Wooldridge2025}. Proposition~\ref{prop:two-classes}(iii)
below states the weaker condition that the never-treated class of
estimators needs. Statements about probability limits use the following
assumption.

\begin{assumption}[Sampling]
\label{ass:asymp}
(a) The vectors $(G_i,c_i,u_{i1},\dots,u_{iT})$ are independent and
identically distributed across units, and $y_{it}$ follows
\eqref{eq:outcome}. (b) $\pi_g\equiv\Pr(G_i=g)>0$ for every treated
cohort $g$, and $\pi_U\equiv\Pr(G_i=\infty)>0$. (c)
$\mathrm{E}[u_{it}\mid G_i]=0$ for every $t$. (d)
$\mathrm{E}[u_{it}^4\mid G_i]<\infty$ for every $t$. The errors of a unit
may be heteroskedastic and correlated over time. Limits are taken as
$N\to\infty$ with $T$ fixed, and standard errors are clustered by unit.
\end{assumption}

Under part~(a), part~(c) is the finite-sample condition above.
Appendix~\ref{sec:asymptotics} shows that the saturated estimates are then
consistent and asymptotically normal, with the cluster-robust sandwich
variance \citep[ch.~10]{Wooldridge2010}, and states the small-sample
factor applied to clustered standard errors.

\subsection{The estimators}
\label{sec:estimators}

We state five specifications in our notation, each with its label.

\paragraph{Restrictive TWFE (RTWFE).} \citet{GoodmanBacon2021},
\citet{CallawaySantAnna2021} and \citet{deChaisemartinDHaultfoeuille2023}
use the term ``two-way fixed effects'' for the regression with a single
coefficient on treatment status:
\begin{equation}
y_{it} = \tau\, w_{it} + c_i + f_t + u_{it},
\label{eq:restrictive}
\end{equation}
with estimate $\tilde\tau$. This is \eqref{eq:outcome} with every $\tau(g,s)$
equal to a common $\tau$, so that the cell indicators collapse into the
treatment dummy $w_{it}=\sum_g\sum_{s\ge g}\mathbf{1}_{it}(g,s)$.
We write every specification with the error term of \eqref{eq:outcome}.
When a restriction on the treatment effects is false, the error also contains the differences between the treatment effects that the restriction ignores. \citet[Theorem~1]{GoodmanBacon2021} writes $\tilde\tau$
as a weighted average of comparisons of two groups over two periods, some
of which use cohorts that are already treated as the comparison group.

\paragraph{Extended TWFE (ETWFE).} \citet[eq.~5.9]{Wooldridge2025} gives
every cell its own coefficient:
\begin{equation}
y_{it} = \sum_{g}\ \sum_{s\ge g} \tau(g,s)\,\mathbf{1}_{it}(g,s) + c_i + f_t + u_{it},
\label{eq:etwfe}
\end{equation}
with estimates $\hat\tau(g,s)$. ETWFE imposes no restriction on the
treatment effects, and we also call it the \emph{saturated} regression.

\paragraph{Callaway and Sant'Anna (CALSA).} With the never-treated group
as the comparison group, the group-time estimate of
\citet[Sec.~3]{CallawaySantAnna2021} is
\begin{equation}
\hat\tau_{CALSA}(g,t) = \big(\bar y_{g,t}-\bar y_{g,g-1}\big) - \big(\bar y_{U,t}-\bar y_{U,g-1}\big),
\label{eq:cs-att}
\end{equation}
where $\bar y_{g,t}$ and $\bar y_{U,t}$ are the mean outcomes of cohort
$g$ and of the never-treated units in period $t$. Both differences use
the base period $g-1$, ``the most recent time
period when untreated potential outcomes are observed for units in group
$g$'' \citep[p.~10]{CallawaySantAnna2021}, so $\hat\tau_{CALSA}(g,t)$ is
a long difference. In pre-treatment periods we compute the same long
difference against $g-1$ (the ``universal'' base period). The default of
their software uses short differences there (the ``varying'' base
period).

\paragraph{Sun and Abraham (SUNAB).} \citet{SunAbraham2021} index the periods by
the relative period $e=t-g$. Step~1 of their estimator
\citep[eq.~26]{SunAbraham2021} regresses the outcome on unit and period
effects and on an indicator for every treated cohort and every relative
period, including the leads ($e<0$). It leaves out a reference period,
usually $e=-1$, and the indicators of the comparison group, the
never-treated or the last-treated cohort. We use the never-treated group
and write $\hat\tau_{SUNAB}(g,s)$ for the coefficient on cell $(g,s)$. Step~3 of their
estimator \citep[eq.~27]{SunAbraham2021} averages the estimates of the
treated cohorts observed at relative period $e$, each weighted by its share:
\begin{equation}
\hat\tau^{IW}_{SUNAB}(e) = \sum_{g} \hat\tau_{SUNAB}(g,g+e)\,\widehat{\Pr}(G_i=g\mid G_i\le T-e).
\label{eq:sa-iw}
\end{equation}
The same regression without the leads is extended TWFE, with the cells
indexed by relative period instead of calendar period.

\paragraph{Borusyak, Jaravel, and Spiess (BJS).} The imputation estimator
of \citet[Sec.~2]{BorusyakJaravelSpiess2024} estimates $c_i$ and $f_t$
from the untreated observations, imputes
$\hat y_{it}(\infty)=\hat c_i+\hat f_t$ for every treated observation,
and takes
\begin{equation}
\hat\tau_{BJS,it} = y_{it} - \hat y_{it}(\infty)
\label{eq:bjs}
\end{equation}
averaged over the units of a cell, as the cell estimate
$\hat\tau_{BJS}(g,s)$.

\subsection{Two classes of estimators}
\label{sec:equivalence}

In a balanced panel without covariates, the estimators of
Section~\ref{sec:estimators} other than RTWFE estimate the
same cell effects. They differ only in their comparisons and base
periods.

\begin{proposition}[Two classes of estimators]
\label{prop:two-classes}
Let the panel be balanced, with no covariates and a never-treated group.
In every sample:
\begin{enumerate}[label=(\roman*),leftmargin=*]
\item ETWFE and BJS averaged over the units
of each cell give the same estimates, $\hat\tau_{BJS}(g,s)=\hat\tau(g,s)$.
\item The SUNAB regression, with an indicator for every relative
period except $e=-1$ and the never-treated units as the only units without
indicators, gives the CALSA estimates,
$\hat\tau_{SUNAB}(g,s)=\hat\tau_{CALSA}(g,s)$. Its coefficients on the
leads are the long differences \eqref{eq:cs-att} at the periods $t<g-1$.
\item Each of these estimates is linear in the outcomes and equals
$\tau(g,s)$ when the outcomes follow \eqref{eq:outcome} without error.
Those in~(i) are unbiased for $\tau(g,s)$ when $\mathrm{E}[u_{it}\mid X]=0$
for every $i$ and $t$. Those in~(ii) are unbiased under the weaker
condition that, for $t\ge g$, the mean of $u_{it}-u_{i,g-1}$ given $X$ is
the same for the units of cohort $g$ as for the never-treated units.
This condition is parallel trends between each treated cohort and the never-treated group
from period $g-1$ on. Under either condition, for any weights $\omega$, a
summary $\omega'\hat{\boldsymbol\tau}$ has expectation
$\omega'\boldsymbol\tau$ whichever estimator of its class supplies
$\hat{\boldsymbol\tau}$.
\end{enumerate}
\end{proposition}

Part~(i) is Proposition~5.2 of \citet{Wooldridge2025}. Part~(ii) is shown
in his Section~6 (see also \citet{RothEtAl2023}). There the regression with leads, which he identifies as
the TWFE estimator of \citet{SunAbraham2021}, reproduces the CALSA regression estimates with never-treated controls. Appendix~\ref{app:proof-two-classes} gives a short
proof in the present notation.

The first class, ETWFE and BJS, compares each treated observation with every untreated
observation, including the pre-treatment periods of later treated cohorts. The
second class, CALSA and the SUNAB regression, compares each treated cohort with the never-treated
units only, from period $g-1$ on. The second class therefore needs parallel trends only between
each treated cohort and the never-treated group. The first
class is least squares on \eqref{eq:outcome} and so the more precise
under spherical errors. The second class can be the more precise under strong
positive serial correlation \citep[Sect.~6]{Wooldridge2025}. The two
classes do not exhaust the literature. The not-yet-treated and doubly robust versions of CALSA, and the estimators of
\citet{deChaisemartinDHaultfoeuille2020,deChaisemartinDHaultfoeuille2026},
fall outside both of them.

The rest of the paper relies on part~(iii): every estimate is linear in
the outcomes. The summaries studied below are either weighted sums
$\omega'\hat{\boldsymbol\tau}$ of the cell estimates
(Section~\ref{sec:aggregation}) or coefficients of regressions that
restrict the cells (Section~\ref{sec:coarsening}). The properties of a
post-hoc summary are properties of its estimand $\omega'\boldsymbol\tau$,
so they hold for any unbiased or consistent estimator of the cells, in either class or outside both, and so for the aggregate
\eqref{eq:sa-iw} of SUNAB.

\subsection{Running example}
\label{sec:running-setup}

\begin{figure}[htbp]
\centering
\includegraphics{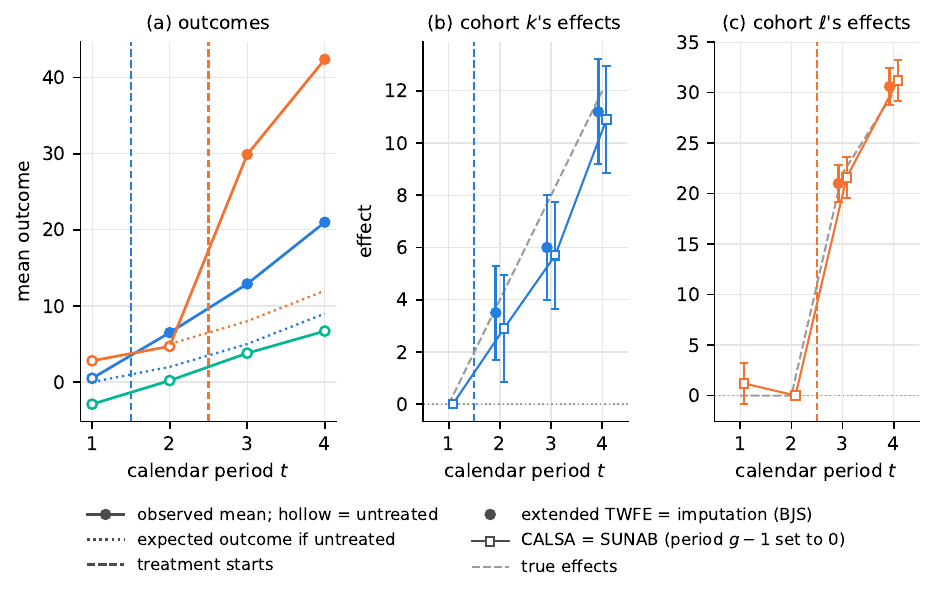}
\caption{The running example in calendar time.
Panel~(a): mean outcome of each group by period. Hollow markers are
untreated and filled markers treated observations, and dotted lines are
the treated cohorts' expected untreated outcomes $\bar c_g+f_t$. Panels~(b)
and~(c): each cohort's treatment effects by period. Filled circles: ETWFE
($=$ BJS, Proposition~\ref{prop:two-classes}(i)). Hollow squares,
joined by a line: the SUNAB regression ($=$ CALSA, Proposition~\ref{prop:two-classes}(ii)), whose pre-treatment
values are long differences against period $g-1$, set to zero. ETWFE sets the leads to zero and so has none. Dashed lines: true treatment effects.
Dashed vertical line: adoption period. Bars: $95\%$ confidence intervals.
The pre-treatment estimates are close to zero. In the treatment periods
each treated cohort's treatment effect rises, and cohort $\ell$'s exceed cohort
$k$'s.\newline Source: \texttt{1\_running\_example.py}.}
\label{fig:running-calendar}
\end{figure}

Each section ends by applying its results to one small noisy panel. Three
groups are observed over $T=4$ periods: cohort $k$, which adopts in
period $2$; cohort $\ell$, which adopts in period $3$; and a
never-treated group $U$. Each group has
three units, so that $N=9$. The cell effects are
\[
\boldsymbol\tau=\big(\tau(k,2),\tau(k,3),\tau(k,4),\tau(\ell,3),\tau(\ell,4)\big)'=(4,\ 8,\ 12,\ 22,\ 30)' .
\]
Both cohorts' treatment effects grow, $k$'s by $4$ and $\ell$'s by $8$ per period,
and the treatment effects of the later cohort are the larger. The period effects are $f_t=0,2,5,9$. The
unit effects are $-1$, $0$ and $1$ in cohort $k$, $2$, $3$ and $4$ in
cohort $\ell$, and $-3$, $-2$ and $-1$ in the never-treated group. The
errors $u_{it}$ are one draw from the standard normal distribution
$N(0,1)$, rounded to multiples of $0.3$. Appendix~\ref{app:run-sample}
lists them unit by unit. Figure~\ref{fig:running-calendar}(a) plots the means of the outcomes by cohort and period, which are as follows.
\begin{center}
\small
\begin{tabular}{@{}lcccc@{}}
\toprule
Mean outcome & $t=1$ & $t=2$ & $t=3$ & $t=4$\\
\midrule
cohort $k$ & $0.5$ & $6.5$ & $12.9$ & $21.0$\\
cohort $\ell$ & $2.8$ & $4.7$ & $29.9$ & $42.4$\\
never treated & $-2.9$ & $0.2$ & $3.8$ & $6.7$\\
\bottomrule
\end{tabular}
\end{center}
Every estimate in the running example depends on the outcomes only through
these means and the cohort sizes. The cell estimates of the two classes
(Table~\ref{tab:running-cells}) follow each cohort's rising treatment
effects (Figure~\ref{fig:running-calendar}(b)). The two classes differ by less than one
standard error, by a fixed multiple of the SUNAB lead
(Section~\ref{sec:other-tests}). The saturated regression has
$\nu=36-9-3-5=19$ residual degrees of freedom, residual sum of squares
$13.995$ and $\hat\sigma^2=0.74$. The matrix $(X'MX)^{-1}$, written out in
Appendix~\ref{app:run-sample}, determines every variance and bias reported for this example.\replication{1\_running\_example.py}

\begin{table}[htbp]
\centering
\caption{Cell estimates in the running example}
\label{tab:running-cells}
\small
\begin{tabular}{@{}lcccc@{}}
\toprule
 & & True effect & (1) ETWFE & (2) CALSA\\
Cell & $e$ & (exact) & $=$ BJS & $=$ SUNAB\\
\midrule
$(k,2)$ & $0$ & $4$ & $3.5$ & $2.9$\\
 & & & $(0.86)$ & $(0.99)$\\
$(k,3)$ & $1$ & $8$ & $6.0$ & $5.7$\\
 & & & $(0.96)$ & $(0.99)$\\
$(k,4)$ & $2$ & $12$ & $11.2$ & $10.9$\\
 & & & $(0.96)$ & $(0.99)$\\[3pt]
$(\ell,3)$ & $0$ & $22$ & $21.0$ & $21.6$\\
 & & & $(0.86)$ & $(0.99)$\\
$(\ell,4)$ & $1$ & $30$ & $30.6$ & $31.2$\\
 & & & $(0.86)$ & $(0.99)$\\
\bottomrule
\end{tabular}
\par\vspace{4pt}
\begin{minipage}{0.88\textwidth}
\footnotesize\raggedright
\textit{Notes:} The true effects are set by the design. The estimates and
the standard errors (in parentheses) are computed from the sample. The standard errors of
both columns use $\hat\sigma^2=0.74$ on $19$ degrees of freedom, so those of column~(2)
are not the CALSA influence-function standard errors.
Column~(1) reports the OLS estimates of $\tau(g,s)$ in the regression
$y_{it}=\sum_g\sum_{s\ge g}\tau(g,s)\mathbf{1}_{it}(g,s)+c_i+f_t+u_{it}$,
which by Proposition~\ref{prop:two-classes}(i) equal the BJS estimates. Column~(2) reports
$(\bar y_{g,s}-\bar y_{g,g-1})-(\bar y_{U,s}-\bar y_{U,g-1})$, which by
Proposition~\ref{prop:two-classes}(ii) equals the SUNAB estimate. The lead of that regression for cohort $\ell$ in
period $1$ is $1.2$.
\par Source: \texttt{1\_running\_example.py}.
\end{minipage}
\end{table}

\section{Aggregating the treatment effects of the cells}
\label{sec:aggregation}

Most summaries are aggregates computed after the regression. They average the
cell effects at one relative period (a point of an event-study path), at
one calendar period, or over all cells (an overall effect). The CALSA,
SUNAB and BJS aggregates are all weighted sums $\omega'\boldsymbol\tau$,
each a well-defined target parameter. The main result,
Proposition~\ref{prop:es-decomp}, splits each step of the event-study path
into the change in the treated cohorts' treatment effects and the change in the set of treated cohorts averaged. We call the second change the composition term. It can account for the whole movement of a path
(Section~\ref{sec:agg-examples}), and it can be estimated and tested.

\subsection{Aggregates as weighted sums of cell effects}
\label{sec:agg-setup}

\begin{definition}[Aggregate]
\label{def:aggregate}
An \emph{aggregate} is a linear combination of the cell effects,
\begin{equation}
\theta_\omega=\omega'\boldsymbol\tau=\sum_g\sum_{s\ge g}\omega(g,s)\,\tau(g,s),
\label{eq:aggregate}
\end{equation}
with a weight vector $\omega$, ordered as $\boldsymbol\tau$, whose
entries are nonnegative and sum to one. The cells with $\omega(g,s)>0$
form its \emph{support}, written $\mathcal S$. The \emph{post-hoc} estimate of the aggregate, computed after the regression, is
$\hat\theta_\omega=\omega'\hat{\boldsymbol\tau}$, or $\omega'$ applied to
another estimator's cell estimates, such as $\hat\tau_{CALSA}(g,s)$.
\end{definition}

For a relative period $e\ge0$, let $\mathcal G_e=\{g:\ g+e\le T\}$ be the
set of treated cohorts observed at $e$, and let
$N_e=\sum_{g\in \mathcal G_e}n_g$, so that $N_0$ is the number of treated units. In a balanced panel with a never-treated group,
the aggregates of the literature have the following weights.
\begin{itemize}[leftmargin=*,itemsep=2pt]
\item \emph{Event study at relative period $e$}
  \citep[eq.~3.4]{CallawaySantAnna2021}: the aggregate averages the
  treated cohorts' treatment effects observed at $e$, each weighted by its size,
  \begin{equation}
  \omega_e(g,s)=\begin{cases}
  n_g/N_e & \text{if } g\in \mathcal G_e \text{ and } s=g+e,\\
  0 & \text{otherwise,}
  \end{cases}
  \label{eq:w-es}
  \end{equation}
  so that $\theta_e\equiv\omega_e'\boldsymbol\tau=\sum_{g\in \mathcal G_e}(n_g/N_e)\,\tau(g,g+e)$.
  The weight $n_g/N_e$ is the $\Pr(G=g\mid G+e\le T)$ of
  \citet{CallawaySantAnna2021}, and their estimate is
  \begin{equation}
  \hat\tau^{ES}_{CALSA}(e)=\sum_{g\in \mathcal G_e}\frac{n_g}{N_e}\,\hat\tau_{CALSA}(g,g+e).
  \label{eq:cs-es}
  \end{equation}
    The SUNAB interaction-weighted estimand and the horizon average
  of BJS have the same weights in this setting.
\item \emph{Balanced event study} \citep[eq.~3.6]{CallawaySantAnna2021},
  for $e\le e_0$: weight $n_g/N_{e_0}$ on the cell $(g,g+e)$ for each
  cohort $g\in \mathcal G_{e_0}$. Only the treated cohorts observed up to $e_0$
  are averaged, so the set of treated cohorts does not change with $e$.
\item \emph{Calendar period $t$} \citep{CallawaySantAnna2021}: weight
  $n_g/\sum_{g'\le t}n_{g'}$ on the cell $(g,t)$ for each cohort $g\le t$,
  that is, an average over the treated cohorts in their treatment
  periods at $t$.
\item \emph{Cohort average}: weight $1/(T-g+1)$ on each cell of cohort
  $g$, which gives the cohort average $\bar\tau_g$ of
  \eqref{eq:cohort-average}.
\item \emph{Overall effect} \citep[Sec.~3.2]{CallawaySantAnna2021}:
  weight $(n_g/N_0)/(T-g+1)$ on each cell of cohort $g$, so that
  $\theta^O=\sum_g(n_g/N_0)\,\bar\tau_g$. This is the average of the cohort
  averages, with each treated cohort weighted by its size.
\item \emph{Simple average over treated observations}, the
  overall effect of \citet{BorusyakJaravelSpiess2024} and the ``simple''
  aggregation of the CALSA software: the weight on each
  cell of cohort $g$ is $n_g/\sum_hn_h(T-h+1)$. This weight is the
  same for every treated observation, so treated cohorts with more
  treatment periods receive more weight. We write $\theta^S$ for this
  aggregate.
\end{itemize}
These weights cover the aggregation schemes of
\citet{CallawaySantAnna2021} and \citet{SunAbraham2021}. The horizon
average of \citet{BorusyakJaravelSpiess2024} coincides with the SUNAB aggregate once the cohort sizes are taken into account. The
local-projection estimator of \citet{DubeEtAl2025} also averages, at each
horizon, a set of treated cohorts that shrinks as the horizon grows.

\begin{remark}[What an aggregate shows]
\label{rem:agg-shows}
(i) An aggregate lies between the smallest and the largest effect on its
support, and it equals every effect on its support if and only if these
treatment effects are equal. (ii) The two overall effects average the same cohort averages with
different weights: $\theta^O$ by cohort size, $\theta^S$ by cohort size
times the number of treatment periods. Let
$\bar T=\sum_g(n_g/N_0)(T-g+1)$ be the mean number of treatment periods
over the treated units. Then
\[
\theta^O=\sum_g\frac{n_g}{N_0}\,\bar\tau_g,\qquad
\theta^S=\frac{1}{\bar T}\sum_g\frac{n_g}{N_0}\,(T-g+1)\,\bar\tau_g,\qquad
\theta^S-\theta^O=\frac{1}{\bar T}\sum_g\frac{n_g}{N_0}\big(T-g+1-\bar T\big)\big(\bar\tau_g-\theta^O\big),
\]
so the two differ by the covariance, over the treated units, between the
treated cohorts' numbers of treatment periods and their average treatment effects, divided
by the mean number of treatment periods. The two overall effects coincide when this covariance is zero, in
particular when all cohort averages are equal. Both overall effects are zero when
every cohort average is zero, whatever the cohort sizes.
\end{remark}

By part~(i), the distance between an aggregate and the treatment effects it
averages is bounded by the range of these treatment effects, not by the standard error of the aggregate. By part~(ii), if the early
adopters, which have the most treatment periods, have the larger average
treatment effects in absolute value, then $|\theta^S|>|\theta^O|$.

\subsection{Estimating an aggregate}
\label{sec:agg-estimate}

\begin{proposition}[Estimating an aggregate]
\label{prop:agg-estimate}
Let Assumption~\ref{ass:rank} hold, and let the data be generated by
\eqref{eq:outcome} with $\mathrm{E}[u\mid X]=0$ and
$\mathrm{Var}(u\mid X)=\Omega$. Let the weights $\omega$ be functions of
$X$, as the cohort-share weights of Section~\ref{sec:agg-setup} are.
Then $\hat\theta_\omega=\omega'\hat{\boldsymbol\tau}$ satisfies:
\begin{enumerate}[label=(\roman*),leftmargin=*,itemsep=1pt]
\item $\mathrm{E}[\hat\theta_\omega\mid X]=\theta_\omega$.
\item $\mathrm{Var}(\hat\theta_\omega\mid X)=\omega'(X'MX)^{-1}X'M\Omega MX(X'MX)^{-1}\omega$.
\item In every sample, Proposition~\ref{prop:es-decomp}
  and Remark~\ref{rem:agg-shows} hold with $\hat\tau(g,s)$ in place of
  $\tau(g,s)$. Each estimated dynamics and composition term has
  conditional mean equal to its counterpart for the treatment effects.
\item Under Assumption~\ref{ass:asymp}, if $\omega\xrightarrow{p}\omega^\ast$,
  then $\hat\theta_\omega\xrightarrow{p}\omega^{\ast\prime}\boldsymbol\tau$,
    the aggregate evaluated at population cohort shares.
\end{enumerate}
\end{proposition}

All parts follow from the linearity of $\omega'\hat{\boldsymbol\tau}$, with
$\omega$ fixed given $X$. The standard error of an aggregate measures the sampling error around the estimand $\theta_\omega$. It
says nothing about how far $\theta_\omega$ lies from the treatment effects that it averages (Section~\ref{sec:agg-examples}). Section~\ref{sec:what-to-report} therefore pairs each summary with a test of the restriction under which
it describes those treated cohorts.

\subsection{The event-study path: dynamics and composition}
\label{sec:es-decomp}

Cohort $g$ is observed at $e=0,\dots,T-g$, so as $e$ increases cohorts
leave the event-study average, the latest first: $\mathcal G_{e+1}$ is
$\mathcal G_e$ without cohort $T-e$, if it exists. A
change in the path can reflect a change in the treated cohorts' treatment effects
or a change in which treated cohorts are averaged. The following proposition
separates the two.

\begin{proposition}[Dynamics and composition]
\label{prop:es-decomp}
Let $\theta_e$ be the event-study aggregate with weights \eqref{eq:w-es},
and let $e\ge0$ be such that $\mathcal G_{e+1}$ is not empty. Let $n_{T-e}$
be the size of cohort $T-e$, which leaves the average after $e$
($n_{T-e}=0$ if no cohort adopts in period $T-e$), and let
\[
\theta_e^{\mathrm{stay}}=\sum_{g\in \mathcal G_{e+1}}\frac{n_g}{N_{e+1}}\,\tau(g,g+e)
\]
be the stayers' average treatment effect at $e$, where the \emph{stayers} are the treated cohorts that remain at $e+1$. Then
\begin{equation}
\theta_{e+1}-\theta_e
=\underbrace{\sum_{g\in \mathcal G_{e+1}}\frac{n_g}{N_{e+1}}\big[\tau(g,g+e+1)-\tau(g,g+e)\big]}_{\text{dynamics}}
+\underbrace{\frac{n_{T-e}}{N_e}\big[\theta_e^{\mathrm{stay}}-\tau(T-e,T)\big]}_{\text{composition}} .
\label{eq:es-decomp}
\end{equation}
The dynamics term is a weighted average of the stayers' changes from $e$ to $e+1$. The composition term is zero when no cohort
leaves. Otherwise the composition term is the share of the leaving cohort times the gap between
the stayers' average treatment effect at $e$ and the leaving treated cohort's
treatment effect at $e$, which that cohort attains in the last period, $T$.
\end{proposition}
\begin{proof}
Since $N_{e+1}=N_e-n_{T-e}$, the weight at $e$ of a treated cohort that remains
is
\[
\frac{n_g}{N_e}=\frac{N_{e+1}}{N_e}\cdot\frac{n_g}{N_{e+1}},
\]
so
\[
\theta_e=\frac{N_{e+1}}{N_e}\,\theta_e^{\mathrm{stay}}+\frac{n_{T-e}}{N_e}\,\tau(T-e,T),
\]
and $1-N_{e+1}/N_e=n_{T-e}/N_e$.
Subtracting this from
$\theta_{e+1}=\sum_{g\in \mathcal G_{e+1}}(n_g/N_{e+1})\,\tau(g,g+e+1)$ gives
\eqref{eq:es-decomp}.
\end{proof}

Equation \eqref{eq:es-decomp} is elementary, but the composition term is easy to overlook. The balanced event study
of
\citet[eq.~3.6]{CallawaySantAnna2021} removes the composition term by
holding the set of treated cohorts fixed. The cost is that the balanced path cannot contain relative
periods that some treated cohort in the set does not reach. The trimmed aggregate of
\citet{WingFreedmanHollingsworth2024} makes the same choice in a stacked
design, and \citet{Miller2023} discusses balance in event time. The
decomposition keeps every relative period and estimates the composition
term instead of removing it. The dynamics term and the composition term are linear in the cells. By
Proposition~\ref{prop:agg-estimate}, they are estimated without bias, with
standard errors from the covariance matrix of the cell estimates.
The hypothesis that the composition term is zero,
$\theta_e^{\mathrm{stay}}=\tau(T-e,T)$, is a single linear restriction
that can be tested (Section~\ref{sec:restriction-tests}). We recommend reporting the composition term at each relative period at which a
treated cohort leaves the average. The reader then sees how much of the movement of an event-study plot is due to composition. Summing
\eqref{eq:es-decomp} over $e,\dots,e'-1$ writes $\theta_{e'}-\theta_e$ as
the summed dynamics terms plus the summed composition terms. The summed composition terms pool every treated cohort that leaves between $e$ and $e'$. Their sum is again a single linear combination of the cell effects, with a standard error.

\begin{corollary}[Common paths and linear paths]
\label{cor:common-paths}
\leavevmode
\begin{enumerate}[label=(\roman*),leftmargin=*,itemsep=2pt]
\item Suppose that $\tau(g,s)=\xi(s-g)$ for some function $\xi$ of the relative
  period, for every cell $(g,s)$. This is the homogeneity condition of
  \citet[p.~15]{CallawaySantAnna2021}. Then every aggregate supported on
  the cells of relative period $e$ equals $\xi(e)$. In particular,
  $\theta_e=\xi(e)$, the target of $\hat\tau^{ES}_{CALSA}(e)$ and
  $\hat\tau^{IW}_{SUNAB}(e)$, for every $e$ with $\mathcal G_e$ not empty. Every composition
  term in \eqref{eq:es-decomp} is zero.
\item If every cohort's path is linear, $\tau(g,s)=\tau(g,g)+b_g(s-g)$, then
  the dynamics term equals the stayers' average slope,
  \[
  \sum_{g\in \mathcal G_{e+1}}\frac{n_g}{N_{e+1}}\,b_g .
  \] The event-study path is
  linear in $e$ over every range of relative periods in which
  no cohort leaves, with that average slope. The increment of the path changes
  at each relative period at which a treated cohort leaves, by the change in
    the average slope plus the composition term.
\end{enumerate}
\end{corollary}

Both parts follow by substitution into \eqref{eq:es-decomp}. Part~(i) states the condition under which the event-study path describes
every treated cohort: all treated cohorts share one path in event time.
Part~(ii) shows what can happen when they do not. With linear paths, a
kink in the event-study path is either a change in the average slope of
the treated cohorts averaged or a composition term. Neither requires
a kink in any treated cohort's path. The same algebra applies to the other aggregates of
Section~\ref{sec:agg-setup}. In a calendar-period aggregate, treated
cohorts enter the average rather than leave it. The change of the
aggregate from one period to the next is the average change of the
treated cohorts that adopted earlier plus a composition term from the
treated cohort that adopts.

\subsection{A simulated example}
\label{sec:agg-examples}

A simulated panel shows the composition term acting alone. The panel has $T=15$,
a cohort $k$ that adopts at $t=5$, a cohort $\ell$ that adopts at
$t=10$, and a never-treated group, with $15$ units each. The unit effects are drawn from
$N(0,3^2)$ and the errors from $N(0,0.25^2)$, and there is no common time effect. The
treatment effects are flat over the treatment periods: $\tau(k,t)=1$ for $t\ge5$
and $\tau(\ell,t)=-1$ for $t\ge10$. Because the
two treated cohorts have the same size, the event-study aggregate is
$\theta_e=\tfrac12(1)+\tfrac12(-1)=0$ at $e=0,\dots,5$, where both treated cohorts
are observed, and $\theta_e=1$ at $e=6,\dots,10$, where only cohort $k$ is
observed. The overall effect is
$\theta^O=\tfrac12\bar\tau_k+\tfrac12\bar\tau_\ell=0$. The dynamics term
of Proposition~\ref{prop:es-decomp} is zero at every step, because no
treated cohort's treatment effect changes. The jump of the path at $e=6$ is therefore the
composition term alone, $\tfrac12\big(1-(-1)\big)=1$. An event-study plot
of this panel shows no effect for six periods and an effect of
one thereafter. The plot thus suggests a delayed effect that no cohort actually has. The CALSA, SUNAB and BJS
event-study aggregations all estimate this path, and $\theta^O$ is the CALSA overall
effect (Proposition~\ref{prop:two-classes}(iii)).

Over $500$ draws of the panel,\replication{2\_step\_panel.py} the
estimate of $\theta^O$ has mean $0.001$ and standard deviation $0.037$,
against a mean cluster-robust standard error of $0.038$. A $5\%$ test
of a zero overall effect rejects in $5.0\%$ of the draws (Monte Carlo
standard error $1.0$ points). This is the correct size, since the overall effect is zero,
although every effect it averages is $+1$ or $-1$. The simple average over treated observations, the overall effect of BJS, is
$\theta^S=(11-6)/17\approx0.29$. This average differs from $\theta^O$ by the
covariance of Remark~\ref{rem:agg-shows}(ii), because cohort $k$ has
more treatment periods than cohort $\ell$, and it equals neither treated cohort's
treatment effect. RTWFE is centred on $-0.14$, which is negative although
the effect is positive in eleven of the seventeen cells. The reason is that the regression puts weight $0.57$ on the cells of cohort
$\ell$.

\begin{figure}[ht]
\centering
\includegraphics{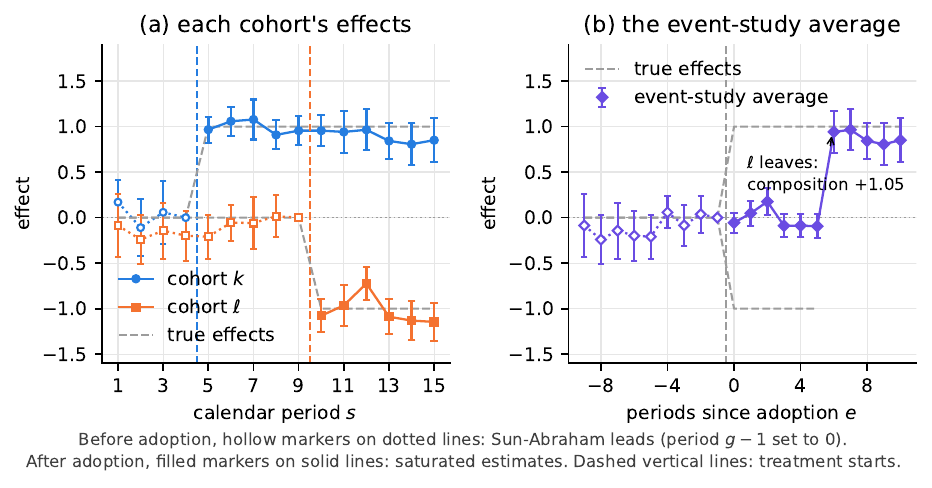}
\caption{The first of the $500$ draws of the step panel:
$y_{it}=\tau(G_i,t)\,\mathbf{1}[t\ge G_i]+c_i+u_{it}$, with $\tau(k,t)=1$
for $t\ge5$ and $\tau(\ell,t)=-1$ for $t\ge10$, $c_i\sim N(0,3^2)$,
$u_{it}\sim N(0,0.25^2)$, and $15$ units in each of $k$, $\ell$ and the
never-treated group. Panel~(a): each cohort's estimates by calendar
period, with $95\%$ intervals clustered by unit. Filled markers on solid
lines are the saturated estimates $\hat\tau(g,s)$ of \eqref{eq:etwfe},
hollow markers on dotted lines the SUNAB leads
(period $g-1$ set to zero), and dashed lines the true treatment effects, $+1$ and
$-1$. Panel~(b): the event-study average
$\hat\theta_e=\sum_{g\in\mathcal G_e}(n_g/N_e)\,\hat\tau(g,g+e)$
(hollow and dotted where it averages the leads) against the true treatment effects.
Neither cohort's effect changes, yet the average is zero for six periods
and jumps to one when cohort $\ell$, observed only up to $e=5$, leaves
it. The jump is the estimated composition term of
Proposition~\ref{prop:es-decomp}. Dashed vertical lines: adoption
periods.\newline Source: \texttt{2\_step\_panel.py}.}
\label{fig:step}
\end{figure}

In the first draw (Figure~\ref{fig:step}), the estimated path is near
zero up to $e=5$ and near one afterwards. The jump of the path at $e=6$, $1.04$,
is the sum of the estimated dynamics
term, $-0.01$, and the estimated composition term, $1.05$, whose standard
error is $0.07$. Across the $500$ draws, the average
estimated path lies within $0.007$ of its population value at every $e$.
The estimated composition term at $e=6$ has mean $1.00$ and standard
deviation $0.07$, and the path jumps by at least $0.62$ in every draw.

In the running example below, the dynamics and composition terms work
against each other. The treatment effects of both treated cohorts rise, but the path
falls.

\subsection{Running example}
\label{sec:running-agg}

\begin{figure}[htbp]
\centering
\includegraphics{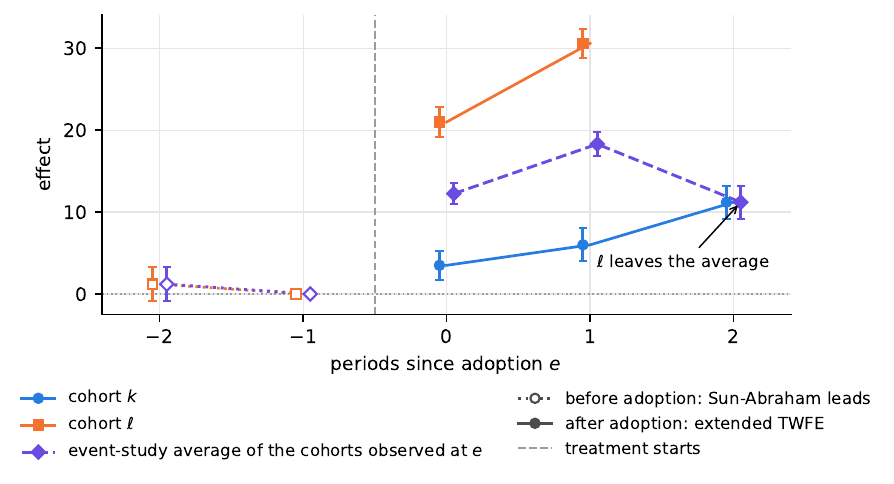}
\caption{The running example in event time: each cohort's estimates by
relative period, and the event-study average
$\hat\theta_e=\sum_{g\in\mathcal G_e}(n_g/N_e)\,\hat\tau(g,g+e)$.
Filled markers on solid lines: ETWFE ($e\ge0$). Hollow markers on
dotted lines: leads of the SUNAB regression ($e<0$, with $e=-1$
set to zero). Dashed vertical line: adoption. Bars: $95\%$ confidence
intervals. Each treated cohort's treatment effect rises in every treatment period, yet the
average rises and then falls below its starting value. The reason is that cohort
$\ell$, whose treatment effects are the larger, is observed only up to $e=1$
(Proposition~\ref{prop:es-decomp}).\newline Source:
\texttt{1\_running\_example.py}.}
\label{fig:running-eventtime}
\end{figure}

Figure~\ref{fig:running-eventtime} plots the event-study path of the
running example against the estimates of the two treated cohorts.

\paragraph{The event-study path falls (Proposition~\ref{prop:es-decomp}).}
The estimated path is $12.25$, $18.30$ and $11.20$ at $e=0$, $1$ and $2$.
It rises and then falls below its start, as if the treatment effect
faded, although every treated cohort's treatment effect rises in every
treatment period (Figure~\ref{fig:running-calendar}). From $e=0$ to $e=1$
no cohort leaves, and the increment, $6.05$, is the average of the two
treated cohorts' estimated changes,
$\tfrac12(6.0-3.5)+\tfrac12(30.6-21.0)$. From $e=1$ to $e=2$ cohort $\ell$
leaves the average, and
\[
\hat\theta_2-\hat\theta_1=\underbrace{(11.2-6.0)}_{\text{dynamics}}+\underbrace{\tfrac12(6.0-30.6)}_{\text{composition}}=5.2-12.3=-7.1.
\]
The rise in cohort $k$'s treatment effect is outweighed by the departure
of cohort $\ell$, whose treatment effects are larger. The composition term
has standard error $0.59$. In expectation the path is
$13$, $19$ and $12$, and its fall at $e=2$ consists of $+4$ of dynamics and
$-11$ of composition. The aggregate \eqref{eq:sa-iw} of SUNAB and
the event-study aggregation of CALSA apply these weights
to column~(2) of Table~\ref{tab:running-cells}, and the horizon averages
of BJS apply them to column~(1). All three estimate this path (Proposition~\ref{prop:two-classes}(iii)). The balanced CALSA version with $e_0=1$ removes the fall by dropping
$e=2$, but it thereby drops the only evidence on cohort $k$'s longer-run
effect.

\paragraph{Aggregates and cohort averages
(Remark~\ref{rem:agg-shows}).} The target $\theta_1=19$ averages cohort
$k$'s effect of $8$ and cohort $\ell$'s treatment effect of $30$, and it lies $11$
from each of them. The cohort averages are $8$ and $26$, with estimates
$6.90$ and $25.80$. The two overall effects, $\theta^O=17$ and
$\theta^S=15.2$ (estimates $16.35$ and $14.46$), lie $7$ or more from
each. The simple
average $\theta^S$ is below the overall effect $\theta^O$ by the covariance
between the numbers of treatment periods, $3$ and $2$, and the cohort
averages, divided by the mean number of periods, $\tfrac52$. The difference
is $-1.8$ in expectation and $-1.89$ in this sample.

\section{Coarsening inside the regression}
\label{sec:coarsening}

With many cells, applied work often reports fewer coefficients by
binning treatment periods inside the regression. \citet{Wolfers2006}
uses two-year intervals, the last open-ended, and \citet{BaileyGoodmanBacon2015} use five-year
intervals. Event-study regressions commonly bin their endpoints
\citep{SchmidheinySiegloch2023,Miller2023,FreyaldenhovenEtAl2025}, that is, they give one coefficient to all periods beyond a given distance from adoption. The choice of the
bins and the normalization of the plotted coefficients encode identifying assumptions \citep{FreyaldenhovenEtAl2025}. Unlike an average
taken after the regression, a bin estimated inside the regression changes
the other coefficients, including those of treated cohorts that it does
not restrict. This section gives that change when the treatment effects within the bin are heterogeneous: its channel, a bound on its size,
and its exact form when the restricted treated cohort is the last to be treated. It then turns to the
event-study regression and to the size of the never-treated group.

\subsection{Setup}
\label{sec:coarsen-setup}

Consider the staggered panel of Section~\ref{sec:notation} and the
saturated regression \eqref{eq:etwfe}. A \emph{bin} of treated cohort
$g$ is a set of its consecutive treatment periods.
\emph{Coarsening} the bin means replacing the cell indicators
$\mathbf{1}_{it}(g,s)$ of the periods in the bin by their sum, which we
call the \emph{bin indicator}, and giving the bin indicator a single
coefficient. In the papers cited above, the bins and their coefficients
are common to all treated cohorts. Common bins add a second restriction, equal
treatment effects across treated cohorts, studied in
Section~\ref{sec:restricted-agg}. Here each treated cohort keeps its own
bin coefficients, which isolates the restriction that binning itself
imposes: equal treatment effects within a bin.

We consider the simplest case, in which each coarsened cohort $C$, in a
set $\mathcal C$ of treated cohorts, has the single bin $\{C,\dots,T\}$
that covers all its treatment periods. Its bin indicator
$\sum_{s=C}^{T}\mathbf{1}_{it}(C,s)$, which equals one for every treated
observation of $C$, receives the coefficient $\delta_C$, and every other
treated cohort keeps its cell indicators:
\begin{equation}
y_{it}=\sum_{g\notin\mathcal C}\ \sum_{s\ge g}\tau(g,s)\,\mathbf{1}_{it}(g,s)
+\sum_{C\in\mathcal C}\delta_C\sum_{s=C}^{T}\mathbf{1}_{it}(C,s)+c_i+f_t+u_{it} .
\label{eq:coarsened}
\end{equation}
Following Section~\ref{sec:notation}, a tilde marks the estimates of this
regression: $\tilde\delta_C$, $\tilde\tau(g,s)$ for $g\notin\mathcal C$,
$\tilde c_i$, and $\tilde f_t$ (with $\tilde f_1=0$). To compare them with
the saturated estimates cell by cell, we set
$\tilde\tau(C,s)=\tilde\delta_C$ for every $s\ge C$, and we write
$\tilde{\boldsymbol\tau}$ for the vector of all the $\tilde\tau(g,s)$,
ordered as $\boldsymbol\tau$ in \eqref{eq:tau-vector}. Several bins per
cohort, or bins common to all treated cohorts, change only the restriction
matrix $R$ of Section~\ref{sec:rls}, and
Proposition~\ref{prop:coarsen-any} covers them as well. Under
Assumption~\ref{ass:rank} the saturated and the coarsened regression are identified
(Lemma~\ref{lem:rank-coarse}), both with the normalization $f_1=\tilde f_1=0$, so the differences
$\tilde f_t-f_t$ below do not depend on it.

\paragraph{The transmission channel.} The only parameters of
\eqref{eq:etwfe} shared across treated cohorts are the period effects $f_t$. The
unit effects tie together the periods of each unit. A bin indicator forces the fitted effect of the coarsened cohort to be constant within the bin. When the cohort's treatment effects are heterogeneous inside the bin, its units are left with
residuals that differ from period to period. In each such period, the
estimated period effect $\tilde f_t$ is pulled between these residuals
and those of the units without a cell indicator in that period. The units without a cell indicator are the
never-treated units and the later treated cohorts, which are still in
their pre-treatment periods. Now consider another treated cohort, one that is not coarsened and for which $t$ is
a treatment period. This cohort has its own cell indicator in period $t$, so the regression fits its mean outcome exactly
whatever the value of $\tilde f_t$. An error in $\tilde f_t$ therefore moves the cell estimate of this cohort by the same amount
in the opposite direction. If the cohort adopts after $C$, the errors in the period effects also change
its unit effects, which are estimated from its pre-treatment periods.
Sections~\ref{sec:rls} and~\ref{sec:leakage-any} derive these changes, and Section~\ref{sec:running-coarsen} computes them
in the running example.

\subsection{Coarsening as restricted least squares}
\label{sec:rls}

\paragraph{Restricted least squares.} Let $R$ have one column for each
entry of $\boldsymbol\tau$ and linearly independent rows. Estimating
\eqref{eq:etwfe} subject to $R\mathbf b=0$ on the cell effects gives
\begin{equation}
\tilde{\boldsymbol\tau}=(I-AR)\,\hat{\boldsymbol\tau},\qquad
A\equiv(X'MX)^{-1}R'\big[R(X'MX)^{-1}R'\big]^{-1},
\label{eq:restricted-formula}
\end{equation}
with unit and period effects the two-way fixed-effects fit of
$y-X\tilde{\boldsymbol\tau}$ \citep{TheilGoldberger1961,Greene2018}. With
$\mathrm{E}[u\mid X]=0$, the classical facts are:
\begin{enumerate}[label=(R\arabic*),leftmargin=*,itemsep=2pt]
\item \emph{Bias.}
        $\mathrm{E}[\tilde{\boldsymbol\tau}\mid X]-\boldsymbol\tau=-AR\boldsymbol\tau$,
  which is zero if and only if the restriction holds.
\item \emph{Variance.} If $\mathrm{Var}(u\mid X)=\sigma^2I$, the
  variance falls by
  \begin{equation}
  \mathrm{Var}(\hat{\boldsymbol\tau}\mid X)-\mathrm{Var}(\tilde{\boldsymbol\tau}\mid X)
  =\sigma^2AR(X'MX)^{-1},
  \label{eq:var-reduction}
  \end{equation}
    whether or not the restriction holds.
\item \emph{Efficiency and mean squared error.} Under spherical errors
  and a true restriction, $\tilde{\boldsymbol\tau}$ is BLUE among
  estimators unbiased under it. In general it has the smaller
  mean-squared-error matrix if and only if
  $(R\boldsymbol\tau)'[R(X'MX)^{-1}R']^{-1}R\boldsymbol\tau\le\sigma^2$
  \citep{ToroVizcarrondoWallace1968}.
\end{enumerate}

\paragraph{The restriction matrix of coarsening.} One coefficient on the
sum of cohort $C$'s cell indicators is the saturated regression subject
to $\tau(C,C)=\dots=\tau(C,T)$, that is, to zero adjacent differences:
\[
\underbrace{\begin{pmatrix}
1&-1&0&\cdots&0&0\\
0&1&-1&\cdots&0&0\\
\vdots&&\ddots&\ddots&&\vdots\\
0&0&0&\cdots&1&-1
\end{pmatrix}}_{R_C:\ (T-C)\times(T-C+1)}
\begin{pmatrix}\tau(C,C)\\ \tau(C,C+1)\\ \vdots\\ \tau(C,T)\end{pmatrix}
=\begin{pmatrix}\tau(C,C)-\tau(C,C+1)\\ \vdots\\ \tau(C,T-1)-\tau(C,T)\end{pmatrix}
=0 .
\]
The restriction matrix $R$ of coarsening the set $\mathcal C$ stacks
these rows. In the rows of cohort $C$ it equals $R_C$ in the columns of
$C$'s cells and zero elsewhere. Thus $R\boldsymbol\tau$ is the vector of all
the adjacent differences $\tau(C,t)-\tau(C,t+1)$, $C\in\mathcal C$,
$C\le t<T$. For instance, coarsening only
cohort $\ell$ of the running example gives the single row
$R=(0,0,0,1,-1)$: zeros in the columns of cohort $k$'s three cells, and
$R_\ell=(1,-1)$ in the columns of cohort $\ell$'s two cells. The rows of
$R$ are linearly independent, because no two have their first nonzero
entry in the same column. The restriction involves only cell effects,
never unit or period effects.

\paragraph{Coarsening is restricted least squares.} A bin coefficient
times the bin indicator equals equal cell effects times $C$'s cell
indicators, so the coarsened regression \eqref{eq:coarsened} is restricted
least squares with this $R$. By (R1)--(R3), it is unbiased if and only if
the treatment effects of each coarsened cohort are constant over its bin. Coarsening
always lowers the variance. It lowers the mean squared error only if the differences between the treatment
effects within the bins are small relative to the noise. Coarsening also moves cells whose own indicators are untouched. The change $AR\hat{\boldsymbol\tau}$ is a linear function of the
estimated differences within the bins, and it reaches every cell whose estimate is correlated with these differences. Cells of
different cohorts are correlated because they share the period effects.

The bias in (R1) depends on the matrix $A$, which involves the whole of $(X'MX)^{-1}$. The classical formulas therefore do not say which
estimates change when one treated cohort is coarsened, by how much, or through which parameters. In a two-way fixed-effects design the normal equations of the
restricted regression answer these questions
(Section~\ref{sec:leakage-any}). We first state what holds for any set of
coarsened treated cohorts.

\begin{proposition}[Coarsening any set of treated cohorts]
\label{prop:coarsen-any}
Let Assumption~\ref{ass:rank} hold, and suppose the data are generated by
\eqref{eq:outcome} with $\mathrm{E}[u\mid X]=0$ and
$\mathrm{Var}(u\mid X)=\Omega$. Coarsen every treated cohort in any set
$\mathcal C$ of treated cohorts. Then:
\begin{enumerate}[label=(\roman*),leftmargin=*,itemsep=1pt]
\item \emph{In every sample}, $\tilde{\boldsymbol\tau}=(I-AR)\hat{\boldsymbol\tau}$,
  and $\tilde c_i-\hat c_i$ and $\tilde f_t-\hat f_t$ are the two-way
  fixed-effects fit of $X(\hat{\boldsymbol\tau}-\tilde{\boldsymbol\tau})=XAR\hat{\boldsymbol\tau}$.
\item \emph{Conditional mean.}
  $\mathrm{E}[\tilde{\boldsymbol\tau}\mid X]=\boldsymbol\tau-AR\boldsymbol\tau$.
    The bias of every estimate, whether of a bin coefficient, an
  uncoarsened cell, a period effect or a unit effect, is a linear
  function of the coarsened treated cohorts' adjacent differences
  $\tau(C,t)-\tau(C,t+1)$, with weights fixed by the design alone. All of the
  biases are zero if and only if the path of each coarsened cohort is flat.
\item \emph{Variance.}
  $\mathrm{Var}(\tilde{\boldsymbol\tau}\mid X)=(I-AR)(X'MX)^{-1}X'M\Omega
  MX(X'MX)^{-1}(I-AR)'$, which reduces to (R2) when $\Omega=\sigma^2I$.
\item \emph{Probability limit.} Under Assumption~\ref{ass:asymp},
  $\tilde{\boldsymbol\tau}$ converges in probability to the conditional
    mean in (ii) with every cohort size replaced by its population share
  (Theorem~\ref{thm:asymp-leakage}). This limit differs from
  $\boldsymbol\tau$ whenever some coarsened path is not flat.
\end{enumerate}
Because $A$ mixes the adjacent differences through
$[R(X'MX)^{-1}R']^{-1}$, the bias of an uncoarsened cohort is in general a
combination of the within-bin heterogeneity of every coarsened cohort, not a sum
of separate cohort-specific terms.
\end{proposition}
Parts (i)--(iii) follow from \eqref{eq:restricted-formula} and
$\hat{\boldsymbol\tau}=\boldsymbol\tau+(X'MX)^{-1}X'Mu$. Part (iv) is
Theorem~\ref{thm:asymp-leakage}(i). We call the movement of the estimates that the bins do not restrict \emph{leakage}. Leakage is a bias,
and it does not shrink as the sample grows with fixed cohort shares.

\paragraph{Scope, and the shift of each coefficient.} The proposition
holds for any linear restriction on the cell effects, so it covers all
the binning patterns used in practice:
\begin{itemize}[leftmargin=*,itemsep=1pt]
\item bins split at common horizons for every treated cohort;
\item the
specifications with a constant effect or with treatment effects heterogeneous only across relative periods, which \citet[Sect.~7]{Wooldridge2025} contrasts
with aggregation;
\item the event-study regression of
Section~\ref{sec:restricted-agg}.
\end{itemize}
These patterns differ only in the matrix $R$, and therefore in $A$. By part~(i), the shift
$\hat{\boldsymbol\tau}-\tilde{\boldsymbol\tau}=AR\hat{\boldsymbol\tau}$ of
every coefficient is linear in the saturated estimates. A table of
binned coefficients can therefore report, with standard errors, how far the binning
moved every other coefficient.
The shifts also contain the same evidence as a test of the restriction. Because $RA=I$, the shifts determine $R\hat{\boldsymbol\tau}$, and the
Wald statistic for the hypothesis that all shifts are zero, computed with a Moore--Penrose inverse, equals the Wald
statistic of the restriction $R\boldsymbol\tau=0$.

\subsection{One-step and two-stage estimates}
\label{sec:leakage-any}

A restriction on the cell effects can be imposed in one step or in two stages. The
coarsened and event-study regressions impose it in one step, by estimating the unit, period
and restricted cell effects together. Two-stage
difference-in-differences \citep{gardner2022,ButtsGardner2022} imposes it in two stages. Two-stage difference-in-differences estimates the unit and period effects from the untreated observations,
subtracts them from the outcomes, and regresses the adjusted outcome on
the restricted indicators. When the restriction holds, the one-step estimate
is the efficient linear unbiased estimator
(\citealp[Theorem~1]{BorusyakJaravelSpiess2024};
Proposition~\ref{prop:restricted-dominates}). The second stage of the
two-stage procedure returns the least-squares fit of the saturated
estimates under the restriction, with each cell weighted by the size of
its cohort, whatever the restriction is. The two-stage estimate is
a post-hoc aggregate of $\hat{\boldsymbol\tau}$. Whether or not the restriction holds, it therefore estimates the
same weighted average of the treatment effects. The one-step estimate is
biased when the restriction fails (Proposition~\ref{prop:coarsen-any}). This section
gives the exact distance between the one-step and the two-stage estimate. It also shows through which
parameters a restriction on some treated cohorts changes the estimates of the others.

Write the restriction as $\boldsymbol\tau=H\boldsymbol\vartheta$, with
the columns of $H$ a basis of the null space of $R$ and
$\boldsymbol\vartheta$ the free coefficients. All the restrictions above
take this form. A treated cohort is \emph{restricted} if $R$ involves one
of its cells and \emph{unrestricted} otherwise, and $n_R$ is the number of
units in restricted treated cohorts. The theorem below uses three objects.

The first is $D_0$, the moment matrix of the cell indicators after
removing unit means only, with entries
$n_g\mathbf{1}[g=h](\mathbf{1}[s=r]-1/T)$. The matrix $D_0$ is block diagonal by cohort and does not depend on
the never-treated group. It differs from $X'MX$ by a term that
links the treated cohorts through the period effects (Lemma~\ref{lem:xmx}).

The second is the \emph{two-step} estimate
\[
\tilde{\boldsymbol\tau}^{0}\equiv\Pi\hat{\boldsymbol\tau},\qquad
\Pi\equiv H(H'D_0H)^{-1}H'D_0 ,
\]
the restricted regression of $y_{it}-\hat f_t$ on unit dummies and the
restricted indicators. It holds the period effects at their saturated
values, which equal those of BJS's first step
(Appendix~\ref{app:proof-leakage}). It thus takes over the first stage of
two-stage DiD but leaves the unit effects free. Part~(iii) below gives
the condition under which the two-step and two-stage estimates coincide.

The third is the error
$\phi_t\equiv\tilde f_t-\hat f_t$ of the restricted period effects,
through the vector $\boldsymbol\Delta$ with entries
\[
\Delta(g,s)=\phi_s-\bar\phi_g,\qquad \bar\phi_g\equiv\frac1{g-1}\sum_{t<g}\phi_t .
\]
$\Delta(g,s)$ is the change these errors make to cohort $g$'s comparison
of period $s$ with its pre-treatment periods.

\begin{theorem}[One-step and two-stage estimates]
\label{thm:leakage}
Let Assumption~\ref{ass:rank} hold, and impose any restriction
$\boldsymbol\tau=H\boldsymbol\vartheta$. Then, in every sample:
\begin{enumerate}[label=(\roman*),leftmargin=*,itemsep=2pt]
\item $\tilde{\boldsymbol\tau}=\tilde{\boldsymbol\tau}^{0}-\Pi\boldsymbol\Delta$.
  Every cell of an unrestricted treated cohort moves by the change in its own
  comparison: $\tilde\tau(g,s)=\hat\tau(g,s)-(\phi_s-\bar\phi_g)$.
\item The period effects move by at most $n_R/n_U$ times the misfit of the
  restriction:
  \[
  \Big(\sum_{t=1}^{T}(\phi_t-\bar\phi)^2\Big)^{1/2}\le\frac{n_R}{n_U}\,m_R,\qquad
  m_R^2\equiv\frac1{n_R}\,\big(\hat{\boldsymbol\tau}-\tilde{\boldsymbol\tau}^{0}\big)'D_0\big(\hat{\boldsymbol\tau}-\tilde{\boldsymbol\tau}^{0}\big),
  \]
  where $\bar\phi$ is the average of $\phi_1,\dots,\phi_T$, and the
  constant $n_R/n_U$ cannot be lowered. Every cell of an unrestricted
  cohort $g$ moves by at most $\big(1+\frac1{g-1}\big)^{1/2}(n_R/n_U)\,m_R$.
\item Let $\iota_g$
  be the vector equal to one on $g$'s cells and zero elsewhere, and suppose that
  $R\iota_g=0$ for every restricted cohort $g$. The restriction then still holds when the same constant is added to all
  treatment effects of cohort $g$, and we say that it leaves each restricted treated cohort a level of its own. In this case,
  $\tilde{\boldsymbol\tau}^{0}$ is the two-stage difference-in-differences
  estimate with the restricted indicators. It is the least-squares fit of
  $\hat{\boldsymbol\tau}$ under the restriction with each cell weighted by
  its cohort's size, and
  $m_R^2=n_R^{-1}\sum_{(g,s)}n_g\big(\hat\tau(g,s)-\tilde\tau^{0}(g,s)\big)^2$.
\end{enumerate}
The same statements hold for the conditional means, with
$\boldsymbol\tau$ in place of $\hat{\boldsymbol\tau}$.
\end{theorem}

Some restrictions leave each restricted treated cohort a level of its own,
as cohort-specific bins and linear or piecewise-linear paths do. For such restrictions the
theorem gives the exact distance between the one-step and the two-stage estimate. The
one-step estimate is the two-stage estimate minus $\Pi\boldsymbol\Delta$
(parts~(i) and~(iii)). The two estimates differ only through the period effects. The period effects
move by at most $n_R/n_U$ times the misfit (part~(ii)), and their movement changes the estimates
of every other treated cohort, whatever its adoption period
(part~(i)). When the restriction holds, both estimates are centred on
$\boldsymbol\tau$, and the one-step estimate is the more precise. When the restriction fails, the two-stage estimate still estimates the post-hoc fit of the
treatment effects, while the one-step estimate differs from this fit by $\Pi\boldsymbol\Delta$. The one-step estimate thus gains
precision at the risk of a bias. The theorem bounds this bias by two numbers that can be computed from the saturated estimates, the size ratio $n_R/n_U$
and the misfit $m_R$. Proposition~\ref{prop:coarsen-any}(i) gives each
shift exactly. Adaptive estimators \citep{Hansen2016,ArmstrongKlineSun2025}
choose between such pairs of estimators using the data.

The theorem also separates the two channels of a restriction, the unit effects and the period effects
(Section~\ref{sec:coarsen-setup}). With the period effects held fixed, a
restriction moves only the treated cohorts it restricts, through their unit
effects, and the result is $\tilde{\boldsymbol\tau}^{0}$. The matrix $D_0$
equals the diagonal matrix of cohort sizes minus
$\frac1T\sum_gn_g\iota_g\iota_g'$. The unit effects therefore move
$\tilde{\boldsymbol\tau}^{0}$ away from the two-stage estimate only
through the average of each restricted cohort over all $T$ periods. If the
restriction leaves each restricted cohort a level of its own, the unit effects cause no difference between the two-step and the
two-stage estimate (part~(iii)). Restrictions that tie the treated cohorts together at a horizon, as
the event-study regression does and as the bins common to all treated cohorts of
\citet{Wolfers2006} and \citet{BaileyGoodmanBacon2015} do, leave no
cohort a level of its own. Under such restrictions the unit effects cause a further bias. The bound of part~(ii) then covers only the shift through the period effects, and
Theorem~\ref{thm:never-treated}(v) gives the bias caused by the unit effects when the never-treated group is large. Because of this second bias, the contamination of the event-study regression (Corollary~\ref{cor:restricted-weights}) does not vanish, however large the
never-treated group is.

The proof (Appendix~\ref{app:proof-leakage}) shows that the errors
$\phi_t$ solve the normal equations of the period dummies. These are $T$
linear equations whose right-hand side is the size-weighted sum of the
restricted treated cohorts' misfits.

The divorce-law application of
Section~\ref{sec:app-divorce} is weighted by state population. The theorem
holds with weights in place of counts (see weighted regressions below). There
the $1973$ cohort of eight states has $0.195$ times the weight of the
nineteen states that never adopt. Binned into a single bin, it leaves the
misfit
$m_R=1.44$ divorces per $1{,}000$ people, so the period effects move by at
most $0.195\,m_R=0.28$. The period effects actually move by $0.23$, and the cells of
other treated cohorts move by up to $0.10$ (Figure~\ref{fig:app-divorce-leakage}).
Binning every treated cohort would raise the factor from $0.195$ to
$1.04$.\replication{3\_applications.py}

When the restricted treated cohort is the last to be treated, the leakage has an
exact form, and it attains the bound up to the factor $n_U/(n_C+n_U)$.

\begin{corollary}[The last-treated cohort under any restriction]
\label{cor:last-treated}
Under the assumptions of Theorem~\ref{thm:leakage}, restrict only the
last-treated cohort $C$, in any way that leaves it a level of its own. Examples are any
partition of its treatment periods into bins, consecutive or not, effects
linear in the relative period, and piecewise-linear paths. Then, in every sample, $C$'s
restricted path is the least-squares projection of its saturated path on
the restriction, with equal weights on its periods. No unit effect moves. The period effects move by
\begin{equation}
\tilde f_t-\hat f_t=\begin{cases}
\dfrac{n_C}{n_C+n_U}\,\big(\hat\tau(C,t)-\tilde\tau(C,t)\big) & \text{if } t\ge C,\\[4pt]
0 & \text{if } t<C,
\end{cases}
\label{eq:leakage-closed}
\end{equation}
and, for every other cohort $g$ and every $t\ge g$,
\begin{equation}
\tilde\tau(g,t)=\hat\tau(g,t)+\big(\hat f_t-\tilde f_t\big).
\label{eq:leakage-identity}
\end{equation}
In the norm of Theorem~\ref{thm:leakage}(ii),
$\big(\sum_t(\phi_t-\bar\phi)^2\big)^{1/2}$, the period effects move by
exactly $\frac{n_C}{n_C+n_U}\,m_R$, a share $\frac{n_U}{n_C+n_U}$ of the
bound. Here $\bar\phi=0$, so this is also the Euclidean length of the
vector of the $\phi_t$. The
conditional means are the same expressions with $\boldsymbol\tau$ in
place of $\hat{\boldsymbol\tau}$. The probability limits replace $n_C$
and $n_U$ by $\pi_C$ and $\pi_U$.
\end{corollary}

With a single bin, cohort $C$'s coefficient is the simple average
$\bar{\hat\tau}_C$ of its saturated estimates, and it is centred on the
simple average $\bar\tau_C$ of its treatment effects, whatever the shape of its path. The restricted treated cohort thus keeps its post-hoc average and
passes its misfit on to the other treated cohorts. Their bias is the same for every cohort, whatever its adoption period. It arises only in
the periods $t\ge C$, where it is the fraction $n_C/(n_C+n_U)$ of cohort $C$'s misfit, with the opposite sign, and it is zero if and
only if the restriction holds for $C$. The factor $n_C/(n_C+n_U)$ is the share of cohort $C$ among the units without a cell
indicator in the periods $t\ge C$. In the general formula of Section~\ref{sec:rls}, the matrix $[R(X'MX)^{-1}R']^{-1}$ combines the restrictions on all cohorts. When only the last cohort is restricted, the formula reduces to this single factor. The bin coefficient does not reveal the leakage, since it equals the average of the saturated estimates
however large the leakage is. The leakage shows only against the
saturated estimates, or in a test of cohort $C$'s restriction
(Section~\ref{sec:restriction-tests}).

\paragraph{When the leakage matters.} The factor $n_C/(n_C+n_U)$ is small
when the restricted treated cohort is small relative to the never-treated
group, and large when most units are eventually treated. When later treated cohorts exist, the share of a binned cohort among the
units without a cell indicator in period $t$,
$n_C/\big(n_C+n_U+\sum_{h>t}n_h\big)$, plays the same role
(Appendix~\ref{app:one-cohort-closed}).

\paragraph{Weighted regressions.} With unit weights that do not change
over time, such as population, the moment matrix of weighted least
squares is that of Lemma~\ref{lem:xmx} with each cohort size, and $N$,
replaced by total weights. Theorems~\ref{thm:leakage}
and~\ref{thm:one-cohort} and Corollary~\ref{cor:last-treated} then hold
for the weighted estimates, with the same replacement.
The coefficient of a single bin remains the simple average of its
saturated estimates.

\paragraph{One binned cohort at any adoption period.} When a single
treated cohort $C$ is binned into one bin, the period normal equations
behind Theorem~\ref{thm:leakage} have a closed-form solution
(Theorem~\ref{thm:one-cohort} in Appendix~\ref{app:one-cohort-closed}).
Binning $C$ moves no estimate before cohort $C$ adopts, and no unit effect of $C$ or of an earlier treated cohort. Every earlier cohort's estimate in a period
$t\ge C$ shifts by $-(\tilde f_t-\hat f_t)$. The estimates of a later treated cohort shift also because its unit effects change, by the average error of
the period effects over those of its pre-treatment periods that lie in $C$'s bin. The errors of the period effects
can be computed recursively in calendar time, from
the saturated estimates of $C$'s path alone. The bin coefficient is itself an aggregate of $C$'s
cells, with weights fixed by the design. The weights are equal when $C$ is the
last treated cohort (Corollary~\ref{cor:last-treated}), and in
general unequal when later treated cohorts exist. Coarsening reports this aggregate and, in addition, moves the estimates of the other
treated cohorts. Post-hoc aggregation leaves the cell estimates unchanged
and uses weights that the researcher chooses.

\subsection{Coarsening across treated cohorts: the event-study regression}
\label{sec:restricted-agg}

Instead of averaging the cells of relative period $e$ after the
regression, one can coarsen them across treated cohorts inside it, as the event-study regression does. It replaces the
indicators $\mathbf{1}_{it}(g,g+e)$, $g\in \mathcal G_e$, by their sum
$\mathbf{1}[G_i\le T,\ t-G_i=e]$. Written with its estimates and residuals, the event-study
regression is
\begin{equation}
y_{it}=\sum_{e\ge0}\tilde\theta_e\,\mathbf{1}[G_i\le T,\ t-G_i=e]+\tilde c_i+\tilde f_t+\tilde u_{it} .
\label{eq:es-regression}
\end{equation}
Its coefficient $\tilde\theta_e$ is the counterpart of the post-hoc
aggregate $\theta_e$. The regression imposes the homogeneity restriction
$R_H\boldsymbol\tau=0$, equal treatment effects across treated cohorts at
each relative period. For each $e$, $R_H$ has one row for
each pair of consecutive cohorts in $\mathcal G_e$, with entry $+1$ at the cell $(g,g+e)$ of the earlier cohort, $-1$ at the cell of the later cohort, and $0$ elsewhere. This is the restriction matrix of Section~\ref{sec:rls} with
the roles of treated cohorts and treatment periods exchanged. By the
proof of Lemma~\ref{lem:rank-coarse}, \eqref{eq:es-regression} is
identified under Assumption~\ref{ass:rank}, and its estimate in
cell-by-cell form is
$(I-A_HR_H)\hat{\boldsymbol\tau}$, where $A_H$ is the matrix $A$ of
\eqref{eq:restricted-formula} built from $R_H$.

\begin{corollary}[Weights of the restricted event-study coefficients]
\label{cor:restricted-weights}
Let Assumption~\ref{ass:rank} hold, and let
$\mathrm{E}[u\mid X]=0$. In every sample, the coefficient of
\eqref{eq:es-regression} at relative period $e$ is
$\tilde\theta_e=\tilde\omega_e'\hat{\boldsymbol\tau}$, and its conditional
mean is $\tilde\omega_e'\boldsymbol\tau$. The weight vector
$\tilde\omega_e$ is fixed by the design: it is any row of $I-A_HR_H$ for a cell of
relative period $e$. Unlike the weights of an aggregate, some of its
entries can be negative. For every $e'$,
\begin{equation}
\sum_{g\in \mathcal G_{e'}}\tilde\omega_e(g,g+e')=\begin{cases}1 & \text{if } e'=e,\\ 0 & \text{if } e'\ne e.\end{cases}
\label{eq:restricted-weights}
\end{equation}
Consequently, with $\theta_{e'}$ the event-study aggregate at $e'$,
\[
\mathrm{E}[\tilde\theta_e\mid X]=\sum_{g\in \mathcal G_e}\tilde\omega_e(g,g+e)\,\tau(g,g+e)
+\sum_{e'\ne e}\ \sum_{g\in \mathcal G_{e'}}\tilde\omega_e(g,g+e')\big(\tau(g,g+e')-\theta_{e'}\big).
\]
The restricted coefficient is thus centred on a combination of two parts. The first is the treatment effects at
relative period $e$, with weights summing to one. The second is the deviations
of the treated cohorts' treatment effects from their aggregate at every other relative
period. In every sample the same identity holds with the estimates
in place of the treatment effects. Any other value
common to the treated cohorts at $e'$ could replace $\theta_{e'}$, since the
weights at $e'$ sum to zero. The coefficient is centred on $\xi(e)$
whenever $\tau(g,s)=\xi(s-g)$, and its centre is unaffected by the
treatment effects at $e'\ne e$ whenever those are homogeneous across treated cohorts.
\end{corollary}

The weights $\tilde\omega_e$ are the weights of Propositions~1 and~3 of
\citet{SunAbraham2021} for this specification. The weights on the cells of relative period $e$ sum to one, and those on the cells of every other
included relative period sum to zero. If the treated cohorts have the same treatment effect at another relative period, the zero-sum weights cancel it. If they do not, part of
the difference enters the coefficient at $e$. This is the contamination of the event-study regression. The restricted least-squares
form adds that the weights are rows of $I-A_HR_H$, computable from the
design. The corollary is stated for the regression
without leads. The propositions of \citet{SunAbraham2021} also cover specifications
with leads and with binned endpoints, in which the weights on the excluded
relative periods sum to minus one. By Proposition~\ref{prop:coarsen-any}
with $R_H$ in place of $R$, the restricted estimate is less variable than
the saturated estimates, by the amount \eqref{eq:var-reduction}.

The post-hoc aggregate uses only the cells of its own relative period,
with nonnegative weights, so it stays within the range of their treatment
effects (Remark~\ref{rem:agg-shows}(i)). The event-study coefficient uses the cells
of every relative period. If the cohorts share one path, the event-study coefficient is the more precise of the two
(Proposition~\ref{prop:restricted-dominates}).
Section~\ref{sec:running-coarsen} computes the weights of the event-study coefficients in the running
example.

\subsection{The size of the never-treated group}
\label{sec:nevertreated-main}

The cohort sizes enter every restricted estimand and every variance
through $X'MX$. The never-treated units enter $X'MX$ only through the
total number of units, in the term that links treated cohorts through the
period effects (Lemma~\ref{lem:xmx}). The size of the never-treated group therefore
matters only through the estimation of the period effects.
Theorem~\ref{thm:never-treated} in Appendix~\ref{sec:never-treated} gives
the consequences as the never-treated group grows with the treated
cohorts fixed.

First, the estimands of the post-hoc aggregates do not depend on the size of the never-treated group, and under spherical
errors no variance increases as the group grows. Second, the leakage of coarsening, which passes
entirely through the period effects, vanishes at the rate $n_R/n_U$ of
Theorem~\ref{thm:leakage}(ii). The bin coefficient itself tends to the simple average
$\bar\tau_C$ of the cohort's treatment effects, and so it still hides their dynamics. Third, the negative weights of RTWFE vanish, and its
weights tend to the variance weights of \citet{GoodmanBacon2021} for the
comparisons with the never-treated group.

Fourth, the contamination of the event-study regression does not vanish. This regression leaves no cohort a level of its own. If a cohort's treatment effects differ from the common path on average, its unit effects absorb
part of the difference, however large the
never-treated group is, and the coefficients remain contaminated. The contamination vanishes in the limit only if each cohort's deviations from the event-study aggregate sum to zero
over its treatment periods, and it can even grow with the
never-treated group. In applications the never-treated share is fixed and
below one, and the bias of every restricted regression is then an
asymptotic bias, which does not disappear as the sample grows
(Theorem~\ref{thm:asymp-leakage}).

\subsection{Running example}
\label{sec:running-coarsen}

Coarsening cohort $\ell$, the last-treated cohort, replaces its two cell
indicators by a single bin indicator. Corollary~\ref{cor:last-treated}
gives every coarsened estimate from the saturated ones, without running
the coarsened regression. Cohort $\ell$'s bin coefficient is the average
of its saturated estimates, $\tfrac12(21.0+30.6)=25.8$, which leaves the
residuals $-4.8$ in period $3$ and $+4.8$ in period $4$. The period
effects in periods $3$ and $4$ move by the share
$n_\ell/(n_\ell+n_U)=\tfrac12$ of these residuals, that is, by $-2.4$ and
$+2.4$. Cohort $k$'s estimates in those periods move by the opposite
amounts:
\[
\big(\tilde\tau(k,2),\tilde\tau(k,3),\tilde\tau(k,4)\big)=(3.5,\ 6.0+2.4,\ 11.2-2.4)=(3.5,\ 8.4,\ 8.8).
\]
The saturated estimates of cohort $k$'s treatment effect rise by $2.5$ and then by
$5.2$. The coarsened estimates rise by $4.9$ and then by only $0.4$, as if
cohort $k$'s treatment effect had stopped growing. With the treatment effects in place of the
estimates, the same steps give the conditional means $(4,10,10)$, against
the true treatment effects $(4,8,12)$. Cohort $\ell$'s growth of $8$ between its two
treatment periods is averaged away in its bin. Through the period effects, half of this growth appears in the estimates of cohort $k$, with the opposite sign. The misfit is
$m_R=4.8\sqrt2\approx6.79$. Because $n_\ell=n_U$, this misfit is also the
bound of Theorem~\ref{thm:leakage}(ii) on the movement of the period
effects. The period effects move by half of it, $3.39$, the share
$n_U/(n_\ell+n_U)$ of Corollary~\ref{cor:last-treated}. A researcher who sees only the coarsened
regression has no sign of the bias in cohort $k$'s estimates, because cohort $\ell$'s bin coefficient is exactly
the average of its saturated estimates.

\paragraph{The event-study regression
(Corollary~\ref{cor:restricted-weights}).} Imposing
$\tau(k,2)=\tau(\ell,3)$ and $\tau(k,3)=\tau(\ell,4)$ in the regression
gives the coefficients $16.13$, $18.62$ and $14.44$ at $e=0,1,2$. These
coefficients are centred on $\tfrac{1099}{67}\approx16.40$,
$\tfrac{1277}{67}\approx19.06$ and $\tfrac{1024}{67}\approx15.28$, whereas
the post-hoc targets are $13$, $19$ and $12$. Two-stage
difference-in-differences with the same restriction returns the post-hoc
path itself, $12.25$, $18.30$ and $11.20$. The two-step estimate of
Theorem~\ref{thm:leakage}, $14.355$, $20.405$ and $19.620$, differs from
both, because the restriction leaves no cohort a level of its own. At $e=2$ only
cohort $k$ is observed, yet in every sample
\[
\tilde\theta_2=\hat\tau(k,4)+\tfrac{11}{67}\big(\hat\tau(\ell,3)-\hat\tau(k,2)\big)+\tfrac1{67}\big(\hat\tau(\ell,4)-\hat\tau(k,3)\big)
=11.2+\tfrac{11}{67}(17.5)+\tfrac1{67}(24.6)\approx14.44.
\]
The regression attributes to cohort $k$ at $e=2$ an effect that
is inflated by cohort $\ell$'s larger treatment effects at the other relative
periods, by $\tfrac{220}{67}\approx3.3$ in expectation. RTWFE
gives $\tilde\tau=16.88$, centred on $\tfrac{86}5=17.2$, with weights
$(\tfrac25,0,0,\tfrac3{10},\tfrac3{10})$ on the five cells. It puts no
weight at all on cohort $k$'s effects in periods $3$ and
$4$.\replication{1\_running\_example.py}

\section{Implications for reporting}
\label{sec:what-to-report}

The results of the previous two sections concern
estimands, so they hold for any estimator of the cells and persist in
large samples. This section draws the implications for reporting. It begins with the cell estimates, which require no restriction
on the treatment effects, turns to averages of them, and ends with regressions that impose a restriction.

\paragraph{The cell estimates.} The array of cell estimates
$\hat\tau(g,t)$ can be plotted as one line per treated cohort, against
calendar or relative period, with confidence bands at the level of
assignment (Figures~\ref{fig:running-calendar} and~\ref{fig:app-divorce}).
Such a plot imposes no restriction, and it shows the precision of every
cell, including the wide bands of sparse cells.

\paragraph{Pre-specified aggregates, with their diagnostics.} Where one
number for each relative period, or for the whole
policy, is needed, the researcher can report an aggregate of the cell
estimates with weights chosen before looking at the estimates, such
as the event-study or overall aggregates of Section~\ref{sec:agg-setup}.
Such an aggregate states exactly what it summarizes. It leaves the cell
estimates unchanged, its weights are nonnegative, and its estimand does
not depend on whether any restriction holds. We take post-hoc
aggregation as the default, as \citet[Sect.~7]{Wooldridge2025} does. Two diagnostics should accompany the aggregate. For an event-study path, the first diagnostic is the composition terms and their
standard errors (Proposition~\ref{prop:es-decomp}). The second is the
test of the restriction under which the aggregate describes each treated cohort that it
averages (Section~\ref{sec:restriction-tests}). For a point of the event-study path, this is the test that the treated cohorts have equal treatment effects at that
relative period. Its statistic measures the dispersion of the treatment effects in units of their sampling error and can be reported beside the point in the plot.

\paragraph{Restricted estimation.} Imposing the restriction inside the
regression, whether by coarsening, by the event-study regression or by
RTWFE, gives the more precise estimate when the restriction
holds. In that case restricted least squares is the best linear estimator
among those that are unbiased under the restriction. This class
contains every post-hoc aggregate whose estimand equals the target under
the restriction (\citealp[Theorem~1]{BorusyakJaravelSpiess2024};
Proposition~\ref{prop:restricted-dominates}). When the restriction fails,
however, the restricted estimate is biased by the treatment effects of other
treated cohorts and other relative periods (Section~\ref{sec:coarsening}).
Restricted estimation is therefore useful to a researcher who has reasons outside the data to believe
that the restriction holds. The restricted estimate should be
reported alongside the post-hoc aggregate and the test of the restriction.

\paragraph{Inference.} Inference belongs at the level of assignment
\citep{AbadieEtAl2023}. In our simulated panels treatment is assigned to units, and
standard errors are clustered by unit. Cluster-robust intervals
under-cover when a treated cohort has few clusters, as when one or a few
states adopt a policy. The literature offers four types of procedure for few treated clusters:
\begin{itemize}[leftmargin=*,itemsep=1pt]
\item the wild cluster
bootstrap \citep{CameronGelbachMiller2008,MacKinnonNielsenWebb2023};
\item randomization inference \citep{MacKinnonWebb2020};
\item procedures that
estimate the treated clusters' noise from the control clusters
\citep{ConleyTaber2011,FermanPinto2019};
\item procedures that allow a few
heterogeneous clusters
\citep{IbragimovMuller2016,CanayRomanoShaikh2017,Hagemann2025}.
\end{itemize}
These procedures mostly test a single parameter, whereas the restrictions
behind most summaries are joint. Section~\ref{sec:assignment-tests} gives
a joint test at the level of assignment, which
Section~\ref{sec:app-divorce} uses throughout. Some standard
errors of aggregates treat the cohort-share weights as fixed, as
Proposition~\ref{prop:agg-estimate} does by conditioning on the treated cohorts.
Such standard errors are conditional on the cohort sizes. Unconditional standard errors also
account for the estimation of the shares \citep[Sect.~7]{Wooldridge2025}.

\subsection{Testing the restriction behind a summary}
\label{sec:restriction-tests}

Each summary equals the treatment effects it summarizes when a particular linear
restriction $R\boldsymbol\tau=0$ on the cell effects holds
(Table~\ref{tab:restrictions}). A test of that restriction, computed from
the saturated estimates, should be reported beside the summary.
The test itself is classical. What we add is the restriction that each summary requires in a staggered design.

\paragraph{The restrictions.} The cell estimates and every post-hoc
aggregate answer questions about the cells in the data and need no
restriction (Section~\ref{sec:agg-setup}). A restriction is needed only
to extrapolate:
\begin{itemize}[leftmargin=*,itemsep=1pt]
\item Only early adopters identify the long-horizon points of the event-study path.
Reading these points as the path of later adopters
requires homogeneity at those horizons.
\item Reading $\theta^O$ as every
treated cohort's treatment effect requires equal cohort averages.
\item Reading
a step of the path as a change in the effect requires a zero composition
term.
\end{itemize}
A restriction imposed inside the regression matters more, because a false restriction also biases the coefficients of cells that the
restriction does not involve (Section~\ref{sec:coarsening}).
Table~\ref{tab:restrictions} lists, for each summary, the condition under
which it describes every cohort's treatment effects and the number $q$ of
rows of $R$.

Consider a target $\rho'\boldsymbol\tau$ of a restricted regression, such as an
aggregate. By (R1), the restricted estimate is unbiased when the restriction holds.
It is also unbiased, whether or not the restriction holds, when the design \emph{insulates} the
target from it, that is, when $\rho'(X'MX)^{-1}R'=0$ (Corollary~\ref{cor:when-correct}). When a single cohort $C$ is coarsened,
for instance, every period effect and every cell effect before period $C$
is insulated (Theorem~\ref{thm:one-cohort}(i)). No anticipation is itself
a restriction, which sets the treatment effects in the pre-treatment periods to zero. The
pre-trend test of Section~\ref{sec:other-tests} tests this restriction.

\begin{table}[htbp]
\centering
\caption{The restriction behind each summary}
\label{tab:restrictions}
\small
\begin{tabular}{@{}p{0.30\textwidth}p{0.36\textwidth}p{0.14\textwidth}p{0.12\textwidth}@{}}
\toprule
Summary & Describes every cohort's treatment effects if & Restrictions $q$ & Result\\
\midrule
bin coefficient of a coarsened cohort $C$, and every other coarsened estimate & $C$'s effects are equal across its periods: $\tau(C,t)=\tau(C,t+1)$, $C\le t<T$ & $T-C$ & Thm~\ref{thm:leakage}\\[4pt]
event-study aggregate $\theta_e$ at one $e$ & the treated cohorts observed at $e$ have equal treatment effects: $\tau(g,g+e)=\tau(h,h+e)$ & $|\mathcal G_e|-1$ & Rem~\ref{rem:agg-shows}(i)\\[4pt]
event-study path; event-study regression $\tilde\theta_e$ & the same at every $e$: $R_H\boldsymbol\tau=0$ & $\sum_e(|\mathcal G_e|-1)$ & Cor~\ref{cor:common-paths}, Cor~\ref{cor:restricted-weights}\\[4pt]
change $\theta_{e+1}-\theta_e$ read as dynamics & no composition term: $\theta_e^{\mathrm{stay}}=\tau(T-e,T)$ & $1$ & Prop~\ref{prop:es-decomp}\\[4pt]
overall effect $\theta^O$ read as each cohort's average & equal cohort averages: $\bar\tau_g=\bar\tau_h$ & $K-1$ & Rem~\ref{rem:agg-shows}(ii)\\[4pt]
RTWFE $\tilde\tau$ & all cell effects equal & $\sum_g(T-g+1)-1$ & (R1)\\
\bottomrule
\end{tabular}
\par\vspace{4pt}
\begin{minipage}{0.92\textwidth}
\footnotesize\raggedright
\textit{Notes:} Each restriction is $R\boldsymbol\tau=0$ on the cell effects
of the saturated regression
$y_{it}=\sum_g\sum_{s\ge g}\tau(g,s)\,\mathbf{1}_{it}(g,s)+c_i+f_t+u_{it}$.
The number of rows of $R$ is $q$, and
Proposition~\ref{prop:restriction-test} gives the test of the restriction.
Except for the event-study regression, the condition is also necessary
for the summary to describe every cohort's treatment effects.
\end{minipage}
\end{table}

\paragraph{The test.} Let $\mathrm{SSR}$ and
$\nu=NT-N-(T-1)-\sum_g(T-g+1)$ be the residual sum of squares and degrees
of freedom of the saturated regression, $\hat\sigma^2=\mathrm{SSR}/\nu$,
and $\mathrm{SSR}_R$ the residual sum of squares of any regression
restricted by $R\boldsymbol\tau=0$ (coarsened, event-study or RTWFE). The
usual $F$ and Wald tests apply (\citealp[Sect.~4b.2]{Rao1973};
\citealp{Greene2018}).

\begin{proposition}[Testing a restriction on the cell effects]
\label{prop:restriction-test}
Let Assumption~\ref{ass:rank} hold, let $R$ have $q$ linearly
independent rows, and let
\begin{equation}
F=\frac{(R\hat{\boldsymbol\tau})'\big[R(X'MX)^{-1}R'\big]^{-1}R\hat{\boldsymbol\tau}}{q\,\hat\sigma^2},\qquad
\lambda=\frac{(R\boldsymbol\tau)'\big[R(X'MX)^{-1}R'\big]^{-1}R\boldsymbol\tau}{\sigma^2}.
\label{eq:restriction-F}
\end{equation}
\begin{enumerate}[label=(\roman*),leftmargin=*,itemsep=2pt]
\item In every sample, $F=\big((\mathrm{SSR}_R-\mathrm{SSR})/q\big)/\hat\sigma^2$.
\item If $u\mid X\sim N(0,\sigma^2I)$, $F$ is noncentral $F(q,\nu)$ with
  noncentrality $\lambda$, which gives an exact test of size $\alpha$.
\item Under Assumption~\ref{ass:asymp}, with $\hat V$ a consistent
  cluster-robust estimate of $\mathrm{Var}(\hat{\boldsymbol\tau}\mid X)$,
  the Wald statistic
  \begin{equation}
  W=(R\hat{\boldsymbol\tau})'\big[R\hat VR'\big]^{-1}R\hat{\boldsymbol\tau}
  \label{eq:wald-stat}
  \end{equation}
    converges in distribution to $\chi^2_q$ under $R\boldsymbol\tau=0$.
\end{enumerate}
\end{proposition}

\paragraph{Reading a rejection.} A rejection does not say which treated cohorts or
periods violate the restriction. The saturated estimates show this.
If the violations are concentrated at a few relative periods, the
restriction can be imposed at the others only (Proposition~\ref{prop:coarsen-any} with fewer rows
of $R$).

\subsection{Testing at the level of assignment}
\label{sec:assignment-tests}

When treatment is assigned to states and some treated cohort has few
states, both the $F$ test and the clustered Wald test of Proposition~\ref{prop:restriction-test} fail. The
$F$ test needs serially uncorrelated errors
\citep{BertrandDufloMullainathan2004}. Clustering by county omits the
state shocks \citep{Moulton1990}. Clustering by state fails for a
mechanical reason. When clusters
are nested in treated cohorts, the normal equations of a cohort's cells make the
scores of its clusters on those cells sum to zero. The contribution of
these clusters to the clustered variance therefore has rank at most one less than
the number of the cohort's clusters. When a cohort consists of a single
cluster, as a single unit or a single state does, that cluster's score on
the cohort's cells is identically zero. The variance of a contrast within
the cohort is then estimated from the other clusters alone, which omits
the cohort's own noise. The Wald statistic diverges as the number of
other clusters grows
\citep{ConleyTaber2011,MacKinnonWebb2017,MacKinnonWebb2018}. In the
county minimum-wage panel distributed with the software of
\citet{CallawaySantAnna2021}, where the $2004$ cohort is a single state,
all three tests reject true restrictions on this cohort too often (Appendix~\ref{app:testing}).

When every treated cohort
that a restriction involves has many clusters, the clustered Wald test
remains the natural choice. Two refinements correct its size when the number of clusters is moderate. The first combines the
bias-reduced linearization of \citet{BellMcCaffrey2002}, known as CR2, with the approximate Hotelling
test of \citet{PustejovskyTipton2018}. The second is the wild cluster restricted
bootstrap (WCR) \citep{CameronGelbachMiller2008,MacKinnonNielsenWebb2023}. The
test that we develop below is for the other case, in which some cohort has
few clusters.

Treatment dates are assigned to
clusters $j=1,\dots,J$, the states in the divorce-law application or the
units themselves. Cluster $j$ has $n_j$ units, all in cohort $G_j$, and
$\boldsymbol\varepsilon_j$ is the $T$-vector of their mean errors. Every
regressor of the saturated regression varies only by cohort and period,
so the estimation error is a sum of contributions of the clusters:
\begin{equation}
\hat{\boldsymbol\tau}-\boldsymbol\tau=\sum_{j=1}^{J}L_j\boldsymbol\varepsilon_j,\qquad
L_j=n_j\,(X'MX)^{-1}\Gamma_{G_j}M_T ,
\label{eq:cluster-rep}
\end{equation}
where $M_T$ is the period-demeaning matrix of Section~\ref{sec:notation}, and $\Gamma_h$ is the matrix
with $T$ columns whose entry for cell $(g,s)$ and period $t$ is
$(\mathbf{1}[h=g]-n_g/N)\,\mathbf{1}[t=s]$
(Appendix~\ref{app:proof-assignment}). Column $t$ of $L_j$ is the change
in $\hat{\boldsymbol\tau}$ when every outcome of cluster $j$ in period $t$
rises by one. The matrix $L_j$ depends on the cluster only through the size of the cluster and its
cohort. Equation \eqref{eq:cluster-rep} and the test below do not hold in regressions with covariates or
group-by-period effects. With unit-specific polynomial trends they hold
with $M_T$ replaced by the matrix that removes the polynomial from each
unit's $T$-vector (Appendix~\ref{app:proof-assignment}). A treated cohort
with a single cluster contributes one vector $\boldsymbol\varepsilon_j$,
whose covariance matrix cannot be estimated from that cluster alone. The
test therefore pools the covariance matrix across treated cohorts, under the following model,
which replaces Assumption~\ref{ass:asymp} in this section.

\begin{assumption}[Clusters]
\label{ass:clusters}
Treatment dates are assigned to clusters, and the units of a cluster belong to
its cohort. Given the treated cohorts and the cluster sizes, the vectors
$\boldsymbol\varepsilon_j$ of the clusters' mean errors are independent
with mean zero. In the \emph{pooled model} the vectors $\boldsymbol\varepsilon_j$ have a common covariance matrix
$\Lambda$. In the \emph{size model} the covariance matrix of $\boldsymbol\varepsilon_j$ is
$\Lambda_A+\Lambda_B/n_j$. The first term comes from a shock common to the cluster's units. The second comes from
the average of the units' own errors, which are independent with covariance matrix
$\Lambda_B$.
\end{assumption}

\paragraph{The pooled-covariance test.} The test proceeds in four steps.
\begin{enumerate}[label=(\arabic*),leftmargin=*,itemsep=1pt]
\item For each cluster, let $\mathbf d_j=M_T(\bar{\mathbf y}_j-\bar{\mathbf y}_{(G_j)})$,
    where $\bar{\mathbf y}_j$ is its $T$-vector of mean outcomes and
  $\bar{\mathbf y}_{(G_j)}$ the average of $\bar{\mathbf y}_{j'}$ over the
  clusters $j'$ of $j$'s cohort. A cluster alone in its cohort has
  $\mathbf d_j=0$.
\item Let $\hat\Lambda=\nu_J^{-1}\sum_j\mathbf d_j\mathbf d_j'$, with
  $\nu_J=J-K-1$, the number of clusters minus the number of treated cohorts, the
  never-treated group included.
\item Let $\hat V_\Lambda=\sum_jL_j\hat\Lambda L_j'$, and let $W$ be the
  Wald statistic \eqref{eq:wald-stat} computed with $\hat V_\Lambda$.
\item Reject $R\boldsymbol\tau=0$ at level $\alpha$ when
  $\frac{\nu^*-q+1}{\nu^*q}\,W$ exceeds the $1-\alpha$ quantile of
  $F(q,\nu^*-q+1)$, with $\nu^*$ the degrees of freedom of
  Appendix~\ref{app:proof-assignment}, equal to $\nu_J$ when the
  restriction is separable.
\end{enumerate}
The \emph{size-weighted version} of the test takes
$\mathbf d_j=n_j^{1/2}M_T(\bar{\mathbf y}_j-\bar{\mathbf y}^{w}_{(G_j)})$ in
step~(1), where $\bar{\mathbf y}^{w}_{(G_j)}$ is the average of the
$\bar{\mathbf y}_{j'}$ of $j$'s cohort weighted by the sizes $n_{j'}$, and
it takes $\hat V_\Lambda=\sum_jL_j\hat\Lambda L_j'/n_j$ in step~(3).

The estimate $\hat\Lambda$ is built from the deviations of each cluster
from its cohort's mean, so it involves no mean parameter (cell, unit or
period effects, or pre-trends). One estimate therefore serves every restriction
and both classes of estimators. In particular,
$(\boldsymbol\omega'\hat V_\Lambda\boldsymbol\omega)^{1/2}$, with $\nu^*$
degrees of freedom, is the standard error of any aggregate
$\boldsymbol\omega'\hat{\boldsymbol\tau}$. A restriction is
\emph{separable} if there are a $q\times T$ matrix $S$ and numbers $a_g$,
one for each treated cohort, such that $RL_j=n_ja_{G_j}S$ for every cluster. In
the never-treated class of estimators, every restriction on a single
cohort's path, such as a flat path, bins, or the cohort's leads, is
separable. In either class, every restriction is separable when there
is a single treated cohort.

\begin{proposition}[Exact tests with one cluster per cohort]
\label{prop:exact-pooled}
Let the restriction be separable, and let $\nu_J\ge q$.
\begin{enumerate}[label=(\roman*),leftmargin=*,itemsep=1pt]
\item Suppose that the $\boldsymbol\varepsilon_j$ are independent $N(0,\Lambda)$,
  with the same $T\times T$ matrix $\Lambda$ for every cluster, that cluster
  sizes are equal within each treated cohort, and that $S\Lambda S'$ is nonsingular.
  Then, under $R\boldsymbol\tau=0$,
  \[
  \frac{\nu_J-q+1}{\nu_Jq}\,W\sim F(q,\nu_J-q+1).
  \]
\item If the $\boldsymbol\varepsilon_j$ are independent
  $N(0,\Lambda_B/n_j)$ and $S\Lambda_BS'$ is nonsingular, the same holds
  for the statistic $W$ of the size-weighted version, whatever the cluster
  sizes.
\end{enumerate}
Both parts hold whatever the covariance matrix, and therefore under any serial correlation. Both parts hold
for any number of clusters per cohort, one included.
\end{proposition}

In case~(i), $W$ is Hotelling's $T^2$ statistic for a linear hypothesis on
the $K+1$ cohort means of the clusters' mean vectors, with the pooled
within-cohort matrix on $\nu_J$ degrees of freedom. This is the classical
exact test of a linear hypothesis in a one-way multivariate analysis of
variance (\citealp{Hotelling1931}; \citealp[Sect.~8b.2]{Rao1973}). Hotelling's test allows a
group with a single member, because the covariance matrix is estimated from the other
groups. \citet{DonaldLang2007} use the scalar version of Hotelling's test for
difference-in-differences with few groups. Equation
\eqref{eq:cluster-rep} extends the test to joint restrictions on the
cells, for both classes of estimators, with one covariance estimate for all restrictions.

The condition that
every cluster's mean errors share one matrix $\Lambda$ is restrictive when cluster sizes differ. Unless the errors of a cluster's units are
perfectly correlated, the variance of their mean falls as the cluster
grows. The pooled model therefore needs clusters of equal size, across treated
cohorts as well as within them. Part~(ii) covers the opposite case of
the size model of Assumption~\ref{ass:clusters}, independent unit errors and no common shock, in which the cohort means must be weighted by size. In
this case, the unweighted deviations of step~(1), which make part~(i)
exact, are too large on average, and the pooled version under-rejects
(Appendix~\ref{app:testing}).

With both a common shock and unit errors, neither version is exact. Suppose that
$\mathrm{Var}(\boldsymbol\varepsilon_j)=v_j\Lambda$ for positive numbers
$v_j$. The estimator weights the clusters of a treated cohort by $n_j$, and these
weights are proportional to the generalized least-squares weights $1/v_j$
only when $v_j$ is constant or proportional to $1/n_j$. Otherwise the
cohort averages that enter $R\hat{\boldsymbol\tau}$ are not independent of
the deviations from which $\hat\Lambda$ is computed, and the proof of Proposition~\ref{prop:exact-pooled} fails.
The size-weighted version can then over-reject when common shocks matter,
and the pooled version under-reject when unit noise matters. If the size-weighted version rejects and the pooled version
does not, the two versions together do not tell whether the restriction is false, because the correct $p$-value need not lie between their two $p$-values.

With enough clusters, the data can determine how much of the noise comes from common shocks and how much from unit errors. Let $v_j(\mu)=\mu+(1-\mu)\bar n/n_j$, with $\bar n$ the
geometric mean cluster size. Then $\mu$ is the common-shock share of the
mean-error variance of a cluster of size $\bar n$, from $0$ (independent
unit errors) to $1$ (the pooled model). The restricted likelihood of the
within-cohort deviations, with $\Lambda$ profiled out, gives an estimate
$\hat\mu$ (Appendix~\ref{app:proof-assignment}). The \emph{scaled
version} of the test computes the test with $v_j=v_j(\hat\mu)$. It builds
$\hat\Lambda$ from the deviations of $M_T\bar{\mathbf y}_j$ from the
cohort's mean weighted by $1/v_j$, each divided by $v_j^{1/2}$. It
sets $\hat V_\Lambda=\sum_jv_jL_j\hat\Lambda L_j'$. The scaled version equals the pooled version at $\mu=1$ and the size-weighted version at $\mu=0$.

We have no theory for the size of the scaled version. It is not exact when $0<\mu<1$,
even if $\mu$ is known, so we study its size by simulation. In the design of Appendix~\ref{app:testing}, its size is close
to the nominal level for every $\mu$ from $0$ to $1$. With $\mu$ estimated in each
sample, it rejects a true restriction in $4.5$ to $5.7\%$ of samples
for every $\mu$ from $0$ to $1$ and for six restrictions. The pooled version rejects in $0.7$ to
$5.1\%$, and the size-weighted version in $4.1$ to $9.9\%$
(Table~\ref{tab:sim-split}). We recommend the scaled version at the estimate $\hat\mu$. The pooled version ($\mu=1$) and the
size-weighted version ($\mu=0$) then show how much a conclusion depends on the share of the common shocks.

When a treated cohort consists of a single cluster, the test assumes that this cluster has the same
covariance matrix as the other clusters, up to the scale factor $v_j$. One cluster provides no estimate of its own covariance matrix, so
the data cannot check this assumption. If the scale factor of the treated cluster is instead $\kappa$ times the model's value, tests of restrictions
that involve the cohort over-reject when $\kappa>1$ and under-reject when
$\kappa<1$. Tests of restrictions that do not involve the cohort are unaffected. The over-rejection can be large. In the same simulation design, with $\mu=0.5$, suppose that the covariance of the single state of the $2004$ cohort is
twice as large as the others'. The three versions (pooled, size-weighted and scaled) then reject the cohort's true flat path in $14.6$,
$27.2$ and $22.9\%$ of samples. With a
covariance four times as large, they reject in $39.9$, $55.7$ and
$50.8\%$ of samples. True restrictions that compare the cohort with other cohorts,
such as homogeneity at one horizon, are rejected in $7$
to $13\%$ of samples when the covariance is twice as large and in $17$ to $26\%$ when it is four times as large (Appendix~\ref{app:testing}). For
a scalar restriction, the test of \citet{Hagemann2025} replaces the
borrowed covariance by a bound $\eta$ on how many times larger the
standard deviation of the treated clusters' statistic may be than those of
the never-treated clusters' statistics
(Appendix~\ref{app:proof-assignment}).

\paragraph{A placebo check.} The test can be probed by
making each never-treated cluster in turn a placebo cohort, whose true effects are zero. A valid test rejects for about a share $\alpha$ of the
placebo cohorts. The check supports the test only if the treated cluster is exchangeable with the
never-treated ones, which it cannot show. In the minimum-wage panel,
Illinois alone forms the $2004$ cohort. We drop Illinois and make each
never-treated state in turn the $2004$ cohort. The true path of each placebo cohort is flat, because the state was never treated. The Wald test
clustered by county rejects the flat path for $6$ of the $16$ placebo
states, and the Wald test clustered by state rejects it for all $16$.
Both versions of the pooled-covariance test reject it for only one
state, Louisiana, whose placebo path falls by $0.33$ in $2006$
(Appendix~\ref{app:mw-panel}).

\paragraph{Simulation evidence.} Outside the conditions of
Proposition~\ref{prop:exact-pooled}, the reference distribution is
approximate. Appendix~\ref{app:testing} therefore studies the size of the test in
a design calibrated to the minimum-wage panel, with state shocks and independent
county errors. For the restrictions that involve the single-state cohort, the $F$ test, the Wald test clustered by county and the Wald test clustered by state all reject too often. The $F$ test rejects a true
restriction in up to $22\%$ of samples, and the Wald test clustered by county in up to $42\%$. The Wald test clustered by state, with or without CR2,
rejects in $29$ to $97\%$ of samples, because it omits the noise of the single state. The wild bootstrap errs in the other direction and rejects in at most $2.5\%$. The
size-weighted version of the pooled-covariance test rejects in $4.2$ to
$9.0\%$ of samples. The pooled version rejects in $1.1$ to $4.4\%$, less than the nominal $5\%$, because the states differ in size. When all states have the same covariance matrix, as the pooled model assumes, the pooled version
rejects in $3.7$ to $5.5\%$, provided that the degrees of freedom are $\nu^*$ and not $\nu_J$.

With a single treated state, all tests have low power. We compare the tests after adjusting their critical values so that each rejects a true restriction in $5\%$ of samples. The
pooled and the size-weighted version then reject a false restriction in $22$ to $45\%$ of samples, when the violation is about as large as the one estimated for the $2004$ cohort. The $F$ test and the Wald test clustered by county reject about as often. Hagemann's test rejects a true restriction in less than $5\%$ of samples, but
with $\eta=2$ it also rejects false restrictions in at most $0.4\%$ of samples.\replication{4\_assignment\_level\_tests.py}

\subsection{Pre-trends and pre-testing}
\label{sec:other-tests}

\paragraph{Pre-trends.} By Proposition~\ref{prop:two-classes}, the SUNAB regression gives the CALSA estimates, and ETWFE is the same regression with every lead set
to zero. ETWFE is thus restricted least squares applied to the SUNAB
regression under zero leads. By \eqref{eq:restricted-formula}, the cell
estimates of the two classes differ, in every sample, by a
linear function of the estimated leads with coefficients fixed by the
design. The usual test that the leads are zero checks parallel
trends and no anticipation. The test asks whether the restriction that turns the
second class into the first, zero leads, is consistent with the data. It tests $\sum_g(g-2)$ restrictions. The pooled-covariance
test of Section~\ref{sec:assignment-tests} applies to these restrictions, and a test of one cohort's leads is separable
(Proposition~\ref{prop:exact-pooled}). Estimating the treatment effects only when the pre-trend test does not reject distorts the
inference on these effects \citep{Roth2022}. \citet{RambachanRoth2023} develop inference
that allows bounded violations of parallel trends.

\paragraph{Pre-testing.} A researcher might report the restricted estimate when the test of the restriction does not reject, and the saturated array
otherwise. This is a pre-test estimator
\citep[Ch.~4]{JudgeBock1978,LeebPoetscher2005}. The coverage of its confidence intervals fails most
when the violation of the restriction is of the order of the sampling error, as
\citet{Roth2022} documents after pre-trend tests. We recommend reporting the
test as a diagnostic beside both the saturated and the restricted
estimates, rather than using it to choose which of the two to report.

\subsection{Running example}
\label{sec:running-report}

In the running example, imposing homogeneity across treated cohorts $k$ and
$\ell$ at each relative period gives the coefficients $16.13$, $18.62$
and $14.44$ of Section~\ref{sec:running-coarsen}. With $\sigma^2=1$,
their variances are $\tfrac{59}{134}\approx0.44$,
$\tfrac{83}{134}\approx0.62$ and $\tfrac{80}{67}\approx1.19$ at
$e=0,1,2$, against $\tfrac12$, $\tfrac{31}{48}\approx0.65$ and $\tfrac54$
for the post-hoc aggregates. The coefficients are thus more precise, but they are centred on $16.40$,
$19.06$ and $15.28$ rather than $13$, $19$ and $12$.
Table~\ref{tab:running-tests} in Appendix~\ref{app:running} tests the
restriction behind each summary of Table~\ref{tab:restrictions}. Every
restriction is rejected at the $1\%$ level, both by the $F$ test of
Proposition~\ref{prop:restriction-test} and by the pooled-covariance test
of Section~\ref{sec:assignment-tests}, with the nine units as clusters
($\nu_J=6$). For joint
homogeneity, the restriction behind the event-study regression, the
statistic is $F=\big((419.75-14.00)/2\big)/0.74\approx275$, far above the
$5\%$ critical value $3.52$ of the exact test. With $\sigma^2=1$, as in the
design, its noncentrality is $\lambda=356$, far above the value $1$
beyond which, by (R3), imposing homogeneity raises the mean-squared-error
matrix. At $e=2$, the squared
bias of $\tilde\theta_2$, $(\tfrac{220}{67})^2\approx10.8$, exceeds its
variance saving, $\tfrac{15}{268}\sigma^2\approx0.06\,\sigma^2$, by two
orders of magnitude.

The pre-trend test does not reject ($p=0.24$, and
$0.12$ with the pooled covariance). The lead for cohort $\ell$ is $1.2$
with standard error $0.98$. The two columns of
Table~\ref{tab:running-cells} differ by exactly
$1.2\times\big(-\tfrac12,-\tfrac14,-\tfrac14,\tfrac12,\tfrac12\big)'$,
the fixed linear function of the lead given by
\eqref{eq:restricted-formula}.

A researcher who sees only the summaries cannot tell that the restrictions behind them are false. The bin coefficient of the last-treated cohort and
every aggregate are averages of the saturated estimates, whether or not the restrictions hold. Only the tests reveal the violations.\replication{1\_running\_example.py}

\section{Application: unilateral divorce laws and divorce rates}
\label{sec:app-divorce}

We reproduce the published table of \citet{Wolfers2006}, and we estimate the
saturated regression and the share of a state's noise that is a state-wide shock. We then examine what the event-study path averages and what the
bins do to the estimates.\replication{3\_applications.py}

\subsection{Data and the published bins}
\label{sec:divorce-data}

Unilateral divorce laws allow either spouse to end a marriage without the consent of the other. Between 1969 and 1985,
29 states adopted such laws, in the coding of \citet{Wolfers2006}. Table~2 of that paper regresses the divorce rate,
measured as divorces per 1{,}000 people, on two-year bins of years since adoption, from ``first 2 years'' to ``15
onwards''. The regression has state and year effects (column~1), plus state linear
trends (column~2) and quadratic trends (column~3). It is weighted by state
population and uses an unbalanced panel for 1956--1988 (1{,}631 state-years).
Table~\ref{tab:app-divorce-repro} reproduces all three columns to the
second decimal from the author's data file, standard errors included. The published standard errors assume independent errors with a common variance. Clustered by
state, the level at which the laws are adopted, the standard errors of column~1 are 1.8 to 2.8 times
as large.

\begin{table}[htbp]
\centering
\caption{Wolfers (2006), Table~2: published and reproduced}
\label{tab:app-divorce-repro}
\footnotesize
\setlength{\tabcolsep}{3pt}
\begin{tabular}{@{}lrrrrrr@{}}
\toprule
& \multicolumn{2}{c}{(1) State and year effects} & \multicolumn{2}{c}{(2) Linear trends} & \multicolumn{2}{c}{(3) Quadratic trends}\\
\cmidrule(lr){2-3}\cmidrule(lr){4-5}\cmidrule(l){6-7}
Years since adoption & published & reproduced & published & reproduced & published & reproduced\\
\midrule
first 2 years & 0.27 (0.08) & 0.267 (0.085) & 0.34 (0.06) & 0.342 (0.062) & 0.30 (0.05) & 0.302 (0.054)\\
3--4 & 0.21 (0.09) & 0.210 (0.085) & 0.32 (0.07) & 0.319 (0.070) & 0.29 (0.06) & 0.289 (0.065)\\
5--6 & 0.16 (0.08) & 0.164 (0.085) & 0.30 (0.08) & 0.300 (0.077) & 0.29 (0.08) & 0.291 (0.079)\\
7--8 & 0.16 (0.08) & 0.158 (0.084) & 0.32 (0.08) & 0.322 (0.084) & 0.35 (0.10) & 0.351 (0.097)\\
9--10 & $-0.12$ (0.08) & $-0.121$ (0.084) & 0.08 (0.09) & 0.081 (0.091) & 0.16 (0.12) & 0.161 (0.117)\\
11--12 & $-0.32$ (0.08) & $-0.324$ (0.083) & $-0.10$ (0.10) & $-0.102$ (0.099) & 0.05 (0.14) & 0.047 (0.142)\\
13--14 & $-0.46$ (0.08) & $-0.461$ (0.084) & $-0.20$ (0.11) & $-0.202$ (0.107) & 0.03 (0.17) & 0.031 (0.167)\\
15 onwards & $-0.51$ (0.08) & $-0.507$ (0.080) & $-0.21$ (0.12) & $-0.210$ (0.119) & 0.25 (0.20) & 0.251 (0.205)\\
\bottomrule
\end{tabular}
\par\vspace{4pt}
\begin{minipage}{0.95\textwidth}
\footnotesize\raggedright
\textit{Notes:} Weighted least squares of
$y_{it}=\sum_b\delta_b\,\mathbf 1[t-g_i\in b]+c_i+f_t+u_{it}$, with $y_{it}$ divorces per 1{,}000 people in state $i$
and year $t$, $g_i$ the year of adoption (the paper's coding), bins $b$ of years since adoption (years before adoption
and states that never adopt in the base), state and year effects. Column~2 adds a linear trend for each state, and
column~3 also a quadratic one. Weights: state population; 1956--1988, 1{,}631 state-years, 51 states. Published standard
errors, and those of the reproduction that assume independent errors with a common variance, in parentheses. Clustered by state (CR1 with factor $J/(J-1)$,
$J=51$), the standard errors of column~1 are $0.183$, $0.155$, $0.166$, $0.169$, $0.158$, $0.175$, $0.193$ and
$0.227$. With the further factor $1{,}630/1{,}540$ (state-years less one over state-years less the 91 coefficients),
they are $0.188$ for the first bin, and $1.87$ to $2.90$ times the published ones.
\par Source: \texttt{3\_applications.py}.
\end{minipage}
\end{table}

\begin{figure}[htbp]
\centering
\includegraphics{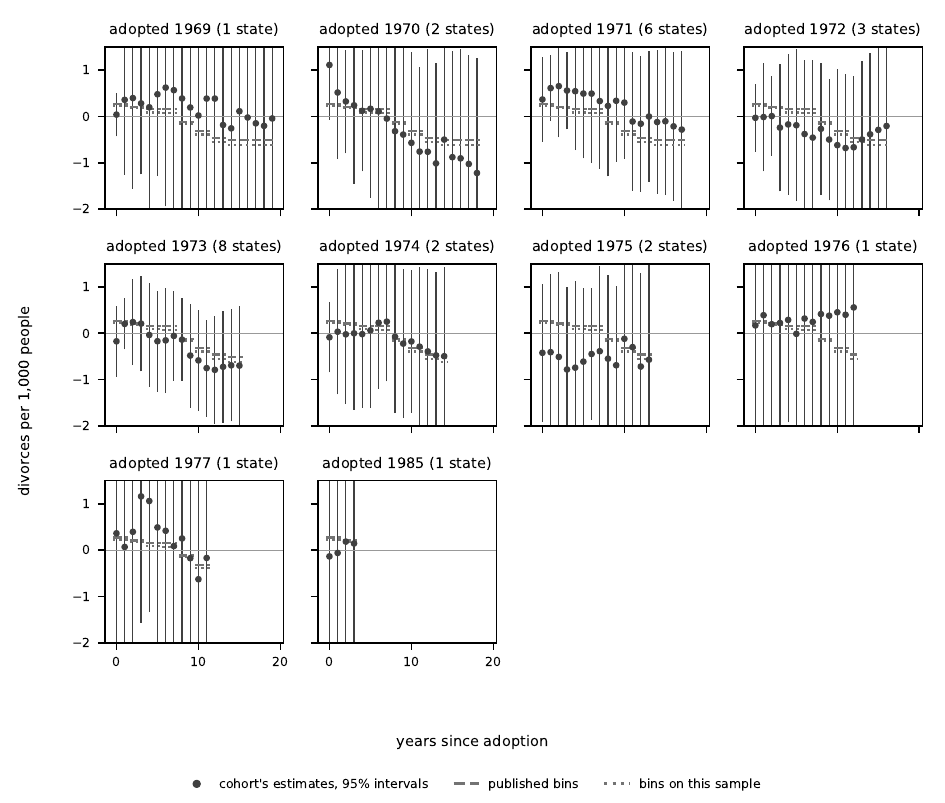}
\caption{Each treated cohort's treatment effect of unilateral divorce on divorces per 1{,}000 people, by years since adoption, from the
saturated regression with state and year effects, 1964--1988, weighted by mean state population. Bars: 95\%
intervals of the scaled version of the pooled-covariance test, at the estimated share of state-wide shocks (Section~\ref{sec:divorce-noise}). Dashed
segments: the published bins of Table~\ref{tab:app-divorce-repro},
column~1. Dotted segments: the bins estimated on this sample. The vertical axis is cut at $-2$ and $1.5$. The
intervals of the single-state treated cohorts extend beyond it.\newline Source: \texttt{3\_applications.py}.}
\label{fig:app-divorce}
\end{figure}

The saturated regression requires a balanced panel, so we use 1964--1988,
which keeps 46 states. Indiana, Louisiana and New Mexico have gaps in
their divorce rates, and Alaska and Oklahoma adopted before 1964. Nineteen
states never adopt. The 27 adopters form ten treated cohorts, from
1969 to 1985, four of them single states. The weights are each state's
mean population over the period, fixed over time as
Section~\ref{sec:leakage-any} requires. Figure~\ref{fig:app-divorce} shows
each cohort's estimates with the published bins and the same bins
estimated on this sample.

\subsection{The share of state-wide shocks in the noise}
\label{sec:divorce-noise}

With four single-state treated cohorts, the intervals and tests use the
pooled-covariance test of Section~\ref{sec:assignment-tests}, whose pooled and size-weighted
versions disagree in these data. The size-weighted version, which lets a state's noise fall in proportion to its population, rejects an
unchanged effect within the bin for the first two years ($p<0.001$) and for the bins 9--10, 11--12, 13--14 and 15
onwards ($p=0.049$, $0.015$, $0.001$ and $0.005$). It also rejects homogeneity at adoption
($p=0.006$). The pooled version, which gives every state the same noise, rejects none of these restrictions. Its
$p$-values for homogeneity lie between $0.92$ and $1.00$ at 18 of the 19 horizons. Such high $p$-values suggest that
the pooled version overstates the variance of the large states.

The pooled version attributes all noise to a state-wide shock, and the size-weighted version attributes all noise to independent unit
errors. The data reject both models. The first piece of evidence is the dispersion of a state's deviations from its
cohort. Across the 42 states that belong to cohorts of two or more states, the logarithm of this dispersion falls with the logarithm of
the state's population, with slope $-0.38$ (s.e.\ $0.18$). Under the pooled model the slope would be $0$, and under independent
unit
errors it would be $-1$. The second piece of evidence is the restricted likelihood of the scaled version, which lets a share
$\mu$ of the noise be a state-wide shock. This likelihood is largest at $\hat\mu=0.67$,
with likelihood-ratio interval $0.47$ to $0.86$. At this value, about $69\%$ of the mean-error variance of the median state
is a state-wide shock. The likelihood ratio is $44.8$ against the size-weighted model and $14.1$ against the pooled model,
both far above the $5\%$ critical value of $3.84$. With state-specific linear or quadratic trends, the estimates of the
share are $0.62$ and $0.64$.

Table~\ref{tab:app-divorce-split} gives the $p$-values of the tests along the range of $\mu$. At $\hat\mu$, no bin
restriction and no equality across treated cohorts at adoption is rejected at the $5\%$ level, and the smallest $p$-value is
$0.156$. By $\mu=0.3$ the rejections of the size-weighted version have
disappeared for all but two restrictions.

We have no theory for the size of the scaled version (Section~\ref{sec:assignment-tests}), so we simulated its size for this application. The simulation has $46$ states, $T=25$, state mean errors
$N(0,v_j(\hat\mu)\hat\Lambda)$ and $2{,}000$ replications, and $\mu$ is
re-estimated in each sample. The tests are those of this section: the eight
bin restrictions, equal treatment effects at adoption without and with
state trends, and the four tests of the path in
Section~\ref{sec:divorce-path}. For every one of these tests, the scaled version rejects a true restriction in $4.7$ to $5.9\%$ of samples. The pooled version rejects in $0.2$ to
$9.1\%$ of samples, and the size-weighted version in $16.9$ to
$64.5\%$.\replication{3\_applications.py} The simulation draws the errors from the fitted model $v_j(\hat\mu)\hat\Lambda$. It therefore shows that estimating $\mu$ causes little distortion when the model
$v_j(\mu)\Lambda$ is correct. It does not show that the model is correct. The evidence for the model is the dispersion slope and the likelihood ratios above. Multiplying the covariance matrix of the four single-state treated cohorts by $2$ or $4$ raises every $p$-value at
$\hat\mu$, so the conclusion does not rest on treating these states as no noisier than the others.

With the estimated share of state-wide shocks, these data do not establish that the treatment effect is heterogeneous within the bins of \citet{Wolfers2006}. A researcher who
assumed independent unit errors, and so used the size-weighted version, would conclude the opposite for five of the eight bins. The data reject that assumption. Every
interval and test below uses the scaled version at $\hat\mu$.

\begin{table}[htbp]
\centering
\caption{Wolfers (2006): $p$-values of the bin restrictions by the share $\mu$ of state-wide shocks}
\label{tab:app-divorce-split}
\small
\setlength{\tabcolsep}{4pt}
\begin{tabular}{@{}lrrrrrrrrr@{}}
\toprule
& \multicolumn{8}{c}{unchanged within the bin} & equal at\\
\cmidrule(lr){2-9}
$\mu$ & first 2 & 3--4 & 5--6 & 7--8 & 9--10 & 11--12 & 13--14 & 15+ & adoption\\
\midrule
0 (size-weighted) & 0.000 & 0.920 & 0.938 & 0.861 & 0.049 & 0.015 & 0.001 & 0.005 & 0.006\\
0.1 & 0.003 & 0.933 & 0.931 & 0.909 & 0.068 & 0.026 & 0.006 & 0.037 & 0.060\\
0.3 & 0.045 & 0.949 & 0.924 & 0.942 & 0.126 & 0.059 & 0.032 & 0.158 & 0.351\\
0.67 ($\hat\mu$) & 0.323 & 0.964 & 0.929 & 0.955 & 0.306 & 0.172 & 0.156 & 0.441 & 0.852\\
1 (pooled) & 0.668 & 0.956 & 0.935 & 0.899 & 0.408 & 0.291 & 0.443 & 0.744 & 0.986\\
\bottomrule
\end{tabular}
\par\vspace{4pt}
\begin{minipage}{0.92\textwidth}
\footnotesize\raggedright
\textit{Notes:} The scaled version of the pooled-covariance test (Section~\ref{sec:assignment-tests}), with
$\mathrm{Var}(\boldsymbol\varepsilon_j)=v_j(\mu)\Lambda$, $v_j(\mu)=\mu+(1-\mu)\bar n/n_j$, $n_j$ the state's mean population
and $\bar n$ their geometric mean. The tests use $\nu^*$ degrees of freedom. $\mu=1$ is the pooled version and $\mu=0$ the size-weighted
version. The estimate $\hat\mu$ maximizes the restricted likelihood of the within-cohort deviations
(Appendix~\ref{app:proof-assignment}). Specification as in Figure~\ref{fig:app-divorce}.
\par Source: \texttt{3\_applications.py}.
\end{minipage}
\end{table}

\subsection{What the event-study path averages}
\label{sec:divorce-path}

\begin{figure}[htbp]
\centering
\includegraphics{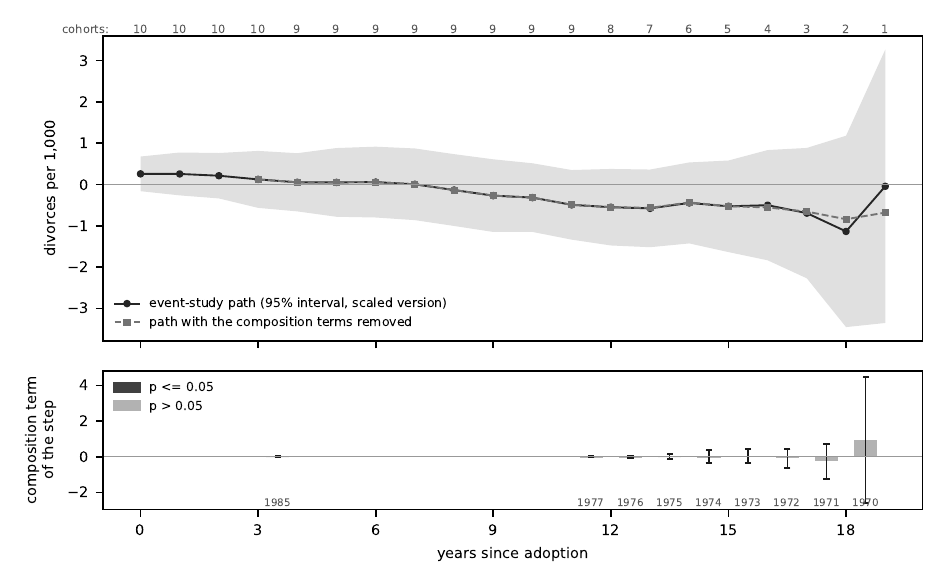}
\caption{Top: the event-study path of the effect of unilateral divorce, $\hat\theta_e$, with 95\% intervals of the
scaled version at $\hat\mu$, and the path obtained from $e=3$ on by adding only the dynamics terms of each step
(Proposition~\ref{prop:es-decomp}). The numbers give the treated cohorts averaged at each $e$. Bottom: the composition term of
the step from $e$ to $e+1$, labelled by the cohort that leaves, with 95\% intervals. Up to $e=17$ the composition
terms add to $-0.04$, so the two paths nearly coincide. The terms of the late steps, where single-state treated cohorts leave,
are imprecise. Specification as in Figure~\ref{fig:app-divorce}.\newline Source: \texttt{3\_applications.py}.}
\label{fig:divorce-path}
\end{figure}

All ten treated cohorts are observed for $e=0,\dots,3$. The 1985 cohort
then leaves the path, with a composition term of $0.000$ ($0.008$), and
the cohorts of 1977 to 1970 leave one by one after $e=11$.
Figure~\ref{fig:divorce-path} shows the path, which falls from $0.26$
(s.e.\ $0.21$) at adoption to $-0.58$ ($0.46$) after thirteen years. The figure also shows
the composition term of each step at which a treated cohort leaves
(Proposition~\ref{prop:es-decomp}).

We test whether the treatment effect declines with the time since adoption, and we fix the tests in advance, using Wolfers' bins, the whole path and the window
$e=0,\dots,11$. The tests over the window are the primary ones. Only the 1985 cohort leaves within it, with a composition term of zero, so
any change of the path is dynamics. Over the window, the average slope of the path is $-0.064$ divorces per 1{,}000 people
a year (s.e.\ $0.026$, $p=0.019$), and the joint test that the path is flat over $e=0,\dots,11$ rejects ($p=0.032$).
Wolfers' own contrast is his first bin against his last bin (``15 onwards''). With each bin computed as the post-hoc average of
its cells, the difference between the two bins is $0.83$ ($0.43$, $p=0.061$). The joint test that the whole path, $e=0,\dots,19$, is flat does not
reject ($p=0.109$). At the level of assignment, the fading of the effect
is thus established over the first twelve years, and it comes from changing treatment effects and not from composition. Neither the comparison of the first and the last published bin nor the test over the whole
path establishes that the effect fades.

After $e=11$, none of the composition terms is significant (the smallest $p$-value is $0.47$), and up to $e=17$ they add
to $-0.04$. But the treated cohorts that leave late are single states
whose terms have wide intervals, so sizeable composition terms at the end
of the path are not ruled out. The two overall effects of Section~\ref{sec:agg-setup}
agree: $\hat\theta^O=-0.180$ ($0.385$) with cohort-size weights, and $\hat\theta^S=-0.178$ ($0.398$) with a weight for
every treated observation. Remark~\ref{rem:agg-shows}(ii) predicts this agreement when the cohort averages are nearly homogeneous, and here they range from $-0.52$ to $0.31$, with standard errors of $0.49$ to $1.50$. The health-center study of
Appendix~\ref{sec:applications} is, by contrast, a case in which the end of the path is mostly composition.

\subsection{The restriction behind the bins}
\label{sec:divorce-bins}

\begin{figure}[htbp]
\centering
\includegraphics{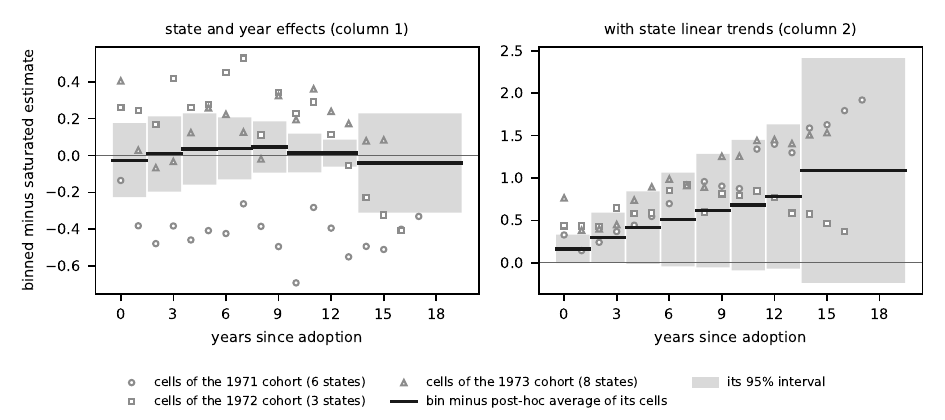}
\caption{What the published bins do to the estimates, computed from the saturated fit
(Proposition~\ref{prop:coarsen-any}(i)). Segments: for each bin, the bin estimated inside the regression minus the
post-hoc average of its cells, with 95\% intervals of the scaled version at $\hat\mu$ (shaded). Markers: the shift of
every cell of the three treated cohorts with three or more states, binned minus saturated estimate. Left: state and year
effects. Right: with state-specific linear trends, where the bins lie above the post-hoc averages by more the later
the bin.\newline Source: \texttt{3\_applications.py}.}
\label{fig:divorce-shift}
\end{figure}

The published bins are common to all treated cohorts, so they leave no
cohort a level of its own. Theorem~\ref{thm:leakage}(ii) then bounds only the part of
the shift that passes through the period effects. We compute
the shift of every coefficient exactly, as $-AR\hat{\boldsymbol\tau}$
(Proposition~\ref{prop:coarsen-any}(i)), with a standard error. The
average of the shifts over the cells of a bin is the difference between the bin
estimated inside the regression and the post-hoc average of the bin's
cells. Table~\ref{tab:app-divorce-bins} reports both quantities, without and with
state-specific linear trends, and Figure~\ref{fig:divorce-shift} shows them together with the shift of every cell of
the three treated cohorts that have three or more states.

\begin{figure}[htbp]
\centering
\includegraphics{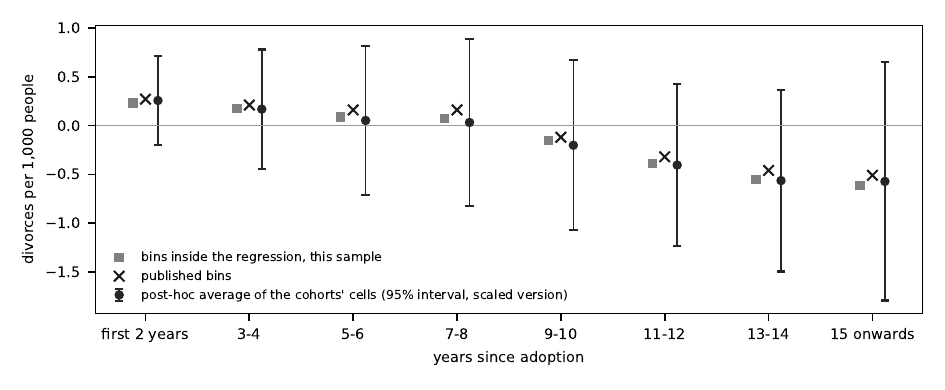}
\caption{Wolfers (2006): the published bins (Table~\ref{tab:app-divorce-repro}, column~1), the bins estimated inside
the regression on our sample, and the post-hoc averages of the saturated estimates of each bin's cells, weighted by
cohort size, with 95\% intervals of the scaled version at $\hat\mu$. The three agree closely.\newline Source: \texttt{3\_applications.py}.}
\label{fig:app-divorce-bins}
\end{figure}

With state and year effects, the bins inside the regression differ from
the post-hoc averages by at most $0.046$ (standard errors $0.04$ to
$0.13$), which is small against treatment effects of $0.2$ to $0.6$. In Wolfers'
basic specification the bins therefore move the estimates little
(Figure~\ref{fig:app-divorce-bins}), and no restriction within a bin is
rejected at $\hat\mu$.

With state-specific linear trends, the bins change the estimates much more. The saturated
regression estimates each state's trend from its pre-treatment years,
whereas the binned regression lets the years after adoption inform the
trends as well. The bins inside the regression lie above the post-hoc
averages in every bin: by $0.16$ (s.e.\ $0.08$) in the first two years, by $0.30$ ($0.15$) in years
3--4, by $0.41$ ($0.21$) and $0.51$ ($0.27$) in the next two bins, and by $0.61$ to $1.09$, with standard errors of
$0.33$ to $0.66$, in the later bins. The post-hoc averages, which run from $0.28$ in the first two years to $-0.64$
from year 15 on, follow the path of the basic specification. The bins inside the regression, like column~2 of
the published table, are flatter. The published estimates of columns~1 and~2 of \citet{Wolfers2006} therefore differ not only because column~2 adds trends. They also differ because, with trends,
the restriction that the bins impose changes the estimates. With the trends, homogeneity at adoption is rejected at $\hat\mu$ ($p=0.013$). With quadratic trends, the saturated estimates of the later
years extrapolate each state's quadratic trend from its pre-treatment years. The post-hoc averages of the later bins then
have standard errors of $1.1$ to $10.5$. Without the restriction, the data say nothing about these bins.

\begin{table}[htbp]
\centering
\caption{Wolfers (2006): the bins inside the regression and the post-hoc averages, without and with state trends}
\label{tab:app-divorce-bins}
\footnotesize
\setlength{\tabcolsep}{3pt}
\begin{tabular}{@{}lrrrrrr@{}}
\toprule
& \multicolumn{3}{c}{State and year effects} & \multicolumn{3}{c}{With state linear trends}\\
\cmidrule(lr){2-4}\cmidrule(l){5-7}
Years since adoption & binned & post-hoc (s.e.) & difference (s.e.) & binned & post-hoc (s.e.) & difference (s.e.)\\
\midrule
first 2 years & 0.231 & 0.257 (0.226) & $-0.026$ (0.099) & 0.440 & 0.277 (0.111) & 0.163 (0.083)\\
3--4 & 0.177 & 0.168 (0.302) & 0.009 (0.101) & 0.498 & 0.201 (0.154) & 0.296 (0.146)\\
5--6 & 0.087 & 0.052 (0.375) & 0.035 (0.095) & 0.522 & 0.108 (0.205) & 0.413 (0.212)\\
7--8 & 0.070 & 0.031 (0.424) & 0.039 (0.083) & 0.614 & 0.104 (0.295) & 0.510 (0.273)\\
9--10 & $-0.156$ & $-0.202$ (0.429) & 0.046 (0.069) & 0.497 & $-0.117$ (0.379) & 0.614 (0.331)\\
11--12 & $-0.391$ & $-0.405$ (0.411) & 0.014 (0.052) & 0.373 & $-0.307$ (0.462) & 0.680 (0.381)\\
13--14 & $-0.551$ & $-0.564$ (0.459) & 0.013 (0.036) & 0.327 & $-0.454$ (0.541) & 0.781 (0.420)\\
15 onwards & $-0.613$ & $-0.573$ (0.601) & $-0.041$ (0.133) & 0.443 & $-0.644$ (0.690) & 1.087 (0.655)\\
\addlinespace
\multicolumn{7}{@{}l}{$p$-values (scaled version at $\hat\mu$)}\\
equal at adoption ($q=9$) & & & 0.852 & & & 0.013\\
\bottomrule
\end{tabular}
\par\vspace{4pt}
\begin{minipage}{0.95\textwidth}
\footnotesize\raggedright
\textit{Notes:} Balanced panel 1964--1988, 46 states, weights equal to mean state population. Saturated regression,
with a linear trend for each state on the right. Binned: the specification of Table~\ref{tab:app-divorce-repro} on
this sample, computed as $(I-AR)\hat{\boldsymbol\tau}$. Post-hoc: the average of
the saturated estimates of the bin's cells, each weighted by its cohort's size. Difference: binned minus post-hoc.
Standard errors and $p$-values from the scaled version at $\hat\mu=0.67$ (state and year
effects) and $0.62$ (linear trends), with $\nu^*$ degrees of freedom.
\par Source: \texttt{3\_applications.py}.
\end{minipage}
\end{table}

\subsection{Binning one treated cohort}
\label{sec:divorce-leakage}

\begin{figure}[htbp]
\centering
\includegraphics{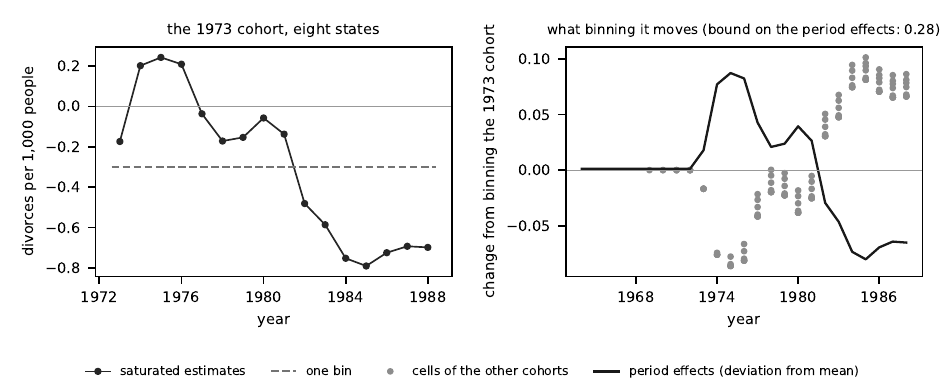}
\caption{Binning the 1973 cohort of the divorce-law panel into one bin (Section~\ref{sec:leakage-any}). Left: the
cohort's saturated estimates and its single bin. Right: the change in the period effects (deviation from their mean)
and in every cell of the other treated cohorts, each of which moves by the change in its own comparison of the period
with its pre-treatment periods (Theorem~\ref{thm:leakage}(i)).\newline Source: \texttt{3\_applications.py}.}
\label{fig:app-divorce-leakage}
\end{figure}

Figure~\ref{fig:app-divorce-leakage} illustrates the leakage of
Theorem~\ref{thm:leakage}, with the numbers of Section~\ref{sec:leakage-any}, in a
specification that applied work does not estimate. The 1973 cohort of
eight states is binned into a single bin, and every other cell keeps its
own indicator. The cohort's path, which rises above $0.2$ and then falls
below $-0.7$, becomes a single level, $-0.30$. The misfit of this single level moves the period
effects by $0.23$ in norm, against the bound of $0.28$. The cells of
the other treated cohorts, whose indicators are untouched, move by up to
$0.10$, about half the published effects of the early bins.

\clearpage
\section{Conclusion}
\label{sec:conclusion}

Every summary of the cell estimates is either a weighted average of them or the coefficient of a regression that restricts the
cells. Each step of the event-study path is the sum of a dynamics term and a composition term. The test that the composition term
is zero shows whether the step reflects changing treatment effects alone (Proposition~\ref{prop:es-decomp}).

Restricting some cells inside the regression also moves the estimates of the other cells, because the restriction moves the period effects. A
two-step estimate that holds the period effects at their saturated values has no such leakage. When each restricted treated
cohort keeps a level of its own, the two-step estimate is the two-stage DiD fit, and the period effects move by at most
$n_R/n_U$ times the misfit (Theorem~\ref{thm:leakage}). When only the last treated cohort is restricted, the estimate of every
other treated cohort shifts, from that adoption on, by $-n_C/(n_C+n_U)$ times the misfit in the same period (Corollary~\ref{cor:last-treated}). These
shifts can be computed from the saturated estimates. The shifts do not vanish as the sample grows with fixed cohort shares, but they
vanish as the never-treated group grows. The contamination of the event-study regression does not vanish even then
(Theorem~\ref{thm:never-treated}).

Applied work should therefore report the cell estimates with confidence bands, summaries as pre-specified averages together
with the composition terms, and tests of the restrictions under which the summaries describe each treated cohort. Restricted
estimates should be reported beside the saturated ones. The tests should not be used to select between the two.

Inference belongs at the level of assignment. When a treated cohort has few clusters, the $F$ test and the cluster-robust Wald
tests fail, and so do the corrections for few clusters. The pooled-covariance test of Section~\ref{sec:assignment-tests} remains
valid with one cluster per treated cohort. The test is exact when a cluster's noise is a common shock, and its size-weighted version is
exact when the unit errors are independent. When both sources of noise are present, the scaled version estimates the share of the
common shock and holds its level in simulations. A single cluster that is noisier than the others still distorts every version.

In the divorce-law study of \citet{Wolfers2006}, about two thirds of a state's noise is a state-wide shock. With the scaled
version, equal treatment effects within each published bin are not rejected. A flat path is rejected over the first twelve years,
in which the composition terms are zero. Neither a flat path over all years nor the equality of the first and last bins is
rejected. The bins of the basic specification move the estimates little. With state-specific linear trends, the bins lie above the
post-hoc averages by up to about two standard errors in the early bins. In the health-center study of
\citet{BaileyGoodmanBacon2015}, the end of the event-study path is mostly composition. Two treated cohorts there carry the
information of only one or two counties, so clustered tests that involve them cannot be trusted. Adaptive estimators that combine
restricted and saturated estimates are left for future work.

\section*{Data and code availability}

\begin{sloppypar}
Every numerical claim in this paper and its Supplementary Appendix is produced by
a script in the folder
\texttt{Bhowal\_\allowbreak What\_\allowbreak DiD\_\allowbreak Summaries\_\allowbreak Estimate\_\allowbreak Replication/},
and each script is cited by name in a footnote where its results appear.
The scripts are written in Python and use \texttt{numpy}, \texttt{scipy},
\texttt{pandas} and \texttt{matplotlib}, together with \texttt{pyreadr},
which loads the \texttt{mpdta} data. Scripts~1, 3 and~4 import the shared
functions of \texttt{did\_tools.py}. The data of the two applications are
included in the folder's \texttt{data/} subfolder, as unchanged copies of
the authors' files. The data of \citet{BaileyGoodmanBacon2015} come from their
replication package (openICPSR project 112871), and the data of
\citet{Wolfers2006} from the data appendix on the author's website. The
minimum-wage panel used by script~4, \texttt{mpdta.rda}, is the public
dataset of the CALSA \texttt{did} package and is not
included. The folder's \texttt{README.md} gives its download address and
indexes every script against the results it produces.
\end{sloppypar}

\clearpage
\appendix
\section{Proofs and supplementary results}
\label{app:proofs}

This appendix contains the proofs. It also contains:
\begin{itemize}[leftmargin=*,itemsep=1pt]
\item the classical results on restricted
least squares and the asymptotic theory used in the paper;
\item the closed form
of the shifts when one treated cohort is binned;
\item the results on the size of
the never-treated group;
\item the running example in detail;
\item the simulations of the tests.
\end{itemize}

\subsection{Proof of Proposition~\ref{prop:two-classes}}
\label{app:proof-two-classes}

The proof has four steps. The first step reduces every estimator to a
regression on the cohort-by-period means. The next three steps prove the
three parts of the proposition.

\emph{Cohort-level form.} In a balanced panel every regressor other than
the unit dummies depends on the unit only through its cohort. By the
Frisch--Waugh--Lovell theorem, each estimator is therefore weighted least squares on
the cohort-by-period means $\bar y_{g,t}$, with weights $n_g$. This holds also for the first step of BJS, since the units of a treated cohort share
their pre-treatment periods.

\emph{Part (i).} In ETWFE, each treated mean $\bar y_{g,s}$ with
$s\ge g$ has its own indicator, so it is fitted exactly, and it drops out
of the normal equations for the cohort and period effects. These normal
equations are therefore the normal equations of the weighted two-way fit to
the untreated means, the cohort-level form of BJS's first step. The two procedures thus give the same period
effects $\hat f_t$ and the same cohort means $\hat{\bar c}_g$ of the unit
effects. The cell coefficient of ETWFE is
$\hat\tau(g,s)=\bar y_{g,s}-\hat{\bar c}_g-\hat f_s$, and BJS's average over the units of the cell is
$n_g^{-1}\sum_{i\in g}(y_{is}-\hat c_i-\hat f_s)=\bar y_{g,s}-\hat{\bar c}_g-\hat f_s$,
the same number.

\emph{Part (ii).} With an indicator for every relative period except
$e=-1$, every mean of a treated cohort $g$ other than $\bar y_{g,g-1}$ has
its own indicator, so it is fitted exactly. The remaining means are
$\bar y_{g,g-1}$ for each of the $K$ treated cohorts and $\bar y_{U,t}$ for
$t=1,\dots,T$, which makes $K+T$ means. The remaining parameters are also
$K+T$ in number: the cohort effects of the $K$ treated cohorts and of $U$,
and the period effects $f_2,\dots,f_T$. The never-treated means determine
$\hat{\bar c}_U$ and the period effects, through
$\hat f_t-\hat f_{t'}=\bar y_{U,t}-\bar y_{U,t'}$. The mean
$\bar y_{g,g-1}$ determines $\hat{\bar c}_g=\bar y_{g,g-1}-\hat f_{g-1}$.
Every remaining mean is therefore fitted exactly, and the coefficient on
the indicator of cohort $g$ in any period $t\ne g-1$ is
\[
\bar y_{g,t}-\hat{\bar c}_g-\hat f_t=\big(\bar y_{g,t}-\bar y_{g,g-1}\big)-\big(\bar y_{U,t}-\bar y_{U,g-1}\big),
\]
which is \eqref{eq:cs-att} for $t\ge g$, and the long difference against
period $g-1$ for a lead.

\emph{Part (iii).} Each estimate is linear in the outcomes, because it equals
$a'y$ for a vector $a$ that depends on the treated cohorts only. Each estimate also
returns $\tau(g,s)$ exactly when the outcomes follow \eqref{eq:outcome}
without error. Hence the estimate equals $\tau(g,s)+a'u$, and
$\mathrm{E}[a'u\mid X]=0$ when $\mathrm{E}[u\mid X]=0$. For the estimates
in~(ii), the error term is
$a'u=(\bar u_{g,s}-\bar u_{g,g-1})-(\bar u_{U,s}-\bar u_{U,g-1})$, where
$\bar u_{g,t}$ is the mean error of cohort $g$ in period $t$. Its
conditional mean is zero under the weaker condition of the proposition.
The statement about $\omega'\hat{\boldsymbol\tau}$ follows by
linearity.\qed

\subsection{The rank condition}
\label{app:rank}

Assumption~\ref{ass:rank} holds if and only if at least one unit is never
treated and every treated cohort adopts in period~$2$ or later. We first show that
both conditions are necessary. If all units were treated in some period,
that period's dummy would be the sum of the cell indicators for that
period, so the regressors would be linearly dependent. If a treated cohort adopted
in period~$1$, the sum of its units' dummies would be the sum of its cell
indicators, which is again a linear dependence. We next show that the two
conditions are sufficient. Suppose that
$c_i+f_t+\sum_{(g,s)}\tau(g,s)\mathbf{1}_{it}(g,s)=0$ for every $i$ and
$t$, with $f_1=0$. A never-treated unit gives $c_i+f_t=0$ for every $t$,
so its $c_i=0$ and every $f_t=0$. Every other unit is untreated in
period~$1$, so its $c_i$ is zero as well, and then every $\tau(g,s)$ is
zero. The only linear combination of the regressors that vanishes is
therefore the trivial one.

\subsection{Asymptotic theory}
\label{sec:asymptotics}

This subsection lets the number of units grow with the number of periods
fixed, under Assumption~\ref{ass:asymp}, as in \citet{CallawaySantAnna2021}
and \citet{Wooldridge2025}. Each unit is an independent cluster of $T$
observations. Part~(b) of the assumption makes every treated cohort
grow without bound, so Assumption~\ref{ass:rank} holds with probability
approaching one. Let $\ddot X_i$ be unit $i$'s within-demeaned $T\times p$
matrix of cell indicators and period dummies ($t\ge2$), $\psi$ the
corresponding parameters ($\boldsymbol\tau$ and $f_2,\dots,f_T$), and
$\hat\psi=\big(\sum_i\ddot X_i'\ddot X_i\big)^{-1}\sum_i\ddot X_i'\ddot y_i$
the saturated estimate.

\begin{theorem}[Consistency and asymptotic normality]
\label{thm:asymp-normality}
Under Assumption~\ref{ass:asymp}, let $Q\equiv\mathrm{E}[\ddot X_i'\ddot X_i]$,
which is positive definite, and
$\Sigma\equiv\mathrm{E}[\ddot X_i'u_iu_i'\ddot X_i]$. As $N\to\infty$
with $T$ fixed, $\hat\psi\xrightarrow{p}\psi$ and
$\sqrt N(\hat\psi-\psi)\xrightarrow{d}N(0,\,Q^{-1}\Sigma Q^{-1})$.
\end{theorem}
This is the standard fixed-$T$ result for pooled OLS after the within
transformation \citep[ch.~10]{Wooldridge2010}, since $\ddot X_i$ is a
function of $G_i$ alone. The cluster-robust sandwich estimates the
asymptotic variance consistently. In the simulations and the
applications, it is multiplied by the small-sample factor
\[
\frac{N}{N-1}\cdot\frac{NT-1}{NT-T-\sum_g(T-g+1)}.
\]
The count of regressors in this factor includes the intercept, the $T-1$
period dummies and the cell indicators of the saturated regression, but
not the unit dummies, which are nested within the clusters
\citep[Sect.~III.B]{CameronMiller2015}. A restricted regression counts its
own coefficients in the same way.

Coarsening a set $\mathcal C$ of treated cohorts imposes $R\boldsymbol\tau=0$. In
terms of $\psi$, the restriction matrix is $R$ followed by zero columns
for the period effects, and we keep the name $R$ for it. Because the
restriction does not involve the unit effects, restricted least squares
commutes with partialling them out. Proposition~\ref{prop:coarsen-any}(i) then
becomes, in every sample,
\begin{equation}
\tilde\psi=\big(I-\hat A_NR\big)\hat\psi,\qquad
\hat A_N\equiv\hat Q_N^{-1}R'\big[R\hat Q_N^{-1}R'\big]^{-1},\quad
\hat Q_N\equiv\tfrac1N\textstyle\sum_i\ddot X_i'\ddot X_i .
\label{eq:asymp-rls}
\end{equation}

\begin{theorem}[Leakage is an asymptotic bias]
\label{thm:asymp-leakage}
Under Assumptions~\ref{ass:rank} and~\ref{ass:asymp}, coarsen any set
$\mathcal C$ of treated cohorts. As $N\to\infty$ with $T$ fixed:
\begin{enumerate}[label=(\roman*),leftmargin=*,itemsep=1pt]
\item $\tilde\psi\xrightarrow{p}\psi-A^\ast R\psi$, with
  $A^\ast\equiv Q^{-1}R'[RQ^{-1}R']^{-1}$, so $\tilde\psi$ is
    inconsistent for $\psi$ whenever $A^\ast R\psi\ne0$.
\item If a single cohort $C$ is coarsened, the coarsened estimates
  converge to the solution of the system of
  Theorem~\ref{thm:one-cohort} with the treatment effects in place of their
  estimates and every cohort size $n_g$ replaced by the population share
  $\pi_g$ (and $n_U$ by $\pi_U$). In particular, if $C$ is the last to be
  treated, then for every $g\ne C$ and $t\ge g$, $\tilde\tau(g,t)$
  converges to $\tau(g,t)-\frac{\pi_C}{\pi_C+\pi_U}\big(\tau(C,t)-\bar\tau_C\big)$
    if $t\ge C$ and to $\tau(g,t)$ if $t<C$.
\item $\sqrt N\big(\tilde\psi-\psi+A^\ast R\psi\big)$ is asymptotically
  normal, with the sandwich variance of a misspecified linear projection.
  The cluster-robust variance computed from the residuals of the coarsened regression estimates this variance consistently.
\end{enumerate}
\end{theorem}
\begin{proof}
Parts (i) and (ii) follow from \eqref{eq:asymp-rls}, Theorem~\ref{thm:one-cohort}
and the continuous mapping theorem, since the system of
Theorem~\ref{thm:one-cohort} depends on the cohort sizes only through the
shares $n_g/N$. Part (iii) is the usual asymptotic normality of least squares
under misspecification, with the projection residuals in the sandwich.
\end{proof}

The theorem says that the leakage of coarsening is not a small-sample
problem. In the running example replicated $n$ times, with $n$ units in
each of $k$, $\ell$ and $U$, coarsening cohort $\ell$ makes cohort $k$'s
estimates converge to $(4,10,10)$ instead of the true $(4,8,12)$. With
twice as many never-treated units as units in each treated cohort, the
factor $\pi_\ell/(\pi_\ell+\pi_U)$ is $\tfrac13$, and the limit is
$\big(4,\tfrac{28}3,\tfrac{32}3\big)$. More never-treated units thus shrink the
leakage, but no finite share of never-treated units removes it.

\subsection{Restricted least squares}
\label{app:rls}

The facts (R1)--(R3) are classical
\citep{TheilGoldberger1961,Rao1973,Greene2018,ToroVizcarrondoWallace1968}.
The Lagrange conditions of least squares on \eqref{eq:etwfe} subject to
$R\mathbf b=0$ give \eqref{eq:restricted-formula}. Taking expectations
gives (R1). Fact (R2) follows because $AR(X'MX)^{-1}$ is symmetric. Fact (R3) is
the Gauss--Markov theorem for the model reparametrized as
$\boldsymbol\tau=H\boldsymbol\vartheta$, with the mean-squared-error
comparison of \citet{ToroVizcarrondoWallace1968}. For a single linear
combination $\rho'\boldsymbol\tau$, the restricted estimate has the
smaller mean squared error if and only if
$\big(\rho'AR\boldsymbol\tau\big)^2\le\sigma^2\rho'AR(X'MX)^{-1}\rho$, a
weaker condition \citep{Wallace1972}.

\begin{corollary}[When a restricted estimand is correct]
\label{cor:when-correct}
Under Assumption~\ref{ass:rank}, for any restriction $R\boldsymbol\tau=0$
of full row rank and any target $\rho'\boldsymbol\tau$, the following hold.
\begin{enumerate}[label=(\roman*),leftmargin=*,itemsep=1pt]
\item $\rho'(I-AR)\boldsymbol\tau=\rho'\boldsymbol\tau$ for every
$\boldsymbol\tau$ if and only if $\rho'(X'MX)^{-1}R'=0$. The target is then
insulated from the restriction by the design, whether or not the
restriction holds.
\item For a given $\boldsymbol\tau$,
$\rho'(I-AR)\boldsymbol\tau=\rho'\boldsymbol\tau$ if and only if
$\rho'AR\boldsymbol\tau=0$, in particular whenever $R\boldsymbol\tau=0$.
\end{enumerate}
\end{corollary}
\begin{proof}
The bias of the restricted estimand of the target is
$\rho'(I-AR)\boldsymbol\tau-\rho'\boldsymbol\tau=-\rho'AR\boldsymbol\tau$,
which gives part~(ii). Because $R$ has full row rank, $R\boldsymbol\tau$ ranges over all vectors
with $q$ entries. The bias is therefore zero for every $\boldsymbol\tau$ if and only if
$\rho'A=0$. Finally, $\rho'A=0$ if and only if $\rho'(X'MX)^{-1}R'=0$,
because the matrix $[R(X'MX)^{-1}R']^{-1}$ is invertible.
\end{proof}

\paragraph{Imposing a true restriction versus averaging the unrestricted estimates.} The
following result is (R3) applied to the aggregation formulas of the
literature. It is Theorem~1 of \citet{BorusyakJaravelSpiess2024}, under
their Assumption~3 of restricted causal effects, written for restrictions
on cohort-by-period effects.

\begin{proposition}[Imposing a true restriction dominates averaging around it]
\label{prop:restricted-dominates}
Let the data be generated by \eqref{eq:outcome} with
$\mathrm{E}[u\mid X]=0$ and $\mathrm{Var}(u\mid X)=\sigma^2I$, and suppose
the treatment effects satisfy a restriction $R\boldsymbol\tau=0$, for instance the
homogeneity restriction $R_H\boldsymbol\tau=0$ of
Section~\ref{sec:restricted-agg}. Let
$\tilde{\boldsymbol\tau}=(I-AR)\hat{\boldsymbol\tau}$, let
$\rho'\boldsymbol\tau$ be a target, and let $\hat\theta=\omega'\hat{\boldsymbol\tau}$
be any linear combination of the unrestricted estimates with
$\omega'\boldsymbol\tau=\rho'\boldsymbol\tau$ for every $\boldsymbol\tau$
satisfying the restriction. Under homogeneity, the event-study aggregates
of CALSA, SUNAB, and BJS are of this form, with $\omega=\omega_e$ of \eqref{eq:w-es}. Then
$\mathrm{Var}(\hat\theta\mid X)\ge\mathrm{Var}(\rho'\tilde{\boldsymbol\tau}\mid X)$,
with equality only when $\hat\theta=\rho'\tilde{\boldsymbol\tau}$.
\end{proposition}
\begin{proof}
The estimate $\hat\theta$ is linear in $y$, and for every
$\boldsymbol\tau$ that satisfies the restriction,
$\mathrm{E}[\hat\theta\mid X]=\omega'\boldsymbol\tau=\rho'\boldsymbol\tau$.
It is therefore a linear estimator of $\rho'\boldsymbol\tau$ that is
unbiased under the restriction. By (R3), $\rho'\tilde{\boldsymbol\tau}$
has the smallest variance in that class. The best linear unbiased
estimator is unique, which gives the case of equality.
\end{proof}

The cohort-share weights of these formulas are random when the cohort
sizes are random, but they are column sums of $X$. The weight vector
$\omega$ is therefore fixed conditional on $X$, and
$\mathrm{E}[\omega'\hat{\boldsymbol\tau}\mid X]=\omega'\boldsymbol\tau$
whenever $\mathrm{E}[u\mid X]=0$, the condition of
Section~\ref{sec:notation}. The proposition says nothing about a false
restriction. In that case $\tilde{\boldsymbol\tau}$ is biased by (R1),
whereas $\hat\theta$ remains unbiased for $\omega'\boldsymbol\tau$.

\subsection{Three lemmas}
\label{app:coarsen-lemmas}

The proofs of the coarsening results use three lemmas. They show that the coarsened
regression is identified, that it is characterized by its normal equations,
and that its moment matrix has a simple form.

\begin{lemma}[Rank survives coarsening]
\label{lem:rank-coarse}
Under Assumption~\ref{ass:rank}, the regressors of \eqref{eq:coarsened}
are linearly independent, and there are $\sum_{C\in\mathcal C}(T-C)$
fewer of them than in \eqref{eq:etwfe}.
\end{lemma}
\begin{proof}
A bin indicator is a nonzero combination of $C$'s cell indicators, which
lie outside the span of the other regressors. Coarsen one treated cohort at
a time.
\end{proof}

The coarsened regression is characterized cell by cell by its normal
equations.

\begin{lemma}[Normal equations of the coarsened regression]
\label{lem:normal-equations}
Let Assumption~\ref{ass:rank} hold and let $y$ be any outcome vector.
Values $\tilde\tau(g,s)$, $\tilde c_i$, $\tilde f_t$ with $\tilde f_1=0$
are the estimates of \eqref{eq:coarsened}, in the cell-by-cell form
above, if and only if, with residuals
$\tilde u_{it}=y_{it}-\sum_g\sum_{s\ge g}\tilde\tau(g,s)\mathbf{1}_{it}(g,s)-\tilde c_i-\tilde f_t$,
\begin{enumerate}[label=(\alph*),leftmargin=*,itemsep=1pt]
\item the cells of each coarsened cohort share a single value,
  $R\tilde{\boldsymbol\tau}=0$;
\item the residuals sum to zero over the observations of each unit, of
  each period $t\ge2$, and of each uncoarsened cell;
\item for each $C\in\mathcal C$, the residuals sum to zero over the
  treated observations of $C$.
\end{enumerate}
\end{lemma}
\begin{proof}
Conditions (b) and (c) are the normal equations of \eqref{eq:coarsened}, condition (a) writes
its coefficients cell by cell, and the solution is unique by
Lemma~\ref{lem:rank-coarse}.
\end{proof}

The cohort sizes enter every restricted estimand, and every variance,
through the matrix $X'MX$, which has a simple form.

\begin{lemma}[The moment matrix and the cohort sizes]
\label{lem:xmx}
In a balanced panel, the entry of $X'MX$ in the row of cell $(g,s)$ and
the column of cell $(h,r)$ is
\begin{equation}
n_g\Big(\mathbf{1}[g=h]-\frac{n_h}{N}\Big)\Big(\mathbf{1}[s=r]-\frac1T\Big).
\label{eq:xmx-entry}
\end{equation}
\end{lemma}
\begin{proof}
The column of $X$ for cell $(h,r)$ holds the value
$\mathbf{1}[G_i=h]\,\mathbf{1}[t=r]$ at observation $(i,t)$. Its mean over
unit $i$'s periods is $\mathbf{1}[G_i=h]/T$, its mean over the units in
period $t$ is $(n_h/N)\mathbf{1}[t=r]$, and its overall mean is
$n_h/(NT)$. Its two-way demeaned value is therefore
$\big(\mathbf{1}[G_i=h]-n_h/N\big)\big(\mathbf{1}[t=r]-1/T\big)$. Summing
this value over the $n_g$ observations of cell $(g,s)$ gives
\eqref{eq:xmx-entry}.
\end{proof}

The two factors of \eqref{eq:xmx-entry} have a clear interpretation. The
factor $\mathbf{1}[s=r]-1/T$ comes from removing the unit effects, and it
does not involve the cohort sizes. The factor $n_g(\mathbf{1}[g=h]-n_h/N)$
comes from removing the period effects, which are estimated from all $N$
units. The ratio $n_h/N$ is cohort $h$'s share in each period's mean. The
never-treated units enter only through $N$, in the term $-n_gn_h/N$ that
links different treated cohorts. As $n_U$ grows with the treated cohorts fixed,
this term vanishes, and $X'MX$ tends to the matrix with entries
$n_g\mathbf{1}[g=h](\mathbf{1}[s=r]-1/T)$, which links no two treated cohorts.
That matrix is the $X'MX$ of the regression of the treated units' outcomes
net of the true period effects, $y_{it}-f_t$, on unit dummies and cell indicators. In other words, it is the moment matrix of the regression in which the period effects are known.

\subsection{Proof of Theorem~\ref{thm:leakage}}
\label{app:proof-leakage}

\begin{proof}
We first introduce two pieces of notation. For a vector
$\mathbf x\in\mathbb R^T$, let $\boldsymbol\Delta(\mathbf x)$ be the
vector, ordered as $\boldsymbol\tau$, with entries $x_s-\bar x_g$, where
$\bar x_g$ is the average of $x_1,\dots,x_{g-1}$. With
$\boldsymbol\phi=(\phi_1,\dots,\phi_T)'$, the vector of the theorem is
then $\boldsymbol\Delta=\boldsymbol\Delta(\boldsymbol\phi)$. Let $\Xi$ be
the matrix with $T$ columns whose entry for cell $(g,s)$ and period $t$ is
$n_g(\mathbf{1}[t=s]-1/T)$. Row $(g,s)$ of $\Xi\mathbf x$ is the
cross-product of cell $(g,s)$'s indicator, after the removal of unit
means, with a period effect $\mathbf x$ that is common to all units. We
also write $\mathbf m=\hat{\boldsymbol\tau}-\tilde{\boldsymbol\tau}^{0}$
for the misfit vector. The proof has four steps.

\emph{Step 1: the period effects held fixed.} Suppose the period effects
are fixed at $\hat f_t+x_t$. The unit effects and coefficients that then
minimize the sum of squared residuals are those of the regression of
$y_{it}-\hat f_t-x_t$ on unit dummies and on the restricted indicators
$XH$. The saturated residuals are orthogonal to the cell indicators and
sum to zero over each unit's periods. The cross-products of the
unit-demeaned cell indicators with $y_{it}-\hat f_t$ are therefore
$D_0\hat{\boldsymbol\tau}$. The coefficient vector is therefore
$\boldsymbol\vartheta(\mathbf x)=(H'D_0H)^{-1}H'(D_0\hat{\boldsymbol\tau}-\Xi\mathbf x)$.

\emph{Step 2: part (i).} Row $(g,s)$ of $D_0\boldsymbol\Delta(\mathbf x)$
is
\[
n_g\Big(x_s-\bar x_g-\frac1T\sum_{r\ge g}(x_r-\bar x_g)\Big)
=n_g\big(x_s-\bar x_g-(\bar x-\bar x_g)\big)=n_g(x_s-\bar x),
\]
where $\bar x$ is the average of $x_1,\dots,x_T$, and this is row $(g,s)$
of $\Xi\mathbf x$. Hence $\Xi\mathbf x=D_0\boldsymbol\Delta(\mathbf x)$,
and step~1 gives
$H\boldsymbol\vartheta(\mathbf x)=\Pi\hat{\boldsymbol\tau}-\Pi\boldsymbol\Delta(\mathbf x)$.
At the period effects of the restricted regression itself, that is, at
$\mathbf x=\boldsymbol\phi$, this is
$\tilde{\boldsymbol\tau}=\tilde{\boldsymbol\tau}^{0}-\Pi\boldsymbol\Delta$,
the first statement of part~(i). For the second statement, note
that the null space of $R$ contains the unit vector of every cell of an
unrestricted treated cohort. Hence $H$ can be chosen to have these unit vectors among
its columns, and its other columns zero on the unrestricted treated cohorts'
cells. The matrix $\Pi$ does not depend on this choice. Because $D_0$ is
block diagonal by cohort, $\Pi$ then leaves every vector unchanged on the
unrestricted treated cohorts' cells. Hence
$\tilde{\boldsymbol\tau}^{0}=\hat{\boldsymbol\tau}$ on these cells, and
$\tilde\tau(g,s)=\hat\tau(g,s)-(\phi_s-\bar\phi_g)$.

\emph{Step 3: part (ii).} The residuals of the restricted regression, like
the saturated ones, sum to zero over the units in every period. After the
removal of unit means, the difference between the two fits therefore sums
to zero over the units in every period, which reads
$\Xi'\big(\hat{\boldsymbol\tau}-H\boldsymbol\vartheta(\boldsymbol\phi)\big)=NM_T\boldsymbol\phi$.
By step~2, $\hat{\boldsymbol\tau}-H\boldsymbol\vartheta(\boldsymbol\phi)=\mathbf m+\Pi\boldsymbol\Delta$,
and $\Xi'\Pi\boldsymbol\Delta=\Xi'H(H'D_0H)^{-1}H'\Xi\boldsymbol\phi=N\Psi\boldsymbol\phi$,
where $\Psi\equiv\Xi'H(H'D_0H)^{-1}H'\Xi/N$. Because $\Xi M_T=\Xi$, this
gives the system of period normal equations
\begin{equation}
N(I-\Psi)M_T\boldsymbol\phi=\Xi'\mathbf m .
\label{eq:period-system}
\end{equation}
We now bound its solution. Because $\Pi$ is the projection on the column
space of $H$ that is orthogonal in the metric $D_0$, we have
$H(H'D_0H)^{-1}H'\le D_0^{-1}$ in the order of positive semi-definite
matrices. Moreover, $\Xi'D_0^{-1}\Xi=\sum_gn_gP_g$, where $P_g$ is the
orthogonal projection on the vectors $M_T\mathbf x$ with $\mathbf x$ zero
before period $g$. Hence $0\le\Psi\le N^{-1}\sum_gn_gP_g\le(N_0/N)M_T$,
where $N_0$ is the number of treated units. Since $M_T\boldsymbol\phi$
lies in the range of $M_T$, \eqref{eq:period-system} then gives
$n_U\|M_T\boldsymbol\phi\|\le\|\Xi'\mathbf m\|$. The vector $\mathbf m$
vanishes on the unrestricted treated cohorts' cells, and
$\Xi'\mathbf m=\sum_gn_gM_T\mathbf m_g^{+}$, where $\mathbf m_g^{+}$ is
cohort $g$'s block of $\mathbf m$ extended by zeros to all $T$ periods. By
the Cauchy--Schwarz inequality, with sums over the restricted treated cohorts,
\[
\|\Xi'\mathbf m\|\le\sum_gn_g\|M_T\mathbf m_g^{+}\|
\le n_R^{1/2}\Big(\sum_gn_g\|M_T\mathbf m_g^{+}\|^2\Big)^{1/2}
=n_R^{1/2}\big(\mathbf m'D_0\mathbf m\big)^{1/2}=n_R\,m_R .
\]
This is the bound of part~(ii), and Corollary~\ref{cor:last-treated}
shows that its constant cannot be lowered. For a cell of an unrestricted
treated cohort, $\phi_s-\bar\phi_g=\sum_ta_t(\phi_t-\bar\phi)$ with
$a_t=\mathbf{1}[t=s]-\mathbf{1}[t<g]/(g-1)$. The entries of this vector
$a$ sum to zero, and their squares sum to $1+\frac1{g-1}$, so the
Cauchy--Schwarz inequality gives the bound for each cell.

\emph{Step 4: part (iii).} Let $\mathbf b$ be the fit of part~(iii), and
let $D$ be the diagonal matrix that gives each cell the size of its
cohort, so that $H'D(\hat{\boldsymbol\tau}-\mathbf b)=0$. If
$R\iota_g=0$, then $\iota_g$ lies in the column space of $H$, so
$n_g\iota_g'(\hat{\boldsymbol\tau}-\mathbf b)=\iota_g'D(\hat{\boldsymbol\tau}-\mathbf b)=0$.
On the unrestricted treated cohorts, $\hat{\boldsymbol\tau}-\mathbf b=0$. Because
$D_0=D-\frac1T\sum_gn_g\iota_g\iota_g'$, it follows that
$D_0(\hat{\boldsymbol\tau}-\mathbf b)=D(\hat{\boldsymbol\tau}-\mathbf b)$,
so $H'D_0(\hat{\boldsymbol\tau}-\mathbf b)=0$. The vector $\mathbf b$
therefore solves the normal equations that define
$\tilde{\boldsymbol\tau}^{0}$, and
$(\hat{\boldsymbol\tau}-\mathbf b)'D_0(\hat{\boldsymbol\tau}-\mathbf b)=(\hat{\boldsymbol\tau}-\mathbf b)'D(\hat{\boldsymbol\tau}-\mathbf b)$,
which gives the formula for $m_R^2$. It remains to show that, for any
restriction, $\mathbf b$ is the two-stage estimate. The first stage of
two-stage difference-in-differences gives the saturated period effects
and, in each treated cohort, the average of the saturated unit effects (see the
last paragraph of this proof). The saturated regression fits each
cell's mean exactly. The average of the adjusted outcome over the units of
cell $(g,s)$ is therefore $\hat\tau(g,s)$, and the second stage's sum of
squares is
$\sum_{(g,s)}n_g\big(\hat\tau(g,s)-(H\boldsymbol\vartheta)(g,s)\big)^2$
plus terms that do not depend on $\boldsymbol\vartheta$, and $\mathbf b$
minimizes it.

Every quantity above is a linear function of $\hat{\boldsymbol\tau}$ with
coefficients fixed by $X$, and
$\mathrm{E}[\hat{\boldsymbol\tau}\mid X]=\boldsymbol\tau$, which gives the
statements about conditional means. Finally, we show that the saturated
period effects equal the period effects of the regression of the untreated
outcomes on unit and period dummies, the first step of BJS. In the saturated regression, every treated cell has
a coefficient of its own, which fits that cell's mean whatever the values
of the other parameters. Writing each unit effect as its cohort's average
plus a deviation separates the rest of the problem. In both regressions,
the period effects therefore minimize
$\sum_gn_g\sum_t(\bar y_{g,t}-\bar c_g-f_t)^2$ over the untreated
cohort-periods, the never-treated group included, jointly with the cohort
averages $\bar c_g$ of the unit effects.
\end{proof}

\subsection{Proof of Corollary~\ref{cor:last-treated}}
\label{app:proof-last-treated}

\begin{proof}
By Theorem~\ref{thm:leakage}(iii), $\tilde{\boldsymbol\tau}^{0}$ is the
size-weighted fit. On cohort $C$'s cells it is the projection of $C$'s
saturated path on the restriction, with equal weights, because $D$ is
constant on these cells. On the other cells it equals
$\hat{\boldsymbol\tau}$. The misfit vector $\mathbf m$ is therefore zero
outside $C$'s cells, and on $C$'s cells it equals the residual
$\mathbf m_C$ of that projection. The residual $\mathbf m_C$ sums to zero,
because $\iota_C$ lies in the column space of $H$. Hence
$\Xi'\mathbf m=n_C\mathbf m_C^{+}$, where $\mathbf m_C^{+}$ is the
extension of $\mathbf m_C$ by zeros to all $T$ periods, as in the proof of
Theorem~\ref{thm:leakage}. By step~2 of that proof,
$D_0^{-1}\Xi\mathbf m_C^{+}=\boldsymbol\Delta(\mathbf m_C^{+})$, which
equals $m^{+}_{C,s}$ in every cell $(g,s)$ because $\mathbf m_C^{+}$
vanishes before $C$ adopts. The matrix $\Pi$ leaves this vector unchanged
on the earlier treated cohorts' cells, and it maps $C$'s block to the equal-weight
projection of $\mathbf m_C$ on the restriction, which is zero. Hence
$\Psi\mathbf m_C^{+}=N^{-1}\Xi'\Pi\boldsymbol\Delta(\mathbf m_C^{+})=N^{-1}\sum_{g<C}n_g\mathbf m_C^{+}=\frac{N_0-n_C}{N}\,\mathbf m_C^{+}$,
so that $N(I-\Psi)\tfrac{n_C}{n_C+n_U}\mathbf m_C^{+}=n_C\mathbf m_C^{+}$.
The solution of \eqref{eq:period-system} in the range of $M_T$ is unique,
because $\Psi\le(N_0/N)M_T$, so
$M_T\boldsymbol\phi=\tfrac{n_C}{n_C+n_U}\mathbf m_C^{+}$. Since
$\phi_1=0=m^{+}_{C,1}$, this gives
$\boldsymbol\phi=\tfrac{n_C}{n_C+n_U}\mathbf m_C^{+}$, which is
\eqref{eq:leakage-closed}.

By Theorem~\ref{thm:leakage}(i), each cell $(g,t)$ of an earlier treated cohort
moves by $-(\phi_t-\bar\phi_g)=-\phi_t$, which is
\eqref{eq:leakage-identity}. The cells of $C$ move by
$-\tfrac{n_C}{n_C+n_U}\Pi\boldsymbol\Delta(\mathbf m_C^{+})$, which is zero
on $C$'s block, so $C$'s restricted path is the projection. By
Proposition~\ref{prop:coarsen-any}(i), which holds for any restriction,
the changes in the unit and period effects are the two-way fixed-effects
fit of $X(\hat{\boldsymbol\tau}-\tilde{\boldsymbol\tau})$. This vector
equals $\tfrac{n_C}{n_C+n_U}m^{+}_{C,t}$ in period $t$ for the units of
earlier treated cohorts, $m^{+}_{C,t}$ for the units of $C$, and zero for the
never-treated units. Every unit's entries sum to zero, so the fit has no
unit component, and no unit effect moves. Finally,
$\|M_T\boldsymbol\phi\|=\tfrac{n_C}{n_C+n_U}\|\mathbf m_C\|$ and
$m_R=\|\mathbf m_C\|$, so the period effects move by
$\tfrac{n_C}{n_C+n_U}m_R$. This is a share $n_U/(n_C+n_U)$ of the bound
$(n_C/n_U)\,m_R$. The share tends to one as $n_C/n_U\to0$, so the
constant of Theorem~\ref{thm:leakage}(ii) cannot be lowered. The
conditional means follow as in Theorem~\ref{thm:leakage}, and the
probability limits follow because $n_C/(n_C+n_U)$ converges to
$\pi_C/(\pi_C+\pi_U)$ (Theorem~\ref{thm:asymp-leakage}).
\end{proof}

\subsection{One binned cohort with any adoption period}
\label{app:one-cohort-closed}

When a single treated cohort $C$ is binned into one bin, the normal
equations of the period dummies have a closed-form solution, which this
subsection derives. The other treated cohorts split into two groups. The
\emph{earlier} cohorts, $g<C$, adopt before $C$. The \emph{later}
cohorts, $h>C$, are in their pre-treatment periods during the first
$h-C$ periods of $C$'s bin. In a period $t\ge C$, the units without a
cell indicator are those of $C$, the $n_U$ never-treated units, and those
of the later treated cohorts $h>t$. The period effect $\tilde f_t$ is estimated from these units.

Let $\phi_t=\tilde f_t-\hat f_t$ as
in Section~\ref{sec:leakage-any}, and let $\gamma_i\equiv\tilde
c_i-\hat c_i$ be the error in unit $i$'s effect. We show that $\gamma_i$ is
the same for all the units of a treated cohort. We write $\gamma_h$ for its value
in a later cohort $h$, and $\gamma_U$ for its value in the never-treated
group.

\begin{theorem}[Leakage from one coarsened treated cohort]
\label{thm:one-cohort}
Let Assumption~\ref{ass:rank} hold, and suppose the data are generated by
\eqref{eq:outcome} with $\mathrm{E}[u\mid X]=0$. Coarsen a single treated
cohort $C$. Then, in every sample:
\begin{enumerate}[label=(\roman*),leftmargin=*,itemsep=2pt]
\item \emph{Estimates for periods before $C$ adopts, and the unit effects of earlier cohorts, do not change.} $\phi_t=0$ and $\tilde\tau(g,t)=\hat\tau(g,t)$ for
  every $t<C$, and $\gamma_i=0$ for every unit of $C$ and of every earlier
  cohort $g<C$.
\item \emph{The errors solve a linear system.} The bin coefficient
  $\tilde\delta_C$, the errors $\phi_C,\dots,\phi_T$, and $\gamma_h$
  ($h>C$) and $\gamma_U$ are the unique solution of
  \begin{align}
  \Big(n_C+n_U+\sum_{h>t}n_h\Big)\phi_t
  &=n_C\big(\hat\tau(C,t)-\tilde\delta_C\big)-n_U\gamma_U-\sum_{h>t}n_h\gamma_h,
  \qquad t=C,\dots,T,\label{eq:one-period}\\
  \gamma_h&=-\frac{1}{h-1}\sum_{s=C}^{h-1}\phi_s,\qquad h>C,\qquad
  \gamma_U=-\frac{1}{T}\sum_{s=C}^{T}\phi_s,\label{eq:one-unit}\\
  0&=\sum_{t=C}^{T}\big(\hat\tau(C,t)-\tilde\delta_C-\phi_t\big),\label{eq:one-bin}
  \end{align}
  where sums over $h$ run over later treated cohorts. The solution satisfies
  \begin{equation}
  n_U\gamma_U+\sum_{h>C}n_h\gamma_h=0 .
  \label{eq:one-balance}
  \end{equation}
\item \emph{Cell errors.} For every earlier cohort $g<C$ and $t\ge g$,
    $\tilde\tau(g,t)-\hat\tau(g,t)=-\phi_t$, the same for every earlier
  treated cohort. For every later cohort $h$ and $t\ge h$,
  $\tilde\tau(h,t)-\hat\tau(h,t)=-(\phi_t+\gamma_h)$.
\item \emph{The bin coefficient.}
  $\tilde\delta_C=\sum_{t=C}^{T}\omega(C,t)\,\hat\tau(C,t)$, with weights
  $\omega(C,t)$ that depend only on the cohort sizes and adoption periods
  and sum to one. Every error in (i)--(iii) is a linear function of $C$'s
  estimated deviations $\hat\tau(C,t)-\tilde\delta_C$, and all of them are
  zero if and only if $C$'s estimated path is flat.
\end{enumerate}
Consequently, the conditional means of $\tilde\delta_C$,
$\tilde\tau(g,t)-\tau(g,t)$, $\tilde f_t-f_t$ and $\tilde c_i-c_i$ are
given by (i)--(iv) with the treatment effects $\tau(C,t)$ in place of their
estimates. In particular, $\mathrm{E}[\tilde\delta_C\mid X]=\sum_t\omega(C,t)\tau(C,t)$,
and all of the biases are zero if and only if $C$'s path is flat. Under
Assumption~\ref{ass:asymp}, the probability limits are the same
expressions with every cohort size replaced by its population share
(Theorem~\ref{thm:asymp-leakage}(ii)).
\end{theorem}

Each equation of the system has a direct interpretation.
Equation~\eqref{eq:one-period} is the normal equation of the period dummy
$t$, and it makes the description of Section~\ref{sec:coarsen-setup}
exact. The error $\phi_t$ is the size-weighted average, over the units without a
cell indicator in period $t$, of what the coarsened regression
leaves unexplained in the saturated fit. For units of $C$, this unexplained
part is $\hat\tau(C,t)-\tilde\delta_C$. For never-treated units and
later treated cohorts in their pre-treatment periods, it is $-\gamma_U$ or $-\gamma_h$.
Equation~\eqref{eq:one-unit} is the normal equation of a unit dummy. A
later cohort's unit effect is estimated from its pre-treatment periods $t<h$,
which include the periods $C,\dots,h-1$ of $C$'s bin, so the unit effect
absorbs the average of $\phi_t$ over those periods.
Equation~\eqref{eq:one-bin} is the normal equation of the bin indicator.
Part~(iii) is Theorem~\ref{thm:leakage}(i) for this restriction. The pre-treatment periods of an earlier cohort precede $C$, so $\bar\phi_g=0$. The unit effect of a later cohort absorbs the average error of its pre-treatment
periods, $\gamma_h=-\bar\phi_h$ by \eqref{eq:one-unit}.

\paragraph{Computing the solution.} Using \eqref{eq:one-balance} to
replace $-n_U\gamma_U-\sum_{h>t}n_h\gamma_h$ by
$\sum_{C<h\le t}n_h\gamma_h$ in \eqref{eq:one-period} gives
\begin{equation}
\phi_t=\frac{n_C\big(\hat\tau(C,t)-\tilde\delta_C\big)+\sum_{C<h\le t}n_h\gamma_h}
{n_C+n_U+\sum_{h>t}n_h},\qquad t=C,\dots,T.
\label{eq:one-recursion}
\end{equation}
In this equation, $\phi_t$ depends only on the $\gamma_h$ of the treated cohorts
that adopt by period $t$, while by \eqref{eq:one-unit} each
$\gamma_h$ depends only on $\phi_C,\dots,\phi_{h-1}$. For a given value of
$\tilde\delta_C$, equations \eqref{eq:one-recursion} and
\eqref{eq:one-unit} therefore determine $\phi_C,\gamma_{C+1},\phi_{C+1},\dots$
one after another, in calendar order, each as a linear function of
$\tilde\delta_C$. Equation \eqref{eq:one-bin} then fixes $\tilde\delta_C$.
No matrix inversion is needed, because every quantity is an explicit rational
function of the cohort sizes and adoption periods. In every sample the
recursion run on the saturated estimates of $C$'s path gives the leakage. When $C$ is the last treated cohort, the recursion has a single stage, and it gives
Corollary~\ref{cor:last-treated} with one bin. The proof is in
Appendix~\ref{app:proof-one-cohort}. With several binned treated cohorts, the errors of the period effects cannot be computed one after another. The bias of a saturated treated cohort is in general a combination of the within-bin heterogeneity of every binned cohort, as noted in Proposition~\ref{prop:coarsen-any}. This bias is not the sum of the biases that each binned cohort would cause on its own. Theorem~\ref{thm:leakage} also covers this case, and part~(ii) of that
theorem bounds the movement of the period effects.\replication{5\_multicohort\_leakage.py}

\paragraph{Running example.} Coarsening cohort $k$, which a later treated cohort
follows, combines Theorem~\ref{thm:leakage} with the recursion of
Theorem~\ref{thm:one-cohort}. The bin leaves cohort $k$ a level of its
own, so its two-step estimate is $k$'s average, $6.90$, with misfit
$(-3.4,-0.9,4.3)$ and $m_R=5.56$ (Theorem~\ref{thm:leakage}(iii)). The
recursion gives the errors in the period effects,
$(\phi_2,\phi_3,\phi_4)=(-0.93,\ 0.09,\ 2.69)$. By
Theorem~\ref{thm:leakage}(i), the bin coefficient is $6.90$ minus their
average, which gives $6.28$. Cohort $\ell$'s estimates move by
$-(\phi_t-\bar\phi_\ell)$, with $\bar\phi_\ell=\tfrac12\phi_2=-0.46$, from
$(21.0,30.6)$ to $(20.4,27.4)$. The bin coefficient is centred on
$\tfrac{80}{11}\approx7.27$, which is below cohort $k$'s average treatment effect of
$8$. The reason is that it weights the period before cohort $\ell$ adopts by $\tfrac5{11}$
and each later period by $\tfrac3{11}$
(Theorem~\ref{thm:one-cohort}(iv)).\replication{1\_running\_example.py}

\subsection{Proof of Theorem~\ref{thm:one-cohort}}
\label{app:proof-one-cohort}

\begin{proof}
The proof reduces the general case to the case of an outcome vector that
the saturated regression fits without error. Write $y=\hat y+\hat u$,
where
$\hat y_{it}=\sum_g\sum_{s\ge g}\hat\tau(g,s)\mathbf{1}_{it}(g,s)+\hat c_i+\hat f_t$
are the saturated fitted values and $\hat u$ are the saturated residuals.
Every regressor of \eqref{eq:coarsened} is a regressor of \eqref{eq:etwfe}
or a sum of such regressors, so $\hat u$ is orthogonal to each of them.
The normal equations of \eqref{eq:coarsened} are therefore the same for
$y$ as for $\hat y$, and the coarsened regression of $y$ has the same
estimates as the coarsened regression of $\hat y$. The vector $\hat y$
lies in the span of the saturated regressors, so the saturated regression
fits it exactly. That is, $\hat y$ is a panel of the form \eqref{eq:outcome}
without error, with parameters $\hat\tau(g,t)$, $\hat c_i$ and $\hat f_t$,
which are also its saturated estimates.
Appendix~\ref{app:one-cohort-zero-residuals} proves parts~(i)--(iv) for
every outcome vector whose saturated residuals are zero. Applied to
$\hat y$, this gives the parts in every sample. The conditional means
follow because the coefficients of the system depend only on the cohort
sizes and dates, which are functions of $X$, and because
$\mathrm{E}[\hat\tau(g,t)\mid X]=\tau(g,t)$. The probability limits are
Theorem~\ref{thm:asymp-leakage}(ii).
\end{proof}

\subsection{Leakage from one coarsened treated cohort when the saturated residuals are zero}
\label{app:one-cohort-zero-residuals}

By Appendix~\ref{app:proof-one-cohort}, it suffices to prove parts
(i)--(iv) of Theorem~\ref{thm:one-cohort} for an outcome vector whose
saturated residuals are zero,
$y_{it}=\sum_g\sum_{s\ge g}\tau(g,s)\mathbf{1}_{it}(g,s)+c_i+f_t$. The
saturated estimates of such a vector are its parameters $\tau(g,s)$, $c_i$
and $f_t$. In this subsection, therefore, $\phi_t=\tilde f_t-f_t$ and
$\gamma_i=\tilde c_i-c_i$, and the system
\eqref{eq:one-period}--\eqref{eq:one-bin} is read with $\tau(C,t)$ in
place of $\hat\tau(C,t)$.

The system \eqref{eq:one-period}--\eqref{eq:one-bin} has as many equations
as unknowns. Take any solution of it, and complete it as follows:
\begin{itemize}[leftmargin=*,itemsep=1pt]
\item set
$\phi_t=0$ for $t<C$;
\item set $\gamma_i=0$ for the units of $C$ and of the
earlier treated cohorts;
\item set $\gamma_i=\gamma_h$ for the units of a later cohort
$h$ and $\gamma_i=\gamma_U$ for the never-treated units;
\item define the
cell values by part~(iii) and by $\tilde\tau(C,s)=\tilde\delta_C$.
\end{itemize}
We show
that these values satisfy conditions (a)--(c) of
Lemma~\ref{lem:normal-equations}, so that they are the coarsened
estimates. Since
$y_{it}=\sum_g\sum_{s\ge g}\tau(g,s)\mathbf{1}_{it}(g,s)+c_i+f_t$, the
residuals implied by these values are:
\begin{itemize}[leftmargin=*,itemsep=1pt]
\item every treated observation of a saturated treated cohort: $0$, by (iii);
\item earlier cohort $g$, $t<g$: $-\phi_t=0$, because $t<g<C$;
\item later cohort $h$, $t<h$: $-\gamma_h-\phi_t$;
\item never-treated units: $-\gamma_U-\phi_t$;
\item cohort $C$: $0$ for $t<C$, and $\tau(C,t)-\tilde\delta_C-\phi_t$ for $t\ge C$.
\end{itemize}
Condition~(a) holds by construction. We now check conditions~(b) and~(c).
The residuals of the units of earlier treated cohorts are all zero. A unit of a
later cohort $h$ has residuals that sum to
$-(h-1)\gamma_h-\sum_{s=C}^{h-1}\phi_s=0$, by \eqref{eq:one-unit}. A
never-treated unit has residuals that sum to
$-T\gamma_U-\sum_{s=C}^T\phi_s=0$, also by \eqref{eq:one-unit}. A unit of
$C$, and the bin indicator, have residuals that sum to the right-hand side
of \eqref{eq:one-bin}, or to $n_C$ times it, which is zero. Every uncoarsened cell covers only
zero residuals. A period $t\ge C$ covers nonzero residuals only for the
units of $C$, the never-treated units and the units of treated cohorts $h>t$. The
sum of these residuals is zero by \eqref{eq:one-period}. A period
$t<C$ covers nonzero residuals only for the never-treated units and the
later treated cohorts, and their sum is
$-\big(n_U\gamma_U+\sum_{h>C}n_h\gamma_h\big)$, the same for every
$t<C$. To show that this common value is zero, sum all the residuals in
two ways. Summing by units, the total is zero, because each unit's
residuals sum to zero. Summing by periods, the total is zero for every
$t\ge C$ plus the common value above for each of the $C-1\ge1$ periods
$t<C$. Hence $n_U\gamma_U+\sum_{h>C}n_h\gamma_h=0$, which is
\eqref{eq:one-balance}, and the periods $t<C$ satisfy condition~(b) as
well. The normalization holds because $\phi_1=0$.

Every solution of the system therefore gives the coarsened estimates, and
parts~(i) and~(iii) hold for it. For uniqueness, recall that the
coarsened estimates are unique (Lemma~\ref{lem:rank-coarse}), and that
every unknown of the system can be read off them. Indeed, $\tilde\delta_C$ is the
common value of $C$'s cells, $\phi_t=\tilde f_t-f_t$, and $\gamma_h$ and
$\gamma_U$ are $\tilde c_i-c_i$ for any unit $i$ of $h$ or of the
never-treated group. Two solutions of the system therefore coincide. In
particular, the homogeneous system, with $\tau(C,\cdot)\equiv0$, has only
the zero solution. A square linear system with this property has
exactly one solution for every right-hand side, which proves part~(ii).
For part~(iv), note that the solution is linear in $\tau(C,\cdot)$, with
coefficients built from the cohort sizes and dates only. If $\tau(C,t)$ is
the same constant for every $t$, then $\tilde\delta_C$ equals that
constant and all the errors are zero, so the weights sum to one.
Conversely, if every $\phi_t$ and every $\gamma$ is zero,
\eqref{eq:one-period} gives $\tau(C,t)=\tilde\delta_C$ for every $t\ge C$,
so the path of $C$ is flat.

\subsection{Proof of Corollary~\ref{cor:restricted-weights}}
\label{app:proof-restricted-weights}

\begin{proof}
In every sample, the coefficient $\tilde\theta_e$ is a row of
$(I-A_HR_H)\hat{\boldsymbol\tau}$ (Proposition~\ref{prop:coarsen-any}(i)
with $R_H$ in place of $R$), and its conditional mean is the same row of
$(I-A_HR_H)\boldsymbol\tau$. If $R_H\boldsymbol\tau=0$, then
$(I-A_HR_H)\boldsymbol\tau=\boldsymbol\tau$, so
$\tilde\omega_e'\boldsymbol\tau=\xi(e)$ for every array of the form
$\tau(g,s)=\xi(s-g)$. Taking $\xi$ equal to one at $e'$ and zero elsewhere
gives \eqref{eq:restricted-weights}. The decomposition of the conditional
mean follows because the weights at each $e'\ne e$ sum to zero, so
subtracting $\theta_{e'}$, or any other common value, from every effect at
$e'$ does not change the weighted sum.
\end{proof}

\subsection{The size of the never-treated group}
\label{sec:never-treated}

This subsection states the results summarized in
Section~\ref{sec:nevertreated-main}. By (R1), the conditional mean of a
restricted estimate is the restricted least-squares fit of the mean
outcomes $\mathrm{E}[y\mid X]$, which the saturated regression fits
exactly, whatever the number of units of each kind. A restricted
regression whose restriction is false cannot fit the mean outcomes
exactly. Any departure of the period effects from their true values raises the sum of squared residuals by the same amount for each never-treated unit. The more never-treated units
there are, the smaller is therefore the share of the treated cohorts' misfit that
the period effects absorb.

\begin{theorem}[The size of the never-treated group]
\label{thm:never-treated}
Let Assumption~\ref{ass:rank} hold and suppose the data are generated by
\eqref{eq:outcome} with $\mathrm{E}[u\mid X]=0$. Let $\tilde{\boldsymbol\tau}$
be the estimate under a restriction $R\boldsymbol\tau=0$ of full row rank.
Limits are taken as $n_U\to\infty$ with the treated cohorts' sizes fixed.
\begin{enumerate}[label=(\roman*),leftmargin=*,itemsep=2pt]
\item \emph{Saturated estimates and aggregates.}
  $\mathrm{E}[\hat{\boldsymbol\tau}\mid X]=\boldsymbol\tau$ for every
  $n_U\ge1$, so every aggregate whose weights involve only the treated
  cohorts' sizes is estimated with the same target $\omega'\boldsymbol\tau$
  whatever the size of the never-treated group. If
  $\mathrm{Var}(u\mid X)=\sigma^2I$, $\mathrm{Var}(\hat{\boldsymbol\tau}\mid X)$
  does not increase as $n_U$ grows.
\item \emph{Restricted estimates.} $\mathrm{E}[\tilde{\boldsymbol\tau}\mid X]$
    depends on the cohort sizes only through the shares $n_g/N$ and $n_U/N$.
  This conditional mean converges to $\Pi\boldsymbol\tau$, the estimand of the same
  restricted regression with the period effects known, that is, with
  $X'MX$ replaced by $D_0$ (Theorem~\ref{thm:leakage}). The error
  $-\Pi\,\mathrm{E}[\boldsymbol\Delta\mid X]$ is of order $n_R/n_U$, with
  the constants of Theorem~\ref{thm:leakage}(ii). If $\mathrm{Var}(u\mid X)=\sigma^2I$,
  $\mathrm{Var}(\tilde{\boldsymbol\tau}\mid X)$ does not increase and the
  noncentrality $\lambda$ of Proposition~\ref{prop:restriction-test} does not
  decrease as $n_U$ grows. Under Assumption~\ref{ass:asymp},
  $\tilde{\boldsymbol\tau}$ converges in probability to
    $\mathrm{E}[\tilde{\boldsymbol\tau}\mid X]$ with every share replaced by its
  population value. Parts (iii)--(v) hold for this probability limit as
  $\pi_U\to1$ with the treated cohorts' shares in fixed proportions, with
  an error of order $1-\pi_U$.
\item \emph{Coarsening.} Coarsen any set $\mathcal C$ of treated cohorts.
  Then $\mathrm{E}[\tilde\tau(g,s)\mid X]\to\tau(g,s)$ for every cohort
  $g\notin\mathcal C$, and $\mathrm{E}[\tilde\delta_C\mid X]\to\bar\tau_C$ for
  every $C\in\mathcal C$.
\item \emph{RTWFE.}
  $\mathrm{E}[\tilde\tau\mid X]$ is a weighted average of the cell effects, with
  weights that sum to one and are proportional to
  \begin{equation}
  n_g\sum_h\Big(\mathbf{1}[g=h]-\frac{n_h}{N}\Big)\Big(\mathbf{1}[s\ge h]-\frac{T-h+1}{T}\Big),
  \label{eq:rtwfe-weights}
  \end{equation}
  the sum running over the treated cohorts. As $n_U$ grows,
  $\mathrm{E}[\tilde\tau\mid X]$ moves monotonically to
  $\sum_gn_g(g-1)(T-g+1)\,\bar\tau_g\big/\sum_gn_g(g-1)(T-g+1)$.
\item \emph{Event-study regression.} For every $e$,
  $\mathrm{E}[\tilde\theta_e\mid X]$ converges to a limit
  $\tilde\theta^{\infty}_e$, and the limits satisfy
  \begin{equation}
  \tilde\theta^{\infty}_e=\theta_e-\sum_{g\in\mathcal G_e}\frac{n_g}{N_e}\,\gamma_g,\qquad
  \gamma_g=\frac1T\sum_{s=g}^{T}\big(\tau(g,s)-\tilde\theta^{\infty}_{s-g}\big),
  \label{eq:es-limit}
  \end{equation}
  where $\theta_e$ is the event-study aggregate and $\gamma_g$ is the limit
  of $\mathrm{E}[\tilde c_i-\hat c_i\mid X]$ for the units of cohort $g$.
  $\tilde\theta^{\infty}_e=\theta_e$ for every $e$ if and only if, for every
  treated cohort $g$, $\sum_{s=g}^{T}\big(\tau(g,s)-\theta_{s-g}\big)=0$.
\end{enumerate}
\end{theorem}

Appendix~\ref{app:never-treated-proof} gives the proof, and the
replication package verifies each part exactly on random
designs.\replication{6\_never\_treated\_share.py}

\paragraph{Which biases vanish.} By Lemma~\ref{lem:xmx}, the number of
never-treated units enters the estimates only through the estimation of
the period effects. With more never-treated units, the period effects are closer to their saturated values. A bias that arises because a restriction moves
the period effects therefore shrinks as the never-treated group grows,
and it vanishes in the limit. A bias that would arise even if the period effects were known does not vanish. We now apply this distinction to the three kinds of
restricted regression.

\emph{Coarsening} (part~iii). The leakage of
Section~\ref{sec:coarsening} passes entirely through the period effects.
Later treated cohorts' unit effects move only by inheriting the errors in
the period effects of their pre-treatment periods. The leakage therefore
vanishes in the limit, though not for a never-treated group of fixed
relative size (Proposition~\ref{prop:coarsen-any}(iv)). The leakage is at most of
order $n_R/n_U$ (Theorem~\ref{thm:leakage}(ii)), though not necessarily
monotone in $n_U$ cell by cell. What remains in the limit is the
coarsened coefficient, centred on $\bar\tau_C$, an aggregate that does not
show how the cohort's treatment effects change over time. A treated cohort whose treatment effects average zero is
reported as having an effect of zero, however many never-treated units the
panel has.

\emph{RTWFE} (part~iv). The sum in \eqref{eq:rtwfe-weights} is the
two-way demeaned treatment dummy $w_{it}$ of cohort $g$ in period $s$. The
weights are therefore those of
\citet{deChaisemartinDHaultfoeuille2020}, written in terms of cohort
sizes. The terms of the sum with $h\ne g$, which include the negative
contributions of the treated cohorts that adopted before period $s$, are
proportional to $n_h/N$. As the never-treated group grows, these terms
vanish, and with them any negative weight.
\citet[Proposition~4]{BorusyakJaravelSpiess2024} give the condition under
which the static specification has no negative weights. In the limit,
cohort $g$'s average treatment effect is weighted by $n_g(g-1)(T-g+1)$, that is, by
its size times the product of its numbers of pre-treatment and treatment
periods. This is the variance weighting of \citet{GoodmanBacon2021} for the
comparisons with the never-treated group. The limit weights equal those of
$\theta^O$ only when $(g-1)(T-g+1)$ is the same for every treated cohort,
and never those of $\theta^S$ with two or more treated cohorts.

\emph{Event-study regression} (part~v). In the event-study regression, the restriction itself links the treated cohorts. Even with the period effects known, each unit effect
absorbs $1/T$
of its cohort's total deviation from the restricted path. The
coefficient at $e$ is centred on the event-study aggregate minus the
average of these errors over the treated cohorts observed at $e$. The
contamination of Corollary~\ref{cor:restricted-weights} therefore survives
a never-treated group of any size. It vanishes in the limit only under the
zero-sum condition of part~(v), a property of the treatment effects and not
of the design. The contamination can even grow with $n_U$. With few never-treated units,
the event-study coefficients have two biases, one from the period effects and one from the unit effects, and the two can partly offset each other. A larger
never-treated group removes the first bias, and the second then appears in full.

\subsection{Proof of Theorem~\ref{thm:never-treated}}
\label{app:never-treated-proof}

We begin with the structure of the moment matrix. By Lemma~\ref{lem:xmx},
$X'MX=D_0-D_1/N$, where $D_0$ has the entries
$n_g\mathbf{1}[g=h](\mathbf{1}[s=r]-1/T)$ and $D_1$ has the entries
$n_gn_h(\mathbf{1}[s=r]-1/T)$. Both matrices depend on the treated cohorts
only. The matrix $D_0$ is positive definite. It is block diagonal. Its
block for cohort $g$ is $n_g$ times the difference between the identity and $1/T$ times
the matrix of ones on the cohort's $T-g+1<T$ cells, and it has the eigenvalues
$n_g$ and $n_g(g-1)/T>0$. The matrix $D_1$ is positive semi-definite,
because it is the Gram matrix of the vectors
$\big(n_g(\mathbf{1}[t=s]-1/T)\big)_{t=1}^T$, one for each cell $(g,s)$.
Indeed $\sum_t(\mathbf{1}[t=s]-1/T)(\mathbf{1}[t=r]-1/T)=\mathbf{1}[s=r]-1/T$.
Hence $X'MX$ does not decrease, in the order of positive semi-definite
matrices, as $n_U$, and with it $N$, grows, and it tends to $D_0$.

\emph{Part (i).} The representation
$\hat{\boldsymbol\tau}=\boldsymbol\tau+(X'MX)^{-1}X'Mu$ gives the centre
$\boldsymbol\tau$ for every design that satisfies
Assumption~\ref{ass:rank}, and the weights of the aggregates do not
involve $n_U$. Under spherical errors the variance is
$\sigma^2(X'MX)^{-1}$, which does not increase, because $X'MX$ does not
decrease.

\emph{Part (ii).} By (R1),
$\mathrm{E}[\tilde{\boldsymbol\tau}\mid X]=(I-AR)\boldsymbol\tau$, and the
matrix $A$ does not change when $X'MX$ is multiplied by a positive number.
Dividing $X'MX$ by $N$ leaves the entries
$(n_g/N)(\mathbf{1}[g=h]-n_h/N)(\mathbf{1}[s=r]-1/T)$, which depend on the
shares only. As a function of $x=1/N$, $A$ is a ratio of polynomials whose
denominator does not vanish at $x=0$, because $D_0$ and $RD_0^{-1}R'$ are
invertible. Therefore $A$ converges to $A_0=D_0^{-1}R'(RD_0^{-1}R')^{-1}$,
with an error of order $x$, which is of order $1/n_U$. The matrix $D_0$ is
the moment matrix of the cell indicators in the regression of $y_{it}-f_t$,
over the treated units, on unit dummies and cell indicators, because
removing the unit dummies demeans each unit's cell indicators over its $T$
periods. The vector $(I-A_0R)\boldsymbol\tau$ is therefore the estimand of
the restricted regression with the period effects known. It equals
$\Pi\boldsymbol\tau$, because $I-A_0R$ and $\Pi$ are both the projection
on the null space of $R$ that is orthogonal in the metric $D_0$. By
Theorem~\ref{thm:leakage}(i), applied to the conditional means, the error
is $-\Pi\,\mathrm{E}[\boldsymbol\Delta\mid X]$. The projection $\Pi$ does
not lengthen a vector in the metric $D_0$. By step~2 of
Appendix~\ref{app:proof-leakage},
$\boldsymbol\Delta'D_0\boldsymbol\Delta=\boldsymbol\phi'\Xi'D_0^{-1}\Xi\boldsymbol\phi\le N_0\|M_T\boldsymbol\phi\|^2$.
Hence, by Theorem~\ref{thm:leakage}(ii), the error is at most
$N_0^{1/2}(n_R/n_U)\,m_R$ in that metric, with $m_R$ computed from
$\boldsymbol\tau$. Under spherical errors,
$\mathrm{Var}(\tilde{\boldsymbol\tau}\mid X)=\sigma^2H(H'X'MXH)^{-1}H'$ for
any matrix $H$ whose columns span the null space of $R$ \citep{Rao1973}.
This variance does not increase, because $X'MX$ does not decrease, and
$\sigma^2\lambda=(R\boldsymbol\tau)'[R(X'MX)^{-1}R']^{-1}R\boldsymbol\tau$
does not decrease, for the same reason. Under Assumption~\ref{ass:asymp},
$n_g/N\xrightarrow{p}\pi_g$ and $\hat{\boldsymbol\tau}\xrightarrow{p}\boldsymbol\tau$
(Theorem~\ref{thm:asymp-normality}), and
$\tilde{\boldsymbol\tau}=(I-AR)\hat{\boldsymbol\tau}$ in every sample. The
matrix $A$ is continuous at the probability limit of $X'MX/N$, which has
the entries $\pi_g(\mathbf{1}[g=h]-\pi_h)(\mathbf{1}[s=r]-1/T)$ and is
positive definite when $\pi_U>0$. The continuous mapping theorem then gives
the probability limit. With the relative sizes $\pi_g/(1-\pi_U)$ of the
treated cohorts held fixed, that matrix divided by $1-\pi_U$ is
$D_0-(1-\pi_U)D_1$, evaluated at those sizes. The argument above, with
$1-\pi_U$ in place of $1/N$, gives the limits as $\pi_U\to1$.

Parts~(iii)--(v) concern the limit $(I-A_0R)\boldsymbol\tau$, the
minimizer of $(\boldsymbol\tau-\mathbf b)'D_0(\boldsymbol\tau-\mathbf b)$
over the vectors $\mathbf b$ with $R\mathbf b=0$. Because $D_0$ is block
diagonal, with $d_{gs}=\tau(g,s)-b(g,s)$ this objective is
\[
\sum_gn_g\Big[\sum_{s\ge g}d_{gs}^2-\frac1T\Big(\sum_{s\ge g}d_{gs}\Big)^2\Big].
\]

\emph{Part (iii).} Coarsening leaves each coarsened treated cohort a level of its
own, so by Theorem~\ref{thm:leakage}(iii) the limit $\Pi\boldsymbol\tau$
is the size-weighted least-squares fit of $\boldsymbol\tau$ under the
restriction. This fit leaves the cells of the uncoarsened cohorts
unchanged, and it sets the cells of each coarsened cohort to their simple average $\bar\tau_C$.

\emph{Part (iv).} The restriction of RTWFE sets every cell to a
common value $b$. For a positive definite matrix $G$, the minimizer of
$(\boldsymbol\tau-b\mathbf 1)'G(\boldsymbol\tau-b\mathbf 1)$ is
$b=\mathbf 1'G\boldsymbol\tau/\mathbf 1'G\mathbf 1$. With $G=X'MX$, the
entry of $\mathbf 1'G$ for cell $(g,s)$ is the sum of \eqref{eq:xmx-entry}
over the cells $(h,r)$ with $r\ge h$, which is \eqref{eq:rtwfe-weights}.
The numerator and the denominator of $b$ are affine in $1/N$, and the
denominator is positive for every $N$ and in the limit. Thus $b$ is a ratio
of affine functions of $1/N$ without a pole, and it is therefore
monotone. At $1/N=0$, the weight of cell $(g,s)$ is proportional to
$n_g(1-(T-g+1)/T)=n_g(g-1)/T$, and summing over cohort $g$'s $T-g+1$ cells
gives the stated limit.

\emph{Part (v).} The restriction of the event-study regression sets
$b(g,g+e)$ to a common value $\vartheta_e$ for every treated cohort. Setting the
derivative of the objective with respect to $\vartheta_e$ to zero gives
$\sum_{g\in\mathcal G_e}n_g\big(d_{g,g+e}-\frac1T\sum_sd_{gs}\big)=0$,
which is \eqref{eq:es-limit} with $\gamma_g=\frac1T\sum_sd_{gs}$. The
solution is unique, because the objective is strictly convex in
$\vartheta$. The restricted unit and period effects are the two-way
fixed-effects fit of $\mathrm{E}[y\mid X]-X\mathbf b$. The period means of
$X(\boldsymbol\tau-\mathbf b)$ involve only the $N-n_U$ treated units, and
they vanish as $N$ grows. The error in a treated unit's effect therefore tends to
its mean of $d_{gs}$ over the $T$ periods, which is $\gamma_g$. If every
cohort's deviations from the event-study path sum to zero, then
$\vartheta_e=\theta_e$ solves the equations with every $\gamma_g=0$, so it
is the solution. Conversely, if $\tilde\theta^{\infty}_e=\theta_e$ for
every $e$, then $\sum_{g\in\mathcal G_e}n_g\gamma_g=0$ for every $e$. As
$e$ increases, the set $\mathcal G_e$ runs through the sets of the $j$
earliest cohorts, for $j=K,\dots,1$, so every $\gamma_g$ is zero. Together
with $\tilde\theta^{\infty}=\theta$, this is the zero-sum condition.

\subsection{The test at the level of assignment}
\label{app:proof-assignment}

This subsection proves the representation \eqref{eq:cluster-rep} and
Proposition~\ref{prop:exact-pooled}. It also derives the degrees of freedom
$\nu^*$, gives the restricted likelihood of the scaled version, and sets
out the implementation of Hagemann's test.

\paragraph{The representation \eqref{eq:cluster-rep}.} By the proof of
Lemma~\ref{lem:xmx}, the two-way demeaned indicator of cell $(g,s)$ at
observation $(i,t)$ is $(\mathbf{1}[G_i=g]-n_g/N)(\mathbf{1}[t=s]-1/T)$.
Therefore, for any outcome vector, $X'My=\sum_i\Gamma_{G_i}M_T\mathbf y_i$,
where $\mathbf y_i$ is unit $i$'s $T$-vector of outcomes. Summing over
the units of each cluster gives $X'My=\sum_jn_j\Gamma_{G_j}M_T\bar{\mathbf y}_j$.
Applying this to the errors in
$\hat{\boldsymbol\tau}-\boldsymbol\tau=(X'MX)^{-1}X'Mu$ gives
\eqref{eq:cluster-rep}. The same argument, with lead cells added, gives
the representation for the SUNAB regression, that is, for
the CALSA estimates.

The representation extends to unit-specific polynomial trends. Suppose
that each unit also has a polynomial trend in time, of the same degree for
every unit, and let $M_P$ be the $T\times T$ matrix that removes from a
$T$-vector its least-squares fit on the polynomials of that degree. The
unit-specific polynomials and the period effects are removed by the matrix
$M_N\otimes M_P$. This matrix is
idempotent, and it annihilates both the polynomials and the period effects.
It removes nothing outside their span, because
$\boldsymbol\iota_N\otimes\mathbf f=\boldsymbol\iota_N\otimes M_P\mathbf f+\boldsymbol\iota_N\otimes(I_T-M_P)\mathbf f$
and the second term is a polynomial for every unit. The demeaned cell
indicator is then $(\mathbf{1}[G_i=g]-n_g/N)$ times column $s$ of $M_P$,
and the argument above gives \eqref{eq:cluster-rep} with $M_P$ in place of
$M_T$, provided that $X'MX$ is nonsingular. Nonsingularity requires every
treated cohort to have at least one more pre-treatment period than the degree of the
trends. The test then uses the deviations of $M_P\bar{\mathbf y}_j$, and
$T-1$ in the restricted likelihood below becomes the rank of $M_P$.

\paragraph{Proof of Proposition~\ref{prop:exact-pooled}.} For part~(i),
the cluster sizes are equal within cohorts, so $n_j=n_h$ for every cluster
$j$ of cohort $h$. Separability then gives
$R\hat{\boldsymbol\tau}-R\boldsymbol\tau=S\sum_ha_hn_hJ_h\bar{\boldsymbol\varepsilon}_h$,
where $J_h$ is the number of clusters of cohort $h$ and
$\bar{\boldsymbol\varepsilon}_h$ is the unweighted average of their
vectors. The covariance estimate $\hat\Lambda$, on the other hand, is a
function of the deviations
$M_T(\boldsymbol\varepsilon_j-\bar{\boldsymbol\varepsilon}_{G_j})$ only,
because the mean parameters cancel within each treated cohort and each cluster.
Under normality, the cohort averages and the deviations are independent.
Under $R\boldsymbol\tau=0$, $R\hat{\boldsymbol\tau}$ is normal with mean
zero and variance $\big(\sum_hJ_hn_h^2a_h^2\big)S\Lambda S'$, while
$R\hat V_\Lambda R'=\big(\sum_hJ_hn_h^2a_h^2\big)S\hat\Lambda S'$.
Moreover, because $L_j=L_jM_T$, we have $S=SM_T$, so
$\nu_JS\hat\Lambda S'\sim W_q(S\Lambda S',\nu_J)$. Hence $W$ is
Hotelling's $T^2$ statistic with $\nu_J$ degrees of freedom, and
$\frac{\nu_J-q+1}{\nu_Jq}\,W\sim F(q,\nu_J-q+1)$.

For part~(ii), the vectors $\mathbf z_j=n_j^{1/2}\boldsymbol\varepsilon_j$
are independent $N(0,\Lambda_B)$. Separability gives
$R\hat{\boldsymbol\tau}-R\boldsymbol\tau=S\sum_ha_hn_h\bar{\boldsymbol\varepsilon}^{w}_h$,
where $\bar{\boldsymbol\varepsilon}^{w}_h$ is the size-weighted average of
cohort $h$'s vectors, whose variance is $\Lambda_B/n_h$. Within cohort
$h$, the weighted deviations
$n_j^{1/2}(\boldsymbol\varepsilon_j-\bar{\boldsymbol\varepsilon}^{w}_h)$
are the residuals of the orthogonal projection of the $\mathbf z_j$ on the
unit vector proportional to $(n_j^{1/2})_{j\in h}$. The average
$\bar{\boldsymbol\varepsilon}^{w}_h$ is proportional to the coefficient of
that projection. The two are therefore independent, and the size-weighted
$\nu_J\hat\Lambda$ is distributed as $W_T(M_T\Lambda_BM_T,\nu_J)$. Under
$R\boldsymbol\tau=0$, $R\hat{\boldsymbol\tau}$ has variance
$\big(\sum_hn_ha_h^2\big)S\Lambda_BS'$ and
$R\hat V_\Lambda R'=\big(\sum_hn_ha_h^2\big)S\hat\Lambda S'$, and the
argument of part~(i) applies.

\paragraph{The degrees of freedom.} For a general restriction, which is
not separable, the reference distribution is approximate, and its degrees
of freedom are
\begin{equation}
\nu^*=\frac{q^2+q}{\nu_J^{-1}\sum_{j,j'}\big[\mathrm{tr}(G_{jj'}\hat\Lambda G_{jj'}\hat\Lambda)+\mathrm{tr}(G_{jj'}\hat\Lambda)^2\big]},\qquad
G_{jj'}=L_j'R'\big(R\hat V_\Lambda R'\big)^{-1}RL_{j'} .
\label{eq:nu-star}
\end{equation}
This choice equates
$\mathrm{E}\,\mathrm{tr}\big[\big((RV_\Lambda R')^{-1}R\hat V_\Lambda R'-I\big)^2\big]$,
computed under $\nu_J\hat\Lambda\sim W_T(M_T\Lambda M_T,\nu_J)$ with
$\hat\Lambda$ in place of $\Lambda$, to its value $(q^2+q)/\nu^*$ for a
matrix distributed as $W_q(RV_\Lambda R',\nu^*)/\nu^*$, where
$V_\Lambda=\sum_jL_j\Lambda L_j'$. This is the moment matching by which
\citet{NelvanderMerwe1986} approximate a sum of Wishart matrices by a
single Wishart matrix, as in the approximate Hotelling test of
\citet{PustejovskyTipton2018}. In the separable case, $\nu^*=\nu_J$. With
cohort-specific matrices, the sum runs over the pairs of clusters that
share a matrix, and each pair is divided by the degrees of freedom of that matrix. For the size-weighted version, $L_j$ becomes $n_j^{-1/2}L_j$, and
$\hat\Lambda$ is its own estimate. For a single linear combination
$\boldsymbol\omega'\hat{\boldsymbol\tau}$, \eqref{eq:nu-star} reduces to
$\nu^*=\nu_J(\boldsymbol\omega'\hat V_\Lambda\boldsymbol\omega)^2/\sum_{j,j'}(\boldsymbol\omega'L_j\hat\Lambda L_{j'}'\boldsymbol\omega)^2$,
the form of \citet{Satterthwaite1946} that
\citet{PustejovskyTipton2018} use for $t$-tests. Confidence intervals then
use the $t$ distribution with $\nu^*$ degrees of freedom.

\paragraph{The scaled version.} Let
$\mathrm{Var}(\boldsymbol\varepsilon_j)=v_j\Lambda$. Within a cohort $h$
with $J_h\ge2$ clusters, the vectors $M_T\bar{\mathbf y}_j$ are, under
normality, independent, with a mean that is common to the cohort and with
covariance matrix $v_jM_T\Lambda M_T$, of rank $T-1$. Restricted maximum likelihood integrates out the
cohort means. With $\Lambda$ profiled out, the restricted log likelihood is, up to a
constant,
\[
-\tfrac12\Big[\nu_J\log\big|\hat\Lambda_v\big|_+
+(T-1)\sum_{h:J_h\ge2}\Big(\sum_{j\in h}\log v_j+\log\sum_{j\in h}v_j^{-1}\Big)\Big],
\]
where $|\cdot|_+$ is the product of the $T-1$ nonzero eigenvalues,
$\nu_J\hat\Lambda_v=\sum_jv_j^{-1}M_T(\bar{\mathbf y}_j-\bar{\mathbf y}^{v}_{(G_j)})(\bar{\mathbf y}_j-\bar{\mathbf y}^{v}_{(G_j)})'M_T$,
and $\bar{\mathbf y}^{v}_{(h)}$ is the average of cohort $h$'s
$\bar{\mathbf y}_{j'}$ weighted by $1/v_{j'}$. A treated cohort of one cluster
contributes nothing. With $v_j=v_j(\mu)$, the estimate $\hat\mu$ maximizes
this function over $[0,1]$, and twice its difference between $\hat\mu$ and
an end of the interval is the likelihood-ratio statistic for that end.
Given the $v_j$, $\hat\Lambda_v$ is Wishart with $\nu_J$ degrees of
freedom. However, $R\hat{\boldsymbol\tau}=\sum_jRL_j\boldsymbol\varepsilon_j$
weights the clusters of a treated cohort by $n_j$. Under separability it is a
multiple of the average of the $\boldsymbol\varepsilon_j$ weighted by
$n_j$. This average is independent of the deviations from the average
weighted by $1/v_j$ only if the two weightings agree, that is, if $v_j$ is
constant within each treated cohort or proportional to $1/n_j$. These two cases are exactly
the two parts of Proposition~\ref{prop:exact-pooled}, which explains why
the scaled version is not exact at an intermediate $\mu$.

\paragraph{A scalar restriction with a single treated cluster.} For a
scalar restriction $\boldsymbol\omega'\boldsymbol\tau=0$, write
$\boldsymbol\omega'L_j=n_j\boldsymbol\beta_{G_j}'$, so that
$\boldsymbol\omega'\hat{\boldsymbol\tau}=\sum_jn_j\boldsymbol\beta_{G_j}'\bar{\mathbf y}_j$
by \eqref{eq:cluster-rep}. Because $\sum_hn_h\Gamma_h=0$, with the sum
running over the treated cohorts and the never-treated group, the vector
$\boldsymbol\beta=\sum_{h\ne U}n_h\boldsymbol\beta_h$ equals
$-n_U\boldsymbol\beta_U$, and therefore
$\boldsymbol\omega'\hat{\boldsymbol\tau}=\hat\theta_1-\sum_{j:G_j=U}n_j\hat\theta_{U,j}/n_U$.
Here $\hat\theta_1=\sum_{j:G_j\ne U}n_j\boldsymbol\beta_{G_j}'\bar{\mathbf y}_j$
combines the treated clusters, and
$\hat\theta_{U,j}=\boldsymbol\beta'\bar{\mathbf y}_j$ is computed from
never-treated cluster $j$ alone. With period effects $\mathbf f$, every
$\hat\theta_{U,j}$ has mean $\boldsymbol\beta'\mathbf f$, and $\hat\theta_1$
has mean $\boldsymbol\beta'\mathbf f+\boldsymbol\omega'\boldsymbol\tau$,
because $\boldsymbol\beta_h'\boldsymbol\iota=0$. These statistics are
independent, and they are normal if the clusters' mean errors are. The
rearrangement test of \citet[Algorithm~3.4]{Hagemann2025} of equal means,
with the never-treated clusters, $J_U$ in number, as controls, is
therefore a test of $\boldsymbol\omega'\boldsymbol\tau=0$ that does not
assume equal variances. The rearrangement test assumes instead that the standard deviation of
$\hat\theta_1$ is at most $\eta$ times the second smallest of the standard
deviations of the $\hat\theta_{U,j}$, for a chosen $\eta$. The size of the rearrangement test is
then at most $\alpha$ \citep[Theorem~2.1]{Hagemann2025}. The
implementation has three steps.
\begin{enumerate}[label=(\arabic*),leftmargin=*,itemsep=1pt]
\item Compute $\hat\theta_1$ and the $J_U$ statistics $\hat\theta_{U,j}$
  above, with $\boldsymbol\beta_h$ from \eqref{eq:cluster-rep}.
\item Compute his weight $\varpi$, the smallest value in $(0,1)$ at which his
  bound on the size of the one-sided test equals $\alpha/2$
  \citep[eqs.~(2.4)--(2.5)]{Hagemann2025}:
  \begin{multline*}
  2^{-(J_U+1)}+\int_0^\infty\Phi\big((1-\varpi)\eta z\big)^{J_U-1}\Phi'(z)\,dz\\
  +\inf_{\upsilon>0}\Big[\Phi\big(\sqrt{J_U-1}\,\varpi\upsilon\big)^{J_U-1}+2\Phi(-J_U\upsilon)\Big]=\frac{\alpha}{2},
  \end{multline*}
    with $\Phi$ the standard normal distribution function. The integral and the
  infimum are computed numerically.
\item With $\bar\theta_U$ the controls' unweighted average, reject when
  $(1-\varpi)|\hat\theta_1-\bar\theta_U|$ exceeds the largest deviation of a
  $\hat\theta_{U,j}$ from $\bar\theta_U$ on the side of $\hat\theta_1$. This is
  step~(4c) of his Algorithm~3.4. When $\hat\theta_1$ lies above
  $\bar\theta_U$, his test function, his (2.1)--(2.3), rejects exactly when the
    treated deviation shrunk by the factor $1-\varpi$, like the one stretched by
  $1+\varpi$, is at least every control's deviation $\hat\theta_{U,j}-\bar\theta_U$.
  Below $\bar\theta_U$ the same holds with every sign reversed.
\end{enumerate}
In words, the treated clusters' statistic, even after it is shrunk toward
the controls' average by the factor $1-\varpi$, must lie beyond every
control on the same side. The difference then cannot be attributed to
a treated statistic that is merely more variable than the controls.

\subsection{The running example in detail}
\label{app:running}

\subsubsection{The sample}
\label{app:run-sample}

The design of the running panel is given in
Section~\ref{sec:running-setup}. The errors, drawn from the standard
normal distribution and rounded to multiples of $0.3$, are
\begin{center}
\small
\begin{tabular}{@{}lcccc|lcccc|lcccc@{}}
\toprule
$u_{it}$ & $1$ & $2$ & $3$ & $4$ & & $1$ & $2$ & $3$ & $4$ & & $1$ & $2$ & $3$ & $4$\\
\midrule
$k_1$ & $0.3$ & $0.9$ & $0.3$ & $-1.2$ & $\ell_1$ & $-0.6$ & $-0.3$ & $-0.6$ & $0.6$ & $U_1$ & $-2.7$ & $-1.8$ & $-0.3$ & $-0.3$\\
$k_2$ & $0.9$ & $0.3$ & $-0.6$ & $0.6$ & $\ell_2$ & $0$ & $-0.3$ & $-0.9$ & $-0.3$ & $U_2$ & $0.3$ & $0.3$ & $2.1$ & $-1.2$\\
$k_3$ & $0.3$ & $0.3$ & $0$ & $0.6$ & $\ell_3$ & $0$ & $-0.3$ & $1.2$ & $0.9$ & $U_3$ & $-0.3$ & $2.1$ & $0.6$ & $0.6$\\
\midrule
mean & $0.5$ & $0.5$ & $-0.1$ & $0$ & & $-0.2$ & $-0.3$ & $-0.1$ & $0.4$ & & $-0.9$ & $0.2$ & $0.8$ & $-0.3$\\
\bottomrule
\end{tabular}
\end{center}
Adding the cohort means of these errors to the cohort means of
$c_i+f_t+\tau(G_i,t)$ gives the cohort means reported in
Section~\ref{sec:running-setup}. With the cells ordered
$(k,2),(k,3),(k,4),(\ell,3),(\ell,4)$, the moment matrix of the design is
\[
X'MX=\tfrac14\begin{pmatrix}
6 & -2 & -2 & 1 & 1 \\
-2 & 6 & -2 & -3 & 1 \\
-2 & -2 & 6 & 1 & -3 \\
1 & -3 & 1 & 6 & -2 \\
1 & 1 & -3 & -2 & 6
\end{pmatrix},
\]
whose inverse,
\[
(X'MX)^{-1}=\tfrac{1}{12}\begin{pmatrix}
12 & 6 & 6 & 0 & 0 \\
6 & 15 & 7 & 6 & 2 \\
6 & 7 & 15 & 2 & 6 \\
0 & 6 & 2 & 12 & 4 \\
0 & 2 & 6 & 4 & 12
\end{pmatrix},
\]
determines every result of the running example: the variances of the estimates, the restricted estimands and the leakage. By Lemma~\ref{lem:xmx}, the entries of $X'MX$ are
$n_g(\mathbf{1}[g=h]-n_h/N)(\mathbf{1}[s=r]-1/T)$, with $n_g=3$ for both
treated cohorts, $N=9$ units and $T=4$ periods.

\subsubsection{Tests}

Table~\ref{tab:running-tests} tests the restriction behind each summary
of the running example (Section~\ref{sec:running-report}). The tests reject every restriction that is false in this design, with $p$-values of at most $0.003$. The test of
parallel trends, which hold in this design, does not reject.

\begin{table}[htbp]
\centering
\caption{Tests of the restriction behind each summary in the running example}
\label{tab:running-tests}
\small
\setlength{\tabcolsep}{4.5pt}
\begin{tabular}{@{}llcccccc@{}}
\toprule
 & & & & \multicolumn{2}{c}{$p$-value} & $\lambda$ & Power\\
\cmidrule(lr){5-6}
Restriction & Summary it supports & $q$ & $F$ & $F$ & pooled & (exact) & (exact)\\
\midrule
$\ell$'s path flat & $\ell$'s bin coefficient & $1$ & $93.84$ & $<0.001$ & $<0.001$ & $48.0$ & $1.00$\\
$k$'s path flat & $k$'s bin coefficient & $2$ & $33.03$ & $<0.001$ & $0.003$ & $51.3$ & $1.00$\\
homogeneity at $e=0$ & $\theta_0$ & $1$ & $207.89$ & $<0.001$ & $<0.001$ & $162.0$ & $1.00$\\
homogeneity at $e=1$ & $\theta_1$ & $1$ & $428.65$ & $<0.001$ & $<0.001$ & $252.5$ & $1.00$\\
homogeneity at $e=0,1$ & event-study regression & $2$ & $275.43$ & $<0.001$ & $<0.001$ & $356.0$ & $1.00$\\
equal cohort averages & $\theta^O$ as each cohort's average & $1$ & $503.61$ & $<0.001$ & $<0.001$ & $336.5$ & $1.00$\\
all treatment effects equal & RTWFE & $4$ & $149.63$ & $<0.001$ & $<0.001$ & $388.4$ & $1.00$\\
\addlinespace
no lead for $\ell$ in period $1$ & parallel trends & $1$ & $1.51$ & $0.236$ & $0.118$ & $0$ & $0.05$\\
\bottomrule
\end{tabular}
\par\vspace{4pt}
\begin{minipage}{0.92\textwidth}
\footnotesize\raggedright
\textit{Notes:} $F=\big((\mathrm{SSR}_R-\mathrm{SSR})/q\big)/\hat\sigma^2$
(Proposition~\ref{prop:restriction-test}(i)), where $\mathrm{SSR}=13.995$ and
$\hat\sigma^2=0.74$ come from
$y_{it}=\sum_g\sum_{s\ge g}\tau(g,s)\mathbf{1}_{it}(g,s)+c_i+f_t+u_{it}$
on $19$ degrees of freedom and $\mathrm{SSR}_R$ from the same regression
under the restriction. The $5\%$ critical values are $4.38$, $3.52$ and
$2.90$ for $q=1,2,4$. $\lambda$ is the noncentrality for $\sigma^2=1$,
and power is the rejection probability of the $5\%$ test. The last row
tests the SUNAB lead, the restriction
that turns that regression into ETWFE, on $(1,18)$ degrees of
freedom. Parallel trends hold, so $\lambda=0$ there and the power is the
size. ``Pooled'': the pooled-covariance test of
Section~\ref{sec:assignment-tests} with the nine units as clusters
($\nu_J=6$, $\nu^*$ between $6.0$ and $10.2$). $F$ and the $p$-values are
computed from the sample. $\lambda$ and the power depend only on the
design and the treatment effects and are exact.
\par Source: \texttt{1\_running\_example.py}.
\end{minipage}
\end{table}

\subsection{Simulation evidence on the tests}
\label{app:testing}

The simulations behind Section~\ref{sec:assignment-tests} copy the county
minimum-wage panel \texttt{mpdta} of \citet{CallawaySantAnna2021}. The simulated panels have the
$29$ states, the treated cohorts and the county counts of \texttt{mpdta}, and $T=5$. One state with $20$ counties adopts in
$2004$, three states with $40$ counties adopt in $2006$, nine states with
$131$ counties adopt in $2007$, and sixteen states with $309$ counties are
never treated. Each county's error is a state shock plus county
noise with the within-state covariance matrix of the never-treated states
of \texttt{mpdta}. The state shocks are normal or $t(5)$, with the
covariance matrix $\hat\Lambda_A$ of the size model of
Assumption~\ref{ass:clusters}. This matrix is estimated by regressing the
outer products $\mathbf d_j\mathbf d_j'$ of the states' deviations on their
expectations, which are
$(1-1/J_h)\Lambda_A+\big[(1-2/J_h)/n_j+J_h^{-2}\sum_{k\in h}1/n_k\big]\Lambda_B$
for a state $j$ of a cohort $h$ with $J_h\ge2$ states. The estimate is then projected on the positive semi-definite matrices.

Table~\ref{tab:sim-d3} compares the following tests:
\begin{itemize}[leftmargin=*,itemsep=1pt]
\item the exact $F$ test;
\item the Wald tests clustered by county and by state, with CR1;
\item CR2 with the
approximate Hotelling test, and WCR,
both clustered by state;
\item the two versions of the pooled-covariance test;
\item for the two scalar restrictions, the test of \citet{Hagemann2025}
with the sixteen never-treated states as controls
(Appendix~\ref{app:proof-assignment}).
\end{itemize}

For the restrictions that involve the single-state cohort, the $F$ test and the Wald tests clustered by county and by state reject too often. The two corrections for few clusters, CR2 and WCR, do not solve this problem. With CR2, the Wald test clustered by state still omits the noise of the single state, and it
rejects in $29.4$ to $96.6\%$ of samples. The wild bootstrap rejects in at most $2.5\%$ of samples, and it has
almost no power, as \citet[Sect.~5.3]{MacKinnonNielsenWebb2023} note for
the case of a single treated cluster.

The pooled version is conservative ($1.1$ to $4.4\%$), because the state sizes vary.
The size-weighted version rejects in $4.2$ to $6.1\%$ of samples, and in
$7.0$ and $9.0\%$ for the flat path of the $2004$ cohort. The size-weighted version is the
more powerful of the two versions.

The treated statistic of Hagemann's test has $1.24$ and $0.79$ times the
standard deviation of the second least variable control for the two
scalar restrictions. The test holds its level but rarely rejects. With $\eta=2$, a bound that covers
both restrictions, it rejects in at most $0.4\%$ of samples, whether under
the null or under the alternatives.

Once the tests are adjusted for size, the power of the two versions of the pooled-covariance test, $22$ to $45\%$, is close to that
of the $F$ test and of the test clustered by county, $24$ to $55\%$. Without the adjustment, the $F$ test and the test clustered by county reject false restrictions more often, but only
because they also reject true restrictions too often.

\begin{table}[htbp]
\centering
\caption{Simulation design calibrated to \texttt{mpdta}: rejection rates (\%) of nominal $5\%$ tests}
\label{tab:sim-d3}
\footnotesize
\setlength{\tabcolsep}{3.2pt}
\begin{tabular}{@{}lrrrrrrrrr@{}}
\toprule
& & \multicolumn{4}{c}{Clustered} & \multicolumn{2}{c}{Pooled covariance} & \multicolumn{2}{c}{Hagemann}\\
\cmidrule(lr){3-6}\cmidrule(lr){7-8}\cmidrule(l){9-10}
Restriction & $F$ & county & state & CR2 & WCR & pooled & size-weighted & $\eta=1$ & $\eta=2$\\
\midrule
\multicolumn{10}{@{}l}{\emph{Size, normal state shocks}}\\
$2004$ cohort flat ($q=3$) & 21.7 & 42.0 & 94.6$^\dagger$ & 94.2$^\dagger$ & 0.0 & 2.4 & 7.0 & & \\
equal at $e=0$ ($q=2$) & 9.7 & 10.1 & 46.0$^\dagger$ & 29.4$^\dagger$ & 1.1 & 1.1 & 4.6 & & \\
equal cohort averages ($q=2$) & 15.8 & 7.6 & 53.2$^\dagger$ & 35.9$^\dagger$ & 1.6 & 1.6 & 5.0 & & \\
equal at $e=1$ ($q=1$) & 13.3 & 16.4 & 40.3$^\dagger$ & 32.8$^\dagger$ & 1.7 & 3.2 & 6.1 & 4.7 & 0.0\\
$2006$ cohort flat ($q=1$) & 9.6 & 17.3 & 15.8 & 2.3 & 1.6 & 4.4 & 4.9 & 0.8 & 0.0\\
\addlinespace
\multicolumn{10}{@{}l}{\emph{Size, $t(5)$ state shocks}}\\
$2004$ cohort flat ($q=3$) & 22.4 & 40.4 & 96.9$^\dagger$ & 96.6$^\dagger$ & 0.1 & 3.9 & 9.0 & & \\
equal at $e=0$ ($q=2$) & 10.6 & 10.7 & 46.1$^\dagger$ & 31.2$^\dagger$ & 1.4 & 1.4 & 4.8 & & \\
equal cohort averages ($q=2$) & 17.3 & 9.2 & 52.5$^\dagger$ & 35.2$^\dagger$ & 2.2 & 1.7 & 4.2 & & \\
equal at $e=1$ ($q=1$) & 15.7 & 18.4 & 42.9$^\dagger$ & 35.1$^\dagger$ & 2.5 & 3.7 & 5.7 & 4.6 & 0.2\\
$2006$ cohort flat ($q=1$) & 10.0 & 18.9 & 18.5 & 2.9 & 1.5 & 4.1 & 5.2 & 0.9 & 0.1\\
\addlinespace
\multicolumn{10}{@{}l}{\emph{Power, normal state shocks}}\\
$2004$ cohort flat ($q=3$) & & & & & 0.4 & 28.6 & 50.2$^\ddagger$ & & \\
equal at $e=0$ ($q=2$) & & & & & 4.2 & 22.4 & 41.3 & & \\
equal cohort averages ($q=2$) & & & & & 4.9 & 22.0 & 42.1 & & \\
equal at $e=1$ ($q=1$) & & & & & 9.1 & 18.1 & 29.0$^\ddagger$ & 15.9 & 0.4\\
$2006$ cohort flat ($q=1$) & & & & 9.9 & 7.9 & 20.8 & 22.0 & 3.9 & 0.1\\
\addlinespace
\multicolumn{10}{@{}l}{\emph{Size-adjusted power, normal state shocks}}\\
$2004$ cohort flat ($q=3$) & 54.6 & 29.1 & 88.4$^\dagger$ & 87.5$^\dagger$ & 29.5 & 40.5 & 43.3 & & \\
equal at $e=0$ ($q=2$) & 33.1 & 44.6 & 41.8$^\dagger$ & 42.0$^\dagger$ & 11.4 & 40.3 & 45.2 & & \\
equal cohort averages ($q=2$) & 44.4 & 48.3 & 42.8$^\dagger$ & 43.8$^\dagger$ & 11.0 & 39.9 & 42.2 & & \\
equal at $e=1$ ($q=1$) & 26.9 & 27.8 & 24.3$^\dagger$ & 25.4$^\dagger$ & 21.8 & 24.7 & 24.3 & 17.5 & 17.5\\
$2006$ cohort flat ($q=1$) & 24.4 & 24.0 & 16.7 & 16.4 & 21.9 & 23.2 & 22.1 & 20.7 & 20.7\\
\bottomrule
\end{tabular}
\par\vspace{4pt}
\begin{minipage}{0.92\textwidth}
\footnotesize\raggedright
\textit{Notes:} The columns headed ``county'' and ``state'' report
cluster-robust Wald tests with CR1, clustered at those levels. CR2 is the
variance of \citet{BellMcCaffrey2002} in the form of
\citet{PustejovskyTipton2018}, used with their approximate Hotelling test.
WCR is the wild cluster restricted bootstrap
\citep{CameronGelbachMiller2008,MacKinnonNielsenWebb2023}, with Rademacher
weights and $199$ draws. Both CR2 and WCR are clustered by state. The
symbol $^\dagger$ marks a test that is degenerate by construction,
because the $2004$ cohort consists of a single state
(Section~\ref{sec:assignment-tests}). The columns headed ``pooled'' and
``size-weighted'' report the pooled-covariance test of
Section~\ref{sec:assignment-tests} and its size-weighted version. The
columns headed ``Hagemann'' report his two-sided test of a scalar
restriction (Appendix~\ref{app:proof-assignment}), with the bound $\eta$
on the relative standard deviation of the treated statistic. The
alternatives used for power are as follows. The $2004$ cohort's treatment effects rise by $0.05$ a
year (first row), or they are shifted by $0.10$ in every treatment period
(second to fourth rows), or the $2006$ cohort's treatment effects rise by $0.05$ a
year (fifth row). All other treatment effects are zero. The power of the
oversized tests is not reported. The symbol $^\ddagger$ marks the raw power
of a test whose size is $7.0$ or $6.1\%$ in the first panel. This raw power should be
compared with the size-adjusted power below. Size-adjusted power uses the
$5\%$ quantile of each test's $p$-values under the null with normal shocks
(for Hagemann's test, the quantile of the statistic that his weight is
compared with). This is a device for comparing the tests, and it is not
available in practice.
\par Source: \texttt{4\_assignment\_level\_tests.py}.
\end{minipage}
\end{table}

\paragraph{The pooled-covariance test under its own model.}
\label{app:testing-assignment} In the previous design, the errors do not exactly follow the model of any of the tests. We now check each version of the
pooled-covariance test under the error model for which that version was derived. Consider first the pooled version. The state mean-error vectors are
normal with a common covariance matrix, which is either the $\hat\Lambda$
estimated from \texttt{mpdta} or autoregressive of order one with
coefficient $0.8$. Over $20{,}000$ replications, for which the Monte Carlo
standard error is $0.15$ points, the size of the $5\%$ pooled-covariance
test lies between $3.7\%$ and $5.5\%$ for each of ten restrictions on its
cells. The ten restrictions are:
\begin{itemize}[leftmargin=*,itemsep=1pt]
\item homogeneity at $e=0$, at
$e=1$, and at both;
\item the $2004$ cohort's flat path, and its path flat
within two bins;
\item the $2006$ cohort's flat path;
\item equal cohort averages;
\item all
treatment effects equal;
\item the five leads of the SUNAB regression;
\item the three leads of the $2007$ cohort.
\end{itemize}
The
median of $\nu^*$ lies between $25$ and $52$. If $\nu_J=25$ is used in
place of $\nu^*$, the size falls to $2.1\%$ for the restriction that all
treatment effects are equal. The size falls below $2.5\%$ for the five leads, which span several
treated cohorts. The test therefore needs $\nu^*$ instead of $\nu_J$ for these restrictions.

For a
separable restriction, $\nu^*=\nu_J$, but the test is exact only when the
states of each treated cohort are equally large
(Proposition~\ref{prop:exact-pooled}(i)). The states of
\texttt{mpdta} are not. The simulated size is $4.9$ and $5.1\%$ for the
$2004$ cohort's flat path in the never-treated class, where only the
never-treated states differ in size. The simulated size is $3.7$ and $4.2\%$ for the leads
of the $2007$ cohort, whose nine states differ widely in size.

Consider next the size-weighted version under its own model. The unit
errors are independent, so that the states' mean-error vectors are
$N(0,\Lambda/n_j)$, where $\Lambda$ is either its estimate from
\texttt{mpdta} or autoregressive with coefficient $0.8$. The size-weighted
version then rejects in $4.7$ to $5.4\%$ of samples for the same
restrictions, and in $4.9$ to $5.1\%$ for the separable ones, which
Proposition~\ref{prop:exact-pooled}(ii) makes exact whatever the sizes. On
the same draws, the unweighted test rejects in $0.7$ to
$3.2\%$.\replication{4\_assignment\_level\_tests.py}

\paragraph{Common shocks and unit errors together.} The previous
paragraph covers noise from common shocks only ($\mu=1$) and from unit errors only ($\mu=0$). With both, the states'
mean-error vectors are $N(0,v_j(\mu)\Lambda)$, with the
$v_j(\mu)=\mu+(1-\mu)\bar n/n_j$ of Section~\ref{sec:assignment-tests},
$\bar n=14.5$ counties (the geometric mean), and $\Lambda$
autoregressive of order one with coefficient $0.8$.

Table~\ref{tab:sim-split} gives the size of the two versions and of the
scaled version, both at the true $\mu$ and at $\mu$ estimated by
restricted maximum likelihood in each sample
(Appendix~\ref{app:proof-assignment}), over $20{,}000$ replications. The
pooled version is conservative except near $\mu=1$. The size-weighted
version over-rejects once state shocks matter, up to $9.9\%$ for the
leads of the $2007$ cohort and for the flat path of the single-state
$2004$ cohort. The scaled version holds its level, both at the true $\mu$
($4.1$ to $5.4\%$) and with $\mu$ estimated ($4.5$ to $5.7\%$). The estimate of $\mu$ is nevertheless
imprecise with $29$ states. At $\mu=0.5$, its 10th
and 90th percentiles are $0.12$ and $0.86$. Suppose that the single state of the
$2004$ cohort has $\kappa$ times the covariance of the others, a departure
that no version of the test can detect. The size of every version then rises
with $\kappa$, as reported in
Section~\ref{sec:assignment-tests}.\replication{4\_assignment\_level\_tests.py}

\begin{table}[htbp]
\centering
\caption{Size with common shocks and unit errors: rejection rates (\%) of nominal $5\%$ tests}
\label{tab:sim-split}
\footnotesize
\begin{tabular}{@{}lrrrrrrr@{}}
\toprule
& \multicolumn{7}{c}{share $\mu$ of state shocks}\\
\cmidrule(l){2-8}
Restriction & 0 & 0.1 & 0.25 & 0.5 & 0.75 & 0.9 & 1\\
\midrule
\multicolumn{8}{@{}l}{\emph{Pooled version}}\\
$2004$ cohort flat ($q=3$) & 1.1 & 1.4 & 1.5 & 2.2 & 3.5 & 4.2 & 4.9\\
$2006$ cohort flat ($q=1$) & 2.9 & 3.0 & 3.4 & 3.9 & 4.3 & 4.5 & 5.1\\
equal at $e=0$ ($q=2$) & 1.6 & 1.8 & 2.0 & 2.8 & 3.7 & 4.2 & 4.8\\
equal at $e=1$ ($q=1$) & 1.7 & 1.8 & 2.4 & 3.1 & 3.7 & 4.4 & 5.0\\
equal cohort averages ($q=2$) & 1.9 & 1.9 & 2.4 & 3.0 & 3.9 & 4.2 & 4.7\\
$2007$ cohort leads ($q=3$) & 0.7 & 1.0 & 1.2 & 2.1 & 2.9 & 3.5 & 4.1\\
\addlinespace
\multicolumn{8}{@{}l}{\emph{Size-weighted version}}\\
$2004$ cohort flat ($q=3$) & 4.9 & 5.8 & 5.9 & 7.0 & 8.6 & 8.9 & 9.5\\
$2006$ cohort flat ($q=1$) & 4.9 & 4.6 & 4.6 & 4.7 & 4.3 & 4.1 & 4.3\\
equal at $e=0$ ($q=2$) & 5.2 & 5.2 & 5.2 & 5.9 & 5.9 & 6.1 & 6.4\\
equal at $e=1$ ($q=1$) & 5.2 & 4.8 & 5.4 & 5.6 & 5.5 & 5.6 & 5.9\\
equal cohort averages ($q=2$) & 5.0 & 4.9 & 5.7 & 5.9 & 5.8 & 6.0 & 5.9\\
$2007$ cohort leads ($q=3$) & 5.0 & 5.3 & 6.0 & 7.7 & 8.4 & 9.3 & 9.9\\
\addlinespace
\multicolumn{8}{@{}l}{\emph{Scaled version, $\mu$ known}}\\
$2004$ cohort flat ($q=3$) & 4.9 & 5.4 & 5.1 & 4.9 & 5.3 & 4.8 & 4.9\\
$2006$ cohort flat ($q=1$) & 4.9 & 4.7 & 4.9 & 5.2 & 5.0 & 4.8 & 5.1\\
equal at $e=0$ ($q=2$) & 5.2 & 5.0 & 4.9 & 5.4 & 4.8 & 4.8 & 4.8\\
equal at $e=1$ ($q=1$) & 5.2 & 4.7 & 5.1 & 5.1 & 4.8 & 4.9 & 5.0\\
equal cohort averages ($q=2$) & 5.0 & 4.8 & 5.4 & 5.3 & 5.1 & 4.7 & 4.7\\
$2007$ cohort leads ($q=3$) & 5.0 & 4.8 & 4.8 & 4.9 & 4.3 & 4.2 & 4.1\\
\addlinespace
\multicolumn{8}{@{}l}{\emph{Scaled version, $\mu$ estimated}}\\
$2004$ cohort flat ($q=3$) & 4.6 & 5.2 & 5.0 & 5.1 & 5.6 & 5.4 & 5.7\\
$2006$ cohort flat ($q=1$) & 5.0 & 4.8 & 4.9 & 5.2 & 4.9 & 4.9 & 5.3\\
equal at $e=0$ ($q=2$) & 5.1 & 4.9 & 4.9 & 5.4 & 5.0 & 5.1 & 5.2\\
equal at $e=1$ ($q=1$) & 5.1 & 4.6 & 5.1 & 5.1 & 4.9 & 5.1 & 5.4\\
equal cohort averages ($q=2$) & 4.9 & 4.8 & 5.4 & 5.3 & 5.2 & 5.0 & 5.2\\
$2007$ cohort leads ($q=3$) & 4.5 & 4.6 & 4.9 & 5.2 & 4.7 & 4.8 & 4.8\\
\bottomrule
\end{tabular}
\par\vspace{4pt}
\begin{minipage}{0.92\textwidth}
\footnotesize\raggedright
\textit{Notes:} $29$ states with the treated cohorts and county counts of
\texttt{mpdta}, $T=5$. State mean-error vectors $N(0,v_j(\mu)\Lambda)$,
with $\Lambda$ AR(1) with coefficient $0.8$. $20{,}000$ replications (Monte
Carlo standard error $0.15$ points at $5\%$). The pooled version uses
$\mu=1$ in the test, and the size-weighted version $\mu=0$. The scaled version uses
either the true $\mu$ or $\mu$ estimated by restricted maximum likelihood
on a grid of step $0.01$ in each sample. The leads are those of the
never-treated class, that is, of the SUNAB regression.
\par Source: \texttt{4\_assignment\_level\_tests.py}.
\end{minipage}
\end{table}

\paragraph{The minimum-wage panel itself.}
\label{app:mw-panel}
Fitted to the deviations of the $29$ states of \texttt{mpdta}, the size
model of
Assumption~\ref{ass:clusters} gives estimates of $\Lambda_A$ and
$\Lambda_B$ that are not positive semi-definite before the projection.
The smallest eigenvalue of $\hat\Lambda_A$ is $-0.011$, against a largest
eigenvalue of $0.0017$. With only $29$ states, the data therefore say little about how much of the noise comes from state
shocks and how much from county errors. In the placebo check of
Section~\ref{sec:assignment-tests}, the one state whose placebo flat path the pooled-covariance tests reject is Louisiana. Its saturated estimates fall by $0.04$ in $2004$, $0.11$ in $2005$, $0.33$ in
$2006$ and $0.19$ in $2007$.\replication{4\_assignment\_level\_tests.py}

\section{Community health centers and the mortality of older adults}
\label{sec:applications}

This appendix applies the aggregation results of
Section~\ref{sec:aggregation} to the study of community health centers and
the mortality of adults aged 50 and older by \citet{BaileyGoodmanBacon2015}.
As in the divorce-law study, its headline results are bins of years since
adoption estimated inside a regression. Its treated cohorts, however, are more heterogeneous, and the end of its event-study path is mostly composition. We
reproduce the published table and then estimate the saturated regression.

Two features of this study limit which results apply. First, the specification has
group-by-year effects and controls, so neither \eqref{eq:cluster-rep} nor the pooled-covariance test applies. We use the aggregation identities of
Section~\ref{sec:aggregation}, which hold for any cell estimates. We test
with WCR at the county level, and we report the authors' county-clustered
standard errors. Second, with population weights only two treated cohorts carry as much information as ten or more equally weighted counties, and two cohorts carry only as much as one or two. For these two small cohorts no clustered test is reliable (Section~\ref{sec:assignment-tests}), so the
tests are also reported without them.\replication{3\_applications.py}

The Office of Economic Opportunity funded community health centers in
counties from 1965 on. The authors' county file covers the years
1959--1988. The outcome is the age-adjusted mortality rate of adults aged 50 and
older, in deaths per 100{,}000, and each county is weighted by its 1960
population of that age. As in the authors' code, New York, Los Angeles and
Chicago are dropped. Their Table~2, Panel~B, reports the effect in bins of
years since a county's first center opened, estimated inside the
regression. The bins are the years $-6$ to $-2$, $0$ to $4$, $5$ to $9$ and
$10$ to $14$, and the outer years are placed in further bins.
Table~\ref{tab:app-health-repro} reproduces this panel. The point estimates
agree with the published ones to the first decimal in both columns, and so
do the standard errors of column~1.

\begin{table}[htbp]
\centering
\caption{Bailey and Goodman-Bacon (2015), Table~2, Panel~B: published and reproduced}
\label{tab:app-health-repro}
\small
\begin{tabular}{@{}lrrrr@{}}
\toprule
& \multicolumn{2}{c}{(1) County, urban-by-year} & \multicolumn{2}{c}{(2) Baseline}\\
\cmidrule(lr){2-3}\cmidrule(l){4-5}
Years since the center opened & published & reproduced & published & reproduced\\
\midrule
$-6$ to $-2$ & 10.6 [10.2] & 10.59 [10.20] & $-2.0$ [8.0] & $-1.97$ [7.93]\\
$0$ to $4$ & $-29.5$ [13.7] & $-29.54$ [13.70] & $-41.1$ [9.6] & $-41.10$ [9.47]\\
$5$ to $9$ & $-58.4$ [17.3] & $-58.39$ [17.32] & $-72.0$ [14.8] & $-71.96$ [14.66]\\
$10$ to $14$ & $-48.7$ [21.1] & $-48.72$ [21.06] & $-64.1$ [19.3] & $-64.08$ [19.10]\\
\bottomrule
\end{tabular}
\par\vspace{4pt}
\begin{minipage}{0.92\textwidth}
\footnotesize\raggedright
\textit{Notes:} The table reports weighted least-squares estimates of
$y_{it}=\sum_b\delta_b\,\mathbf 1[t-g_i\in b]+c_i+f_{u(i)t}+u_{it}$. Here
$y_{it}$ is the mortality rate of adults aged 50 and older in county $i$
and year $t$, and $g_i$ is the year in which the county's first center opened. The index
$b$ runs over the bins of years since opening, with the year before
opening omitted. The $c_i$ are county effects, and the $f_{u(i)t}$ are period
effects specific to the county's urban group. Column~2 adds state-by-year
effects and the authors' controls, which are 1960 characteristics
interacted with a linear trend, transfers, and hospital beds and hospitals
per capita. The weights are the county's 1960 population aged 50 and
older. Standard errors clustered by county are in brackets. Column~1 uses
91{,}770 county-years from 3{,}059 counties, and column~2 uses 91{,}320
county-years from 3{,}044 counties.
\par Source: \texttt{3\_applications.py}.
\end{minipage}
\end{table}

\paragraph{The treated cohorts behind the bins.} The 114 counties whose first
center opened between 1965 and 1974 form nine treated cohorts: 1965 (2 counties),
1967 (24), 1968 (10), 1969 (8), 1970 (14), 1971 (10), 1972 (28), 1973 (6)
and 1974 (12). For the saturated regression, we drop the 505 counties
whose centers opened later, which the published regression keeps as
comparisons throughout. The robustness check at the end keeps them until
their first center opens. We keep the authors' fixed effects,
controls, weights and clustering.

\begin{figure}[htbp]
\centering
\includegraphics{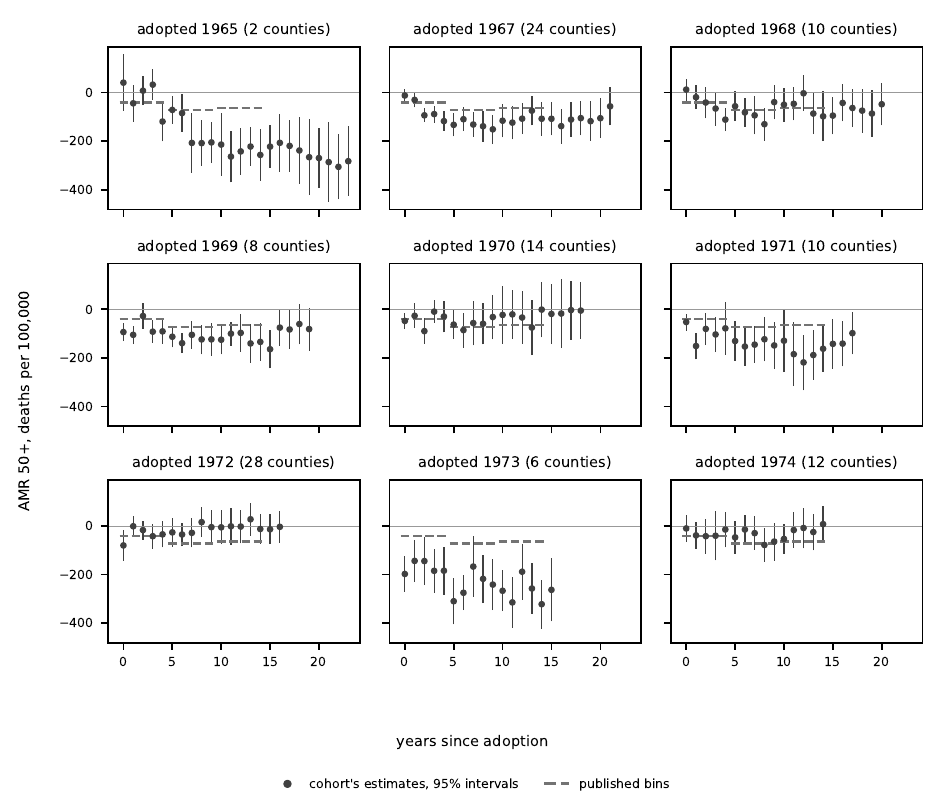}
\caption{Each treated cohort's treatment effect of a community health center on the
mortality of adults aged 50 and older, in deaths per 100{,}000, by years
since the county's first center opened, from the saturated regression
with the authors' baseline effects (county, urban-group-by-year and
state-by-year effects, controls, 1960 population weights). Bars: 95\%
intervals clustered by county. Dashed segments: the published bins of
Table~\ref{tab:app-health-repro}, column~2. The weight of the 1965 and
1973 cohorts lies in one or two counties, so their intervals understate
their uncertainty.\newline Source:
\texttt{3\_applications.py}.}
\label{fig:app-health}
\end{figure}

\begin{figure}[htbp]
\centering
\includegraphics{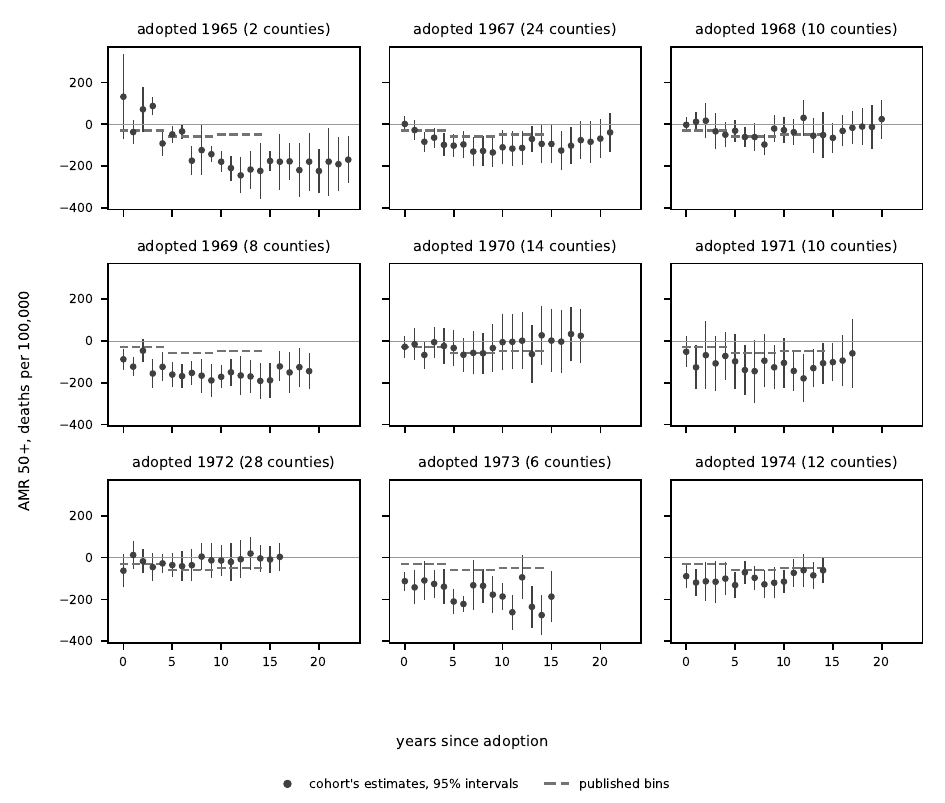}
\caption{The same as Figure~\ref{fig:app-health}, but with county and
urban-group-by-year effects only, the specification of
Table~\ref{tab:app-health-repro}, column~1. The dashed segments are the
published bins of that column.\newline Source:
\texttt{3\_applications.py}.}
\label{fig:app-health-urban}
\end{figure}

Because the regression is weighted by population, a treated cohort carries
less information than its count of counties suggests. We measure the number of equally weighted counties that a cohort is worth by the squared sum of its weights over the sum of its squared weights. By this measure, the 1972 cohort is worth $12.6$ counties and the 1967 cohort $11.5$. The 1970 cohort is worth $8.6$,
and the 1968, 1969, 1971 and 1974 cohorts are worth between $4.2$ and
$6.1$. The 1965 cohort, however, is worth only $1.8$ counties, and the 1973
cohort only $1.3$, because one of its six counties holds $86\%$ of its
weight. Figure~\ref{fig:app-health} shows each cohort's estimates with the
authors' baseline effects, and Figure~\ref{fig:app-health-urban} shows them
with county and urban-group-by-year effects only.

\begin{figure}[htbp]
\centering
\includegraphics{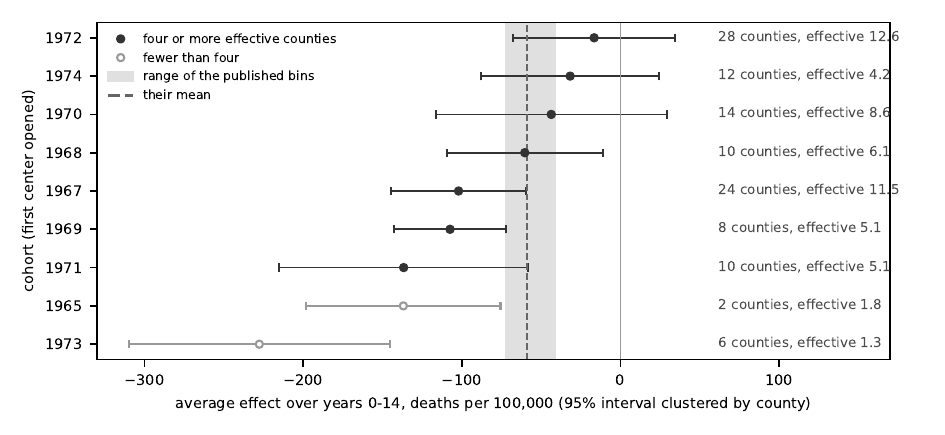}
\caption{Each treated cohort's average treatment effect on the mortality of adults aged 50
and older over the first fifteen years after its first center opened,
from the saturated regression with the authors' baseline effects, with
95\% intervals clustered by county. Shaded band: the range of the
published bins of Table~\ref{tab:app-health-repro}, column~2. Dashed
line: their mean. Open markers: treated cohorts worth fewer than four
effective counties, whose intervals understate their uncertainty.\newline Source: \texttt{3\_applications.py}.}
\label{fig:app-health-averages}
\end{figure}

Averaged over the first fifteen years after opening, the treatment effect
is $-16.6$ (s.e.\ $26.1$) for the
1972 cohort, $-31.7$ ($28.7$) for 1974, $-43.6$ ($37.2$) for 1970 and
$-60.3$ ($25.1$) for 1968, against $-102.1$ ($21.8$) for 1967, $-107.4$
($18.1$) for 1969, $-136.7$ ($39.9$) for 1971, $-136.8$ for 1965 and
$-227.6$ for 1973. The published bins, which lie between $-41$ and $-72$,
are close to the averages of the 1968 and 1970 cohorts and far from those
of the other treated cohorts (Figure~\ref{fig:app-health-averages}). The two
largest cohorts, 1967 and 1972, differ by $85.5$ (s.e.\ $30.6$; WCR $p=0.026$, $9{,}999$ draws).

A bin or a point of the event-study path describes every treated cohort under the
restriction of equal treatment effects across treated cohorts at a horizon (Table~\ref{tab:restrictions}).
The county-clustered Wald test rejects this restriction at $20$ of the $22$ horizons from $0$ to $21$
years, and the bootstrap rejects it at $1$, $6$, $13$, $14$ and $20$
years. Every one of these tests, however, involves the 1965 and 1973
cohorts, and with one or two effective clusters neither test can be
trusted (Section~\ref{sec:assignment-tests};
\citealp[Sect.~5.3]{MacKinnonNielsenWebb2023}). At the step where the 1973
cohort leaves the path, for instance, the two tests give $p=0.008$ and
$p=0.755$ for its composition term. Among the other seven treated
cohorts, each worth four or more counties, the county-clustered test
rejects at $15$ of $21$ horizons and the bootstrap at $1$, $6$ and $14$
years. Four of the seven are worth only $4.2$ to $6.1$ counties, so these
rejections, and the composition terms below, are indicative rather than
exact.

\begin{figure}[htbp]
\centering
\includegraphics{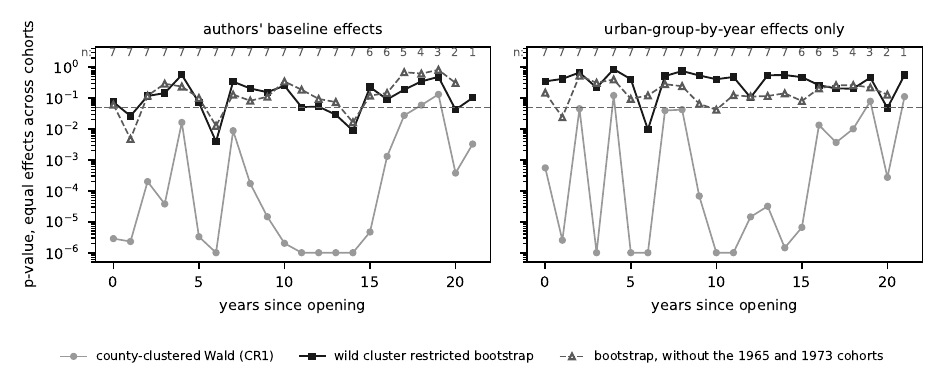}
\caption{$p$-values of the tests of homogeneity at each
number of years since opening: the Wald test clustered by county (CR1)
and WCR of the same statistic ($9{,}999$
draws, Rademacher weights by county). Logarithmic scale; $p$-values below
$10^{-6}$, or bootstrap $p$-values of zero, are plotted at those floors.
The dashed line marks $0.05$. Open triangles: the bootstrap without the
1965 and 1973 cohorts, for which neither test is reliable. The numbers
above each horizon count the treated cohorts compared there that are worth
four or more effective counties. Left: the authors' baseline effects.
Right: county and urban-group-by-year effects only. The uncorrected test rejects homogeneity almost everywhere, the bootstrap at a few horizons.\newline Source: \texttt{3\_applications.py}.}
\label{fig:app-health-pvalues}
\end{figure}

With the urban-group-by-year effects alone, the
bootstrap rejects at $6$ and $20$ years with all treated cohorts, and at $1$ and
$10$ years without the two small ones. The two largest cohorts differ
by $72.0$ ($43.4$; $p=0.135$). The treated cohorts' estimates are thus widely heterogeneous. But the data establish the heterogeneity only between the large
cohorts and at a few horizons (Figure~\ref{fig:app-health-pvalues}).

\paragraph{What the event-study path averages.} Every treated cohort is observed
for at least fifteen years after its first center opened, so the
event-study path averages all nine treated cohorts up to $e=14$, and fewer cohorts
after that. Table~\ref{tab:app-health-path} gives the path and the
composition term of each later step (Proposition~\ref{prop:es-decomp}).
Each term compares the leaving cohort with those that remain,
among them the 1965 cohort. The table therefore also gives the terms of the path
that averages only the seven treated cohorts worth four or more
counties.

Two steps have composition terms that are significant at the $5\%$ level on both paths. The step from $e=14$ to $15$, a fall of $9.1$, is
almost entirely the departure of the 1974 cohort. Its composition term is
$-8.6$ (s.e.\ $2.4$, bootstrap $p=0.007$), and on the seven-cohort path it
is $-8.1$ ($p=0.012$). The departure of the 1972 cohort contributes
$-14.2$ ($5.3$; $p=0.027$) to the step from $16$ to $17$, and $-14.0$
($p=0.035$) on the seven-cohort path. In that step the composition term is offset by the changes of the remaining treated cohorts. With the urban-group-by-year effects
alone, the 1972 cohort's departure contributes $-13.7$ ($6.0$; $p=0.043$),
and $-13.6$ ($6.4$; $p=0.055$) on the seven-cohort path. The composition terms of the other steps
are not significant.

\begin{figure}[htbp]
\centering
\includegraphics{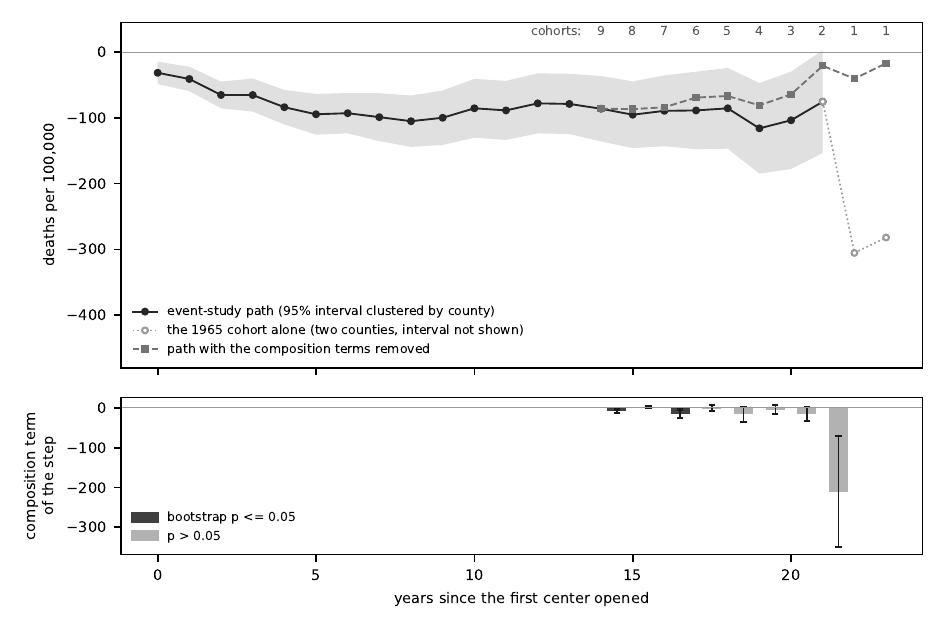}
\caption{Top: the event-study path of the health-center effect, with
95\% intervals clustered by county, under the authors' baseline effects,
and the path from $e=14$ on with the composition terms removed, that is,
with only the dynamics terms of each step
(Proposition~\ref{prop:es-decomp}). The numbers count the treated cohorts
averaged at each $e$. Bottom: the composition term of the step from $e$ to
$e+1$, with 95\% intervals. Dark bars mark WCR $p\le0.05$. The fall at the right end of the reported path is the
departure of the 1967 cohort, after which the path consists of the two
counties of 1965 (open markers, interval not shown). The tests of the steps
at which the 1973 and 1967 cohorts leave are not reliable.\newline Source:
\texttt{3\_applications.py}.}
\label{fig:app-health-path}
\end{figure}

We show two further steps but do not interpret them, because they depend on the two small cohorts, for which no clustered test is reliable. The first is the departure of the 1973 cohort. The second is the
fall from $-75$ at $e=21$ to $-305$ at $e=22$, the departure of the 1967
cohort (composition term $-210$, s.e.\ $72$). After it the path
describes the two counties of 1965 alone. A reader who takes the end of the path as the effect of the centers on all counties would therefore mistake changes in
composition for changes in the effect.
Figure~\ref{fig:app-health-path} removes the composition terms from the
path after $e=14$. What remains stays between $-87$ and $-17$, whereas the
reported path falls to $-305$.

\paragraph{Robustness: the later-center counties as not yet treated.} The
505 counties whose first center opened after 1974 can serve as comparisons
until their center opens. We keep them in the regression for those years,
which adds $9{,}877$ county-years, and we drop their observations from the
opening year on. With the authors' baseline effects, this changes the
conclusions little. The two largest cohorts differ by $83.0$ (s.e.\ $31.3$;
bootstrap $p=0.037$). Without the 1965 and 1973 cohorts, the bootstrap
rejects homogeneity at $1$ and $14$ years. On the
seven-cohort path, the departures of the 1974 and 1972 cohorts contribute
$-7.7$ ($2.6$; $p=0.014$) and $-13.5$ ($5.6$; $p=0.042$), and the other
composition terms are not significant.

\begin{table}[htbp]
\centering
\caption{Bailey and Goodman-Bacon (2015): the event-study path and its composition terms}
\label{tab:app-health-path}
\small
\begin{tabular}{@{}rrrrrrrl@{}}
\toprule
& & & \multicolumn{4}{c}{composition term of the step to $e+1$} & \\
\cmidrule(lr){4-7}
& & & \multicolumn{2}{c}{all treated cohorts} & \multicolumn{2}{c}{seven treated cohorts} & \\
\cmidrule(lr){4-5}\cmidrule(lr){6-7}
$e$ & $\hat\theta_e$ & cohorts & estimate & boot.\ $p$ & estimate & boot.\ $p$ & leaving\\
\midrule
0 & $-31.5$ (8.7) & 9 & & & & & \\
5 & $-94.6$ (15.8) & 9 & & & & & \\
10 & $-85.5$ (22.8) & 9 & & & & & \\
14 & $-86.1$ (25.4) & 9 & $-8.6$ (2.4) & 0.007 & $-8.1$ (2.6) & 0.012 & 1974\\
15 & $-95.2$ (25.9) & 8 & $3.1$ (1.2) & $0.755^\dagger$ & & & 1973\\
16 & $-89.3$ (27.5) & 7 & $-14.2$ (5.3) & 0.027 & $-14.0$ (5.6) & 0.035 & 1972\\
17 & $-88.7$ (30.1) & 6 & $0.9$ (3.8) & 0.873 & $1.5$ (4.0) & 0.795 & 1971\\
18 & $-85.5$ (31.3) & 5 & $-16.2$ (9.3) & 0.141 & $-15.6$ (9.9) & 0.181 & 1970\\
19 & $-115.9$ (35.2) & 4 & $-4.5$ (5.6) & 0.518 & $-3.5$ (6.0) & 0.628 & 1969\\
20 & $-103.7$ (37.7) & 3 & $-15.2$ (9.3) & 0.188 & $-13.1$ (10.4) & 0.309 & 1968\\
21 & $-75.4$ (39.8) & 2 & $-210.4$ (71.5) & $0.102^\dagger$ & & & 1967\\
22 & $-305.4$ (68.1)$^\dagger$ & 1 & & & & & \\
\bottomrule
\end{tabular}
\par\vspace{4pt}
\begin{minipage}{0.92\textwidth}
\footnotesize\raggedright
\textit{Notes:} The path is $\hat\theta_e=\sum_g(n_g/N_e)\hat\tau(g,g+e)$,
with the authors' baseline effects and $n_g$ the 1960 population aged 50
and older of cohort $g$. The composition term of the step from $e$ to
$e+1$ is
$(n_{g'}/N_e)\big[\hat\theta_e^{\mathrm{stay}}-\hat\tau(g',1988)\big]$,
where $g'=1988-e$ is the cohort observed at $e$ but not at $e+1$, and
$\hat\theta_e^{\mathrm{stay}}$ is the average at $e$ of the treated cohorts that
remain. Standard errors clustered by county in parentheses. Bootstrap
$p$-values from WCR ($9{,}999$ draws,
Rademacher weights by county). ``Seven treated cohorts'': the path without
the 1965 and 1973 cohorts. The symbol $^\dagger$ marks a term that depends on those two cohorts and is not reliable. Deaths per 100{,}000 adults aged 50 and older.
\par Source: \texttt{3\_applications.py}.
\end{minipage}
\end{table}

\clearpage
\setcounter{section}{0}
\setcounter{figure}{0}
\setcounter{table}{0}
\setcounter{equation}{0}
\renewcommand{\thesection}{S\arabic{section}}
\renewcommand{\theHsection}{S\arabic{section}}
\renewcommand{\thefigure}{S\arabic{figure}}
\renewcommand{\theHfigure}{S\arabic{figure}}
\renewcommand{\thetable}{S\arabic{table}}
\renewcommand{\theHtable}{S\arabic{table}}
\renewcommand{\theequation}{S\arabic{equation}}
\renewcommand{\theHequation}{S\arabic{equation}}
\begin{center}
{\Large\bfseries Supplementary Appendix}\\[4pt]
{\large What Staggered Difference-in-Differences Summaries Estimate}
\end{center}
\phantomsection\addcontentsline{toc}{section}{Supplementary Appendix}

\noindent This Supplementary Appendix collects examples, simulations and results
that the paper and its appendices do not use. Sections, results,
equations, figures and tables numbered with the prefix S are in this
Supplementary Appendix; all others are in the paper.

\section{Supplementary results on aggregation}
\label{oa:aggregation}

This section collects further properties of an aggregate, the
decomposition of the balanced event study and of the calendar-period
aggregates, and a second hand-built example, the ramp panel.

\subsection{Further properties of an aggregate}
\label{sec:agg-properties}

The following facts concern the estimand $\theta_\omega$. By
Proposition~\ref{prop:agg-estimate}(iii), its estimate satisfies each of
them in every sample, with the cell estimates in place of the treatment effects.
Part~(i) of Remark~\ref{rem:agg-properties} repeats
Remark~\ref{rem:agg-shows}(i), so that the list is complete.

\paragraph{Uniform weights.} We say that an aggregate has \emph{uniform}
weights if it puts the same weight $1/|\mathcal S|$ on each of the
$|\mathcal S|$ cells of its support. In other words, $\omega$, restricted to
its support, is a vector of ones scaled by $1/|\mathcal S|$. The cohort
average $\bar\tau_g$, for example, is the uniform aggregate of cohort
$g$'s cells. The event-study weights \eqref{eq:w-es} are uniform over
units, because $\theta_e$ is the simple average of $\tau(G_i,G_i+e)$ over the
$N_e$ units $i$ with $G_i\in \mathcal G_e$. They are uniform over cells
only when every treated cohort has the
same size, as in the hand-built panels of this paper. Then
$\omega_e(g,g+e)=1/|\mathcal G_e|$, where $|\mathcal G_e|$ is the
number of treated cohorts observed at $e$. The uniform case is
the benchmark in the results below.

\begin{remark}[Range, dispersion and distance]
\label{rem:agg-properties}
Let $\theta_\omega$ be an aggregate whose support $\mathcal S$ has
$|\mathcal S|$ cells, and let $\bar\tau_{\mathcal S}$ and
$\mathrm{sd}_{\mathcal S}$ be the simple mean and standard deviation
(with divisor $|\mathcal S|$) of $\tau$ on $\mathcal S$.
\begin{enumerate}[label=(\roman*),leftmargin=*,itemsep=2pt]
\item $\min_{\mathcal S}\tau\le\theta_\omega\le\max_{\mathcal S}\tau$,
  with equality only if $\tau$ is constant on $\mathcal S$.
\item $\sum_{(g,s)\in\mathcal S}\omega(g,s)\big(\tau(g,s)-\theta_\omega\big)^2
    =\sum_{(g,s)\in\mathcal S}\omega(g,s)\,\tau(g,s)^2-\theta_\omega^2$. The
  $\omega$-weighted mean squared distance between the aggregate and the
  treatment effects it averages is thus their $\omega$-weighted variance, which is zero
  if and only if $\tau$ is constant on $\mathcal S$.
\item $\frac1{|\mathcal S|}\sum_{(g,s)\in\mathcal S}\big(\tau(g,s)-\theta_\omega\big)^2
    =\mathrm{sd}_{\mathcal S}^2+\big(\theta_\omega-\bar\tau_{\mathcal S}\big)^2$.
  The root-mean-square distance between an aggregate and the treatment effects it
  averages is thus at least their standard deviation, with equality if and
  only if $\theta_\omega=\bar\tau_{\mathcal S}$, in particular when the
  weights are uniform.
\item If $\mathcal S$ has at least two cells, then for every $x>0$ there
  are treatment effects with $\theta_\omega=0$ and $|\tau(g,s)|\ge x$ for every
  $(g,s)\in\mathcal S$.
\end{enumerate}
Part~(i) holds because the weights are positive on $\mathcal S$ and sum to
one. Parts~(ii) and~(iii) follow by expanding a square. For part~(iv), one
cell can be given a large positive effect and the others a large negative
effect, in proportion to the weights, so that the weighted sum is zero.
\end{remark}

An aggregate's distance from the treatment effects it averages is thus
governed by their dispersion, not by its standard error, which measures only the precision of its estimate. For example, the aggregate of the step panel of
Section~\ref{sec:agg-examples} is zero, although every effect it averages
is $+1$ or $-1$.

\subsection{Balanced and calendar-period aggregates}

The decomposition of Proposition~\ref{prop:es-decomp} has counterparts
for the two other families of aggregates in common use.

\begin{remark}[Balanced event study and calendar-period aggregates]
\label{rem:balanced-calendar}
The balanced event study holds the set of treated cohorts fixed at
$\mathcal G_{e_0}$, so for $e<e_0$ its increment is the dynamics term
alone,
\[
\sum_{g\in \mathcal G_{e_0}}\frac{n_g}{N_{e_0}}\big[\tau(g,g+e+1)-\tau(g,g+e)\big].
\]
It is still an aggregate, and Remark~\ref{rem:agg-properties} applies to
it. In a calendar-period aggregate, cohorts enter the average rather than
drop out of it. By the argument of Proposition~\ref{prop:es-decomp}, its
change from period $t$ to period $t+1$ is the sum of two terms. The first is the average, with the period-$t$
weights, of the changes $\tau(g,t+1)-\tau(g,t)$ of the treated cohorts
that adopted by $t$. The second is a composition term. The composition term is the share in $t+1$ of the
cohort adopting then (if any), times the gap between its treatment effect
$\tau(t+1,t+1)$ and the average effect in $t+1$, with the period-$t$
weights, of the earlier cohorts.
\end{remark}

The balanced event study thus removes the composition terms by
discarding the treated cohorts not observed up to $e_0$, and it remains an
average over those it keeps.

\subsection{The ramp panel}
\label{oa:ramp}

The step panel of Section~\ref{sec:agg-examples} has treatment effects that jump.
The ramp panel has treatment effects that change smoothly, and it shows that the
composition term can reverse the direction of the event-study path even
when every treated cohort's treatment effect moves smoothly in one direction.

\begin{example}[The ramp panel]
\label{ex:ramp}
Take the design of the step panel of Section~\ref{sec:agg-examples}, and
let each treated cohort's treatment effect drop to $-1.5$ on adoption and then recover.
The treatment effect closes $30\%$ of the remaining gap to a long-run effect $a_g$ in each
period: $\tau(g,g+e)=a_g-(a_g+1.5)\,(0.7)^e$. The long-run effect $a_g$
solves $\sum_{e=0}^{T-g}\big[a_g-(a_g+1.5)(0.7)^e\big]=0$, so that the
cohort's average over its treatment periods is zero. This gives
$a_k=0.6338\ldots$ and $a_\ell=1.4423\ldots$ ($0.63$ and $1.44$ to two
decimals). Cohort $k$'s effect runs $-1.50,-0.86,-0.41,\dots,0.57$ over
its eleven treatment periods, and cohort $\ell$'s runs
$-1.50,-0.62,0.00,0.43,0.74,0.95$ over its six, so both cohort averages,
$\bar\tau_k$ and $\bar\tau_\ell$, are zero.
\end{example}

The ramp panel shows that the two terms of the decomposition can have opposite signs. Both overall effects are zero (Remark~\ref{rem:agg-shows}(ii)),
and neither cohort's path has a kink. At the step from $e=5$ to $e=6$, the
dynamics term, which is cohort $k$'s recovery, is $+0.11$. The composition
term, which comes from cohort $\ell$ dropping out of the average, is
$\tfrac12(0.28-0.95)=-0.34$ (Proposition~\ref{prop:es-decomp}). The path
falls, although each treated cohort's treatment effect is rising.

\begin{figure}[ht]
\centering
\includegraphics{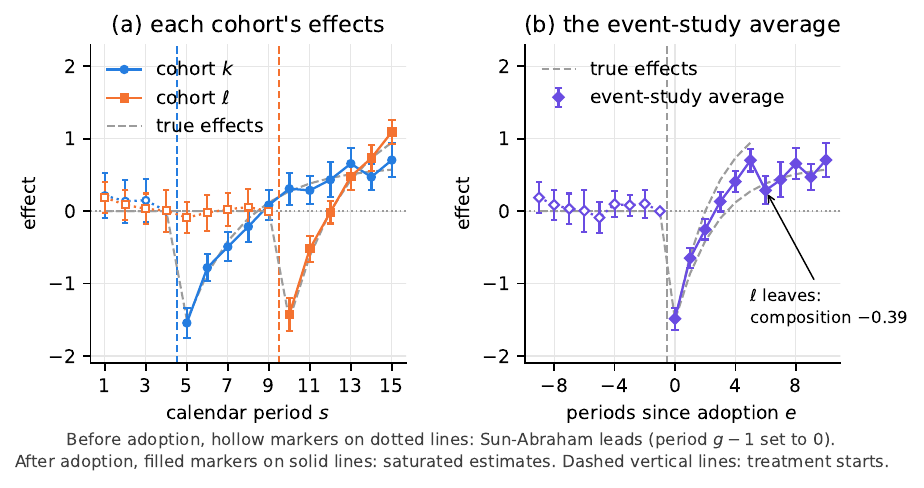}
\caption{One draw of the noisy ramp panel. The outcome is
$y_{it}=\tau(G_i,t)\,\mathbf{1}[t\ge G_i]+c_i+u_{it}$, with
$\tau(g,g+e)=a_g-(a_g+1.5)(0.7)^e$, $a_k=0.63$ and $a_\ell=1.44$,
$c_i\sim N(0,3^2)$ and $u_{it}\sim N(0,0.25^2)$, and there are $15$ units in
each of the treated cohorts $k$ and $\ell$ and in the never-treated group.
Panel~(a): each treated cohort's estimates by calendar period, with
$95\%$ intervals clustered by unit. Filled markers on solid lines are the
saturated estimates $\hat\tau(g,s)$ of \eqref{eq:etwfe}, hollow markers
on dotted lines the SUNAB leads (period $g-1$
set to zero), and dashed lines the true treatment effects. Panel~(b): the
event-study average
$\hat\theta_e=\sum_{g\in\mathcal G_e}(n_g/N_e)\,\hat\tau(g,g+e)$
(hollow and dotted where it averages the leads) against the true
treatment effects of $k$ and $\ell$, neither of which has a kink. Dashed
vertical lines: adoption periods. The average drops at $e=6$, where
cohort $\ell$ leaves it, although both treated cohorts' treatment effects
are rising. The drop is the estimated composition term plus a small
estimated dynamics term (Proposition~\ref{prop:es-decomp}).\newline Source: \texttt{8\_noisy\_ramp\_figure.py}.}
\label{fig:ramp}
\end{figure}

The estimated path falls at the same step. Over $500$ draws of the noisy
panel,\replication{7\_noisy\_aggregation.py} the estimated path is
centred on the population value of the aggregate, with a largest deviation
of $0.005$ over $e=0,\dots,10$. The mean of the estimated path falls from $0.62$ at $e=5$ to
$0.39$ at $e=6$. Figure~\ref{fig:ramp} shows one draw. By
Propositions~\ref{prop:es-decomp} and~\ref{prop:agg-estimate}(iii), the
drop of $0.42$ in that draw from $e=5$ to $e=6$ is exactly the estimated
dynamics term, $-0.02$, plus the estimated composition term,
$-0.39$.\replication{8\_noisy\_ramp\_figure.py}

\section{Supplementary results on coarsening}
\label{oa:coarsening}

This section applies the coarsening results to the ramp panel and computes
the weights of the event-study regression on that panel. It also shows the effect
of a larger never-treated group. Finally, it states for each summary when that summary describes the treated cohorts.

\subsection{Binning the ramp panel}
\label{sec:coarsen-example}

\begin{example}[Binning the ramp panel]
\label{ex:ramp-bins}
In the ramp panel of Example~\ref{ex:ramp}, each cohort's treatment effects average
zero, so the bias of a bin coefficient shows clearly against a bin average
of zero. A table with a short-run effect over the first six treatment
periods and a long-run effect after that bins cohort $k$'s path into $e=0,\dots,5$
($t=5,\dots,10$) and $e=6,\dots,10$ ($t=11,\dots,15$), and cohort $\ell$'s
path, observed only up to $e=5$, into one bin ($t=10,\dots,15$):
\begin{equation}
y_{it}=\delta_{k,1}\sum_{s=5}^{10}\mathbf{1}_{it}(k,s)+\delta_{k,2}\sum_{s=11}^{15}\mathbf{1}_{it}(k,s)
+\delta_\ell\sum_{s=10}^{15}\mathbf{1}_{it}(\ell,s)+c_i+f_t+u_{it} .
\label{eq:binned-ramp}
\end{equation}
Over $500$ independently drawn panels,\replication{9\_ramp\_panel\_montecarlo.py}
the average estimates are $\tilde\delta_{k,1}=-0.305$,
$\tilde\delta_{k,2}=+0.233$ and $\tilde\delta_\ell=-0.225$, against bin
averages of $-0.41$, $0.50$ and $0$, with standard deviations of
$0.05$--$0.06$ across panels. The saturated estimates, on the same panels,
are centred on the true treatment effects (largest average bias $0.008$).
The binned estimates are centred on the exact conditional means of
Proposition~\ref{prop:coarsen-any}(ii), $-0.31$, $0.23$ and $-0.23$.\replication{10\_partial\_saturation.py} Cohort $\ell$'s path,
which rises from $-1.5$ to $0.95$, is reported as an effect of
about $-0.23$. If cohort $\ell$ alone is coarsened, its coefficient is centred on
$\bar\tau_\ell=0$, as Corollary~\ref{cor:last-treated} requires. Cohort
$k$'s estimates in the periods $t=10,\dots,15$ are then centred on its
treatment effects plus $0.75$, $0.31$, $0.00$, $-0.22$, $-0.37$ and $-0.47$. These
are half of cohort $\ell$'s deviations, with the opposite sign, because
cohort $\ell$ and the never-treated group have equal sizes.
\end{example}

\subsection{The event-study regression on the ramp panel}

On the ramp panel of Example~\ref{ex:ramp}, the conditional mean of
$\tilde\theta_0$ is $-1.40$, whereas the post-hoc target is
$\theta_0=-1.5$. The weights of $\tilde\theta_0$ on the cells of $e=0$ are
$0.528$ on $\tau(k,5)$ and $0.472$ on $\tau(\ell,10)$, rather than the
equal cohort shares, and its weights on the cells of $e'=5$ are
$\mp0.137$. For $e=6,\dots,10$, only cohort $k$ is observed, and the
post-hoc target equals $\tau(k,5+e)$, which is $0.38$, $0.46$, $0.51$,
$0.55$ and $0.57$. The conditional means of the restricted coefficients
are instead $0.48$, $0.50$, $0.52$, $0.54$ and $0.56$. These coefficients absorb the
differences between cohort $\ell$'s and cohort $k$'s effects at
$e'=0,\dots,5$.\replication{10\_partial\_saturation.py}

\subsection{More never-treated units on the ramp panel}

This subsection illustrates Theorem~\ref{thm:never-treated} on the ramp panel.

\begin{example}[More never-treated units on the ramp panel]
\label{ex:ramp-nevertreated}
Take the panel and the ramps of Example~\ref{ex:ramp}, with $15$ units in
each of the treated cohorts $k$ and $\ell$ and with $15$, $150$ or $1500$
never-treated units, and draw $500$ panels for each
design.\replication{6\_never\_treated\_share.py} The table reports, for
three estimates of cohort $k$'s treatment effect in period $15$, which is $0.57$,
their conditional means and their averages across panels.
\begin{center}
\small
\begin{tabular}{@{}lcccccc@{}}
\toprule
never-treated units & \multicolumn{2}{c}{$15$} & \multicolumn{2}{c}{$150$} & \multicolumn{2}{c}{$1500$}\\
\cmidrule(lr){2-3}\cmidrule(lr){4-5}\cmidrule(l){6-7}
 & (exact) & average & (exact) & average & (exact) & average\\
\midrule
saturated, $\hat\tau(k,15)$ & $0.57$ & $0.57$ $(0.10)$ & $0.57$ & $0.58$ $(0.08)$ & $0.57$ & $0.57$ $(0.07)$\\
$\ell$ coarsened, $\tilde\tau(k,15)$ & $0.10$ & $0.10$ $(0.09)$ & $0.49$ & $0.49$ $(0.08)$ & $0.56$ & $0.57$ $(0.07)$\\
event-study regression, $\tilde\theta_{10}$ & $0.56$ & $0.56$ $(0.10)$ & $0.70$ & $0.70$ $(0.07)$ & $0.72$ & $0.72$ $(0.07)$\\
\bottomrule
\end{tabular}
\par\vspace{3pt}
\begin{minipage}{0.85\textwidth}\footnotesize\raggedright
The columns headed ``(exact)'' give the conditional means of
Theorem~\ref{thm:never-treated}, computed from the design and the treatment effects
and rounded. The other columns give averages over the $500$ simulated
panels, with standard deviations in parentheses.
\end{minipage}
\end{center}
The averages match the conditional means to within simulation error. The
saturated estimate is centred on the treatment effect throughout, and with
$1500$ never-treated units ($98\%$ of the sample) the coarsening bias has
almost vanished. The event-study coefficient at $e=10$, where only cohort
$k$ is observed, instead lies $0.15$, about two standard deviations, above
cohort $k$'s treatment effect. The larger never-treated group has reduced the standard deviation of this coefficient and increased its bias. In the
limit, every coefficient that is observed only for cohort $k$ is $0.15$
above $k$'s effect, because $k$'s unit effect is estimated $0.15$ too low
($\gamma_k\approx-0.15$ in \eqref{eq:es-limit}). The reason is that $k$'s
effects lie below $\ell$'s at every relative period after the first that
both treated cohorts reach. The common coefficients at those relative periods
leave cohort $k$ with negative deviations, and its unit effect
absorbs them. The coefficients that cohort $k$ alone determines then rise
to compensate.
\end{example}

\subsection{When each summary describes the treated cohorts}
\label{sec:when-correct-full}

This subsection states, for each summary of Section~\ref{sec:restriction-tests}, when that summary describes the treated cohorts.

\paragraph{No anticipation.} Every estimator of
Section~\ref{sec:estimators} sets the pre-treatment effects to zero, a
restriction that is true under no anticipation. Under anticipation this restriction biases the cell estimates by $-AR\boldsymbol\tau$. The test of the leads tests the restriction (Section~\ref{sec:other-tests}).

\paragraph{RTWFE.} The single-dummy regression
\eqref{eq:restrictive} sets all cell effects equal, and its coefficient
equals the common effect if and only if the treatment effects are homogeneous across treated cohorts and treatment periods. When the treatment effects are constant over the treatment periods of each
treated cohort, the coefficient is a weighted average of the cohort effects with
nonnegative weights \citep{GoodmanBacon2021}. With a single treated cohort
and a never-treated group in a balanced panel, it equals that treated cohort's
average treatment effect $\bar\tau_g$.

\paragraph{Coarsening one treated cohort.} By Theorem~\ref{thm:one-cohort}, if
cohort $C$'s path is flat, every target is correct. Whatever the path,
every period effect and every saturated cell effect before period $C$, and
the unit effects of $C$ and of every earlier treated cohort, are correct. These
targets are insulated from the restriction. If $C$ is the last treated
cohort, then in addition the bin coefficient equals $\bar\tau_C$, and
every unit effect is correct. The treatment effect of a saturated treated cohort in a period
$t\ge C$ is then correct if and only if $\tau(C,t)=\bar\tau_C$
(Corollary~\ref{cor:last-treated}).

\paragraph{Post-hoc aggregation.} An aggregate supported on the cells of
relative period $e$ equals the effect of every contributing cohort if and
only if those treatment effects are equal (Remark~\ref{rem:agg-properties}(ii)).
This holds trivially when a single treated cohort contributes. The overall effect
$\theta^O$ equals each treated cohort's average treatment effect if and only if the cohort
averages are equal (Remark~\ref{rem:agg-shows}(ii)). Differences of the
event-study path across relative periods measure the treated cohorts' dynamics if
and only if every composition term of Proposition~\ref{prop:es-decomp} is
zero, as under homogeneity (Corollary~\ref{cor:common-paths}). Under
homogeneity the post-hoc average and the event-study coefficient have the
same estimand, and the coefficient is the more precise. Otherwise they
weight the cells differently, and the coefficient also weights other
relative periods (Corollary~\ref{cor:restricted-weights}).

\section{Supplementary results on testing}
\label{oa:testing}

\subsection{Testing whether a restriction improves accuracy}
\label{sec:mse-test}

The test of Proposition~\ref{prop:restriction-test} tests $\lambda=0$,
that is, that the restriction holds exactly. A researcher who imposes a
restriction may care more about whether the restriction makes the estimates more
accurate. The restriction improves accuracy when $\lambda$ is at most one, and this condition can be tested as
well.

\begin{corollary}[Testing whether a restriction improves accuracy]
\label{cor:mse-test}
Under the conditions of Proposition~\ref{prop:restriction-test}(ii), the
restricted estimator $\tilde{\boldsymbol\tau}$ has the smaller
mean-squared-error matrix if and only if $\lambda\le1$. The test that rejects
$\lambda\le1$ when $F$ exceeds the $(1-\alpha)$ quantile of the noncentral
$F$ distribution with $q$ and $\nu$ degrees of freedom and noncentrality
$1$ has size $\alpha$ \citep{ToroVizcarrondoWallace1968}.
\end{corollary}
\noindent (\citet{ToroVizcarrondoWallace1968} and \citet{Wallace1972}
define $\lambda$ with a factor $\tfrac12$, so their criterion reads
$\lambda\le\tfrac12$.)

The test of Corollary~\ref{cor:mse-test} keeps the restriction unless the data show that imposing the restriction
raises the mean squared error. Its critical values are therefore larger than
those of the usual test of $\lambda=0$. With $q=2$ and $\nu=100$, for
example, the $5\%$ critical value of $F$ is $3.09$ for $\lambda=0$ and
$4.46$ for $\lambda\le1$. Conversely, at the break-even point $\lambda=1$,
the $5\%$ test of exact homogeneity with these degrees of freedom rejects
with probability $0.13$. The usual test therefore seldom detects a violation of about the size at which the restriction stops lowering the mean squared error.\replication{11\_homogeneity\_test\_size.py} The matrix
criterion asks that the restriction lower the mean squared error of every
linear combination. For a single coefficient the weaker condition of
\citet{Wallace1972} (Appendix~\ref{app:rls}) can hold even when
$\lambda>1$. The corollary is (R3), with the size following from the
monotonicity of the noncentral $F$ in $\lambda$.

\subsection{Per-period tests and multiplicity}

The restriction $R_H\boldsymbol\tau=0$ stacks one block of rows for each
relative period, and each block can be tested on its own, with
$q=|\mathcal G_e|-1$. Section~\ref{oa:sim-d1} compares the joint test with
the test at one relative period. Testing every relative period is a
family of tests. For jointly normal statistics the family-wise error rate
of $m$ tests of size $\alpha$ is at most $1-(1-\alpha)^m$, whatever their
correlation \citep{Sidak1967}. By the Gaussian correlation inequality, the bound also holds for Wald tests of several
restrictions
\citep{Royen2014,LatalaMatlak2017}. A higher rate therefore comes from oversized
individual tests (Section~\ref{oa:multiple}). A single horizon chosen in
advance involves no multiplicity.

\subsection{Heterogeneous clusters}

Two departures from the pooled model can be accommodated. First, treated cohorts may be heterogeneous in noise. If each has several clusters, each cohort's own
covariance matrix replaces $\hat\Lambda$, with $\nu^*$ computed from these
matrices \citep{NelvanderMerwe1986,PustejovskyTipton2018}. For a cohort of one cluster, the matrix of the never-treated group is used, which requires the assumption of the pooled model. Second, cluster sizes may vary widely, and
the size model applies. The share $\mu$ of the common shocks in the noise can then be estimated, as in the scaled
version of Section~\ref{sec:assignment-tests}.

\subsection{Simulation design with many clusters per cohort}
\label{oa:sim-d1}

Unlike Appendix~\ref{app:testing}, this design gives every treated cohort
many clusters.

\emph{Design D1.} Take $T=20$ periods and eight treated cohorts of $10$ units
each, adopting in periods $3,5,\dots,17$, together with $10$ never-treated
units. Treatment is assigned to units, so each unit is a cluster ($J=90$,
$\nu_J=81$), and the two versions of the pooled-covariance test coincide.
There are six error types. In four of them the errors have standard deviation $2$:
\begin{itemize}[leftmargin=*,itemsep=1pt]
\item independent errors;
\item AR(1) errors with coefficient $0.5$;
\item AR(1) errors with coefficient $0.8$;
\item AR(1) errors with coefficient $0.5$ and $t(5)$ innovations.
\end{itemize}
In the other two, the standard deviations are $1$ and $3$ in alternate cohorts, and the errors are independent or AR(1) with coefficient $0.5$. All treated
cohorts share one effect path, so homogeneity holds. The relative periods
$e=0,\dots,7$ are reached by $8$, $8$, $8$, $8$, $7$, $7$, $6$ and $6$
cohorts. Homogeneity at all of them therefore imposes $q=50$ restrictions, and homogeneity at $e=3$ imposes $7$. The flat path of the last cohort imposes $3$.
Table~\ref{tab:sim-d1} reports rejection rates over $1{,}000$ replications,
for which the Monte Carlo standard error is $0.7$ points at $5\%$.

With ten units in each treated cohort, each cohort's
block of the cluster-robust covariance matrix rests on ten scores, whose
sum on the cohort's own cells is zero. The uncorrected matrix of the
$50$ restrictions is therefore poorly estimated. The clustered Wald test with CR1
rejects the true null in $98$ to $100\%$ of samples. CR2 and WCR remove most of this over-rejection. CR2 with the approximate Hotelling test,
whose degrees of freedom are $73.1$, $53.6$ and $18.0$ for the three
restrictions, rejects in $1.6$ to $5.2\%$ of samples when the treated cohorts share
one noise level, and in up to $13.4\%$ when they do not. WCR rejects in $3.3$ to $6.6\%$ of samples in every
design. The $F$ test is exact under independent errors, but its size changes with serial correlation, up to $25\%$ for the homogeneity restrictions and down
to $0.2\%$ for the flat path. The pooled-covariance test stays between
$4.6\%$ and $6.4\%$ whenever the clusters share one covariance matrix.
When the treated cohorts are heterogeneous in noise, it over-rejects, and its version with
cohort-specific matrices reduces the over-rejection to at most $7.8\%$.
With ten clusters in every treated cohort, the wild bootstrap is the
most reliable of these tests. The comparison with
Appendix~\ref{app:testing} shows that which test to use depends on the
number of clusters in each treated cohort, and not only on the total number of
clusters.

\begin{table}[htbp]
\centering
\caption{Design D1: rejection rates (\%) of nominal $5\%$ tests under a true null}
\label{tab:sim-d1}
\small
\begin{tabular}{@{}llrrrrrr@{}}
\toprule
& & & \multicolumn{3}{c}{Clustered by unit} & \multicolumn{2}{c}{Pooled covariance}\\
\cmidrule(lr){4-6}\cmidrule(l){7-8}
Errors & Restriction & $F$ & CR1 & CR2 & WCR & pooled & by cohort\\
\midrule
independent & homogeneity ($q=50$) & 5.6 & 98.7 & 2.0 & 4.5 & 5.4 & 1.7\\
 & equal at $e=3$ ($q=7$) & 5.0 & 11.1 & 5.2 & 5.4 & 4.9 & 4.8\\
 & last treated cohort flat ($q=3$) & 4.6 & 12.7 & 4.6 & 4.6 & 5.4 & 4.1\\
\addlinespace
AR(1), $0.5$ & homogeneity ($q=50$) & 12.7 & 98.4 & 2.3 & 4.6 & 6.4 & 2.2\\
 & equal at $e=3$ ($q=7$) & 10.7 & 11.0 & 4.4 & 5.5 & 4.6 & 4.4\\
 & last treated cohort flat ($q=3$) & 1.0 & 11.0 & 4.0 & 3.3 & 4.8 & 3.7\\
\addlinespace
AR(1), $0.8$ & homogeneity ($q=50$) & 24.6 & 98.6 & 2.1 & 5.2 & 5.5 & 2.0\\
 & equal at $e=3$ ($q=7$) & 22.6 & 13.0 & 5.2 & 4.9 & 6.4 & 5.0\\
 & last treated cohort flat ($q=3$) & 0.2 & 11.1 & 4.5 & 4.2 & 4.9 & 4.4\\
\addlinespace
AR(1), $0.5$, $t(5)$ & homogeneity ($q=50$) & 13.3 & 98.8 & 1.6 & 5.6 & 5.2 & 1.5\\
 & equal at $e=3$ ($q=7$) & 12.1 & 13.7 & 3.7 & 4.4 & 5.6 & 3.4\\
 & last treated cohort flat ($q=3$) & 2.4 & 11.3 & 4.7 & 5.3 & 4.8 & 3.8\\
\addlinespace
independent, sd $1$ or $3$ & homogeneity ($q=50$) & 8.8 & 99.7 & 13.4 & 5.9 & 15.1 & 7.8\\
 & equal at $e=3$ ($q=7$) & 6.3 & 12.9 & 4.9 & 5.5 & 7.1 & 4.8\\
 & last treated cohort flat ($q=3$) & 6.4 & 15.8 & 7.7 & 5.6 & 7.8 & 4.9\\
\addlinespace
AR(1), $0.5$, sd $1$ or $3$ & homogeneity ($q=50$) & 18.3 & 99.3 & 13.2 & 5.0 & 16.1 & 7.5\\
 & equal at $e=3$ ($q=7$) & 13.2 & 12.1 & 4.9 & 4.7 & 7.6 & 4.2\\
 & last treated cohort flat ($q=3$) & 2.6 & 18.0 & 8.9 & 6.6 & 9.3 & 5.6\\
\bottomrule
\end{tabular}
\par\vspace{4pt}
\begin{minipage}{0.92\textwidth}
\footnotesize\raggedright
\textit{Notes:} $F$: the exact test of
Proposition~\ref{prop:restriction-test}(ii). CR1, CR2 and WCR as in
Table~\ref{tab:sim-d3}, clustered by unit. ``Pooled'': the pooled-covariance
test, here equal to its size-weighted version. ``By cohort'': its version
with cohort-specific matrices. ``sd $1$ or $3$'': standard deviations of
$1$ and $3$ in alternate cohorts.
\par Source: \texttt{4\_assignment\_level\_tests.py}.
\end{minipage}
\end{table}

\subsection{Multiple testing across relative periods}
\label{oa:multiple}

The design has $T=15$ periods, a cohort $k$ of $10$ units treated
from $t=5$, a cohort $\ell$ of $20$ units treated from $t=10$, and $30$
never-treated units. The unit levels are drawn from $N(0,3^2)$, and the
errors from $N(0,2^2)$. The treatment effects are $\tau(g,g+e)=b_ge$ for $e\le5$ and
zero afterwards. Under homogeneity both slopes are $2$. The per-period
tests compare cohorts $k$ and $\ell$ at $e=0,\dots,5$.

With $1{,}000$ replications under homogeneity, each of the six per-period
tests at $5\%$ rejects in $6.1\%$ of replications on average, and at least
one of them rejects in $31.2\%$.\replication{12\_multiple\_testing\_fwer.py}
Each test concerns a single restriction, so the \citet{Sidak1967} bound is
$1-0.939^6\approx0.31$ at the realized size and $1-0.95^6\approx0.26$ at
the nominal one. The family-wise rate thus reflects the oversized individual
tests, not their dependence.

On independent replications of the same design, Bonferroni's correction
and Holm's step-down procedure have the same family-wise error rate under
the global null, $7.3\%$. Under the alternative in which cohort $\ell$'s slope
is $2.5$ and cohort $k$'s is $2$, both procedures have a family-wise
rejection rate of $65.5\%$. Holm's procedure rejects $17.5\%$ of the
individual tests, against $16.2\%$ for Bonferroni's
correction.\replication{13\_holm\_bh\_fdr.py}

\section{The running example in full}
\label{oa:running}

\subsection{Estimates and their conditional means}

This section reports every estimate of the running example, so that each
number in the paper can be traced to its source. Every estimate is linear
in the outcomes, so its conditional mean is the same estimator applied to
the noiseless outcomes
$c_i+f_t+\tau(G_i,t)$, on which the saturated regression returns
$\boldsymbol\tau$ exactly. Table~\ref{tab:run-means} lists both the
estimates and their conditional means. The conditional means are computed
in exact arithmetic.

\begin{table}[htbp]
\centering
\caption{Estimates in the running sample and their conditional means}
\label{tab:run-means}
\small
\begin{tabular}{@{}lll@{}}
\toprule
Estimator & Estimate & Conditional mean (exact)\\
\midrule
\multicolumn{3}{@{}l}{\emph{Cell estimates, ordered $(k,2),(k,3),(k,4),(\ell,3),(\ell,4)$}}\\
ETWFE $=$ BJS & $(3.5,\ 6.0,\ 11.2,\ 21.0,\ 30.6)$ & $(4,\ 8,\ 12,\ 22,\ 30)$\\
CALSA $=$ SUNAB & $(2.9,\ 5.7,\ 10.9,\ 21.6,\ 31.2)$ & $(4,\ 8,\ 12,\ 22,\ 30)$\\
lead of $\ell$ in period $1$ & $1.2$ & $0$\\
coarsen $\ell$ & $(3.5,\ 8.4,\ 8.8,\ 25.8,\ 25.8)$ & $(4,\ 10,\ 10,\ 26,\ 26)$\\
coarsen $k$ & $(6.28,\ 6.28,\ 6.28,\ 20.45,\ 27.45)$ & $(7.27,\ 7.27,\ 7.27,\ 20.82,\ 26.82)$\\
coarsen $k$ and $\ell$ & $(6.28,\ 6.28,\ 6.28,\ 23.95,\ 23.95)$ & $(7.27,\ 7.27,\ 7.27,\ 23.82,\ 23.82)$\\
\addlinespace
\multicolumn{3}{@{}l}{\emph{Restricted coefficients}}\\
event-study regression, $e=0,1,2$ & $(16.13,\ 18.62,\ 14.44)$ & $(16.40,\ 19.06,\ 15.28)$\\
RTWFE & $16.88$ & $17.20$\\
\addlinespace
\multicolumn{3}{@{}l}{\emph{Aggregates}}\\
event-study path $\theta_0,\theta_1,\theta_2$ & $(12.25,\ 18.30,\ 11.20)$ & $(13,\ 19,\ 12)$\\
step $\theta_2-\theta_1$: dynamics, composition & $5.2,\ -12.3$ & $4,\ -11$\\
cohort averages $\bar\tau_k,\bar\tau_\ell$ & $(6.90,\ 25.80)$ & $(8,\ 26)$\\
overall effects $\theta^O,\theta^S$ & $(16.35,\ 14.46)$ & $(17,\ 15.2)$\\
\bottomrule
\end{tabular}
\par\vspace{4pt}
\begin{minipage}{0.92\textwidth}
\footnotesize\raggedright
\textit{Notes:} The estimates are computed from the sample. The
conditional means and the weights below are exact, rounded to two and three
decimals. The rows of $I-A_HR_H$ for the event-study coefficients put the
weights $(0.530,-0.179,0,0.470,0.179)$ at $e=0$,
$(0.097,0.418,0,-0.097,0.582)$ at $e=1$ and
$(-0.164,-0.015,1,0.164,0.015)$ at $e=2$ on the five cells, and
RTWFE puts the weights $(0.4,0,0,0.3,0.3)$ on them.
\par Source: \texttt{1\_running\_example.py}.
\end{minipage}
\end{table}

\subsection{Aggregates}

Table~\ref{tab:running-agg} lists every aggregate of
Section~\ref{sec:running-agg}, together with its weights, its target, its
estimate and its standard error. Every aggregate puts nonnegative weights
on the cells, and its target is the same weighted average of the true
treatment effects.

\begin{table}[htbp]
\centering
\caption{Aggregates in the running example}
\label{tab:running-agg}
\small
\begin{tabular}{@{}llcc@{}}
\toprule
Aggregate & Weights $\omega'$ & Target $\omega'\boldsymbol\tau$ & Estimate $\omega'\hat{\boldsymbol\tau}$\\
 & (exact) & (exact) & \\
\midrule
\multicolumn{4}{@{}l}{\emph{Panel A. Event-study path}}\\
$\theta_0$ & $(0.5,0,0,0.5,0)$ & $13$ & $12.25$\\
 & & & $(0.61)$\\
$\theta_1$ & $(0,0.5,0,0,0.5)$ & $19$ & $18.30$\\
 & & & $(0.69)$\\
$\theta_2$ & $(0,0,1,0,0)$ & $12$ & $11.20$\\
 & & & $(0.96)$\\
\addlinespace
\multicolumn{4}{@{}l}{\emph{Panel B. Calendar periods}}\\
period $2$ & $(1,0,0,0,0)$ & $4$ & $3.50$\\
 & & & $(0.86)$\\
period $3$ & $(0,0.5,0,0.5,0)$ & $15$ & $13.50$\\
 & & & $(0.77)$\\
period $4$ & $(0,0,0.5,0,0.5)$ & $21$ & $20.90$\\
 & & & $(0.77)$\\
\addlinespace
\multicolumn{4}{@{}l}{\emph{Panel C. Cohort averages and overall effects}}\\
$\bar\tau_k$ & $(0.333,0.333,0.333,0,0)$ & $8$ & $6.90$\\
 & & & $(0.74)$\\
$\bar\tau_\ell$ & $(0,0,0,0.5,0.5)$ & $26$ & $25.80$\\
 & & & $(0.70)$\\
$\theta^O$ & $(0.167,0.167,0.167,0.25,0.25)$ & $17$ & $16.35$\\
 & & & $(0.58)$\\
$\theta^S$ & $(0.2,0.2,0.2,0.2,0.2)$ & $15.2$ & $14.46$\\
 & & & $(0.59)$\\
\bottomrule
\end{tabular}
\par\vspace{4pt}
\begin{minipage}{0.88\textwidth}
\footnotesize\raggedright
\textit{Notes:} Weights ordered as
$(\tau(k,2),\tau(k,3),\tau(k,4),\tau(\ell,3),\tau(\ell,4))$, applied to
$\hat{\boldsymbol\tau}=(3.5,6.0,11.2,21.0,30.6)'$ and to
$\boldsymbol\tau=(4,8,12,22,30)'$. Standard errors in parentheses:
$\big(\hat\sigma^2\,\omega'(X'MX)^{-1}\omega\big)^{1/2}$, with
$\hat\sigma^2=0.74$ on $19$ degrees of freedom. Weights and targets are
exact (non-terminating weights rounded to three decimals).
\par Source: \texttt{1\_running\_example.py}.
\end{minipage}
\end{table}

\subsection{Comparison groups}
\label{app:run-comparison}

This subsection shows, in the running example, how a failure of parallel
trends affects each class of Proposition~\ref{prop:two-classes}. The
untreated observations are those of every unit in period $1$, those of the units of
$\ell$ and $U$ in period $2$, and those of the units of $U$ alone in
periods $3$ and $4$.

Suppose that parallel trends fails for cohort $\ell$ in period $2$ only.
Each unit of $\ell$ has an untreated outcome in period $2$ that is $1$
above $c_i+f_2$. The saturated estimate then changes by $(X'MX)^{-1}X'M$
times this shift, which is
$\big(-\tfrac12,-\tfrac14,-\tfrac14,-\tfrac12,-\tfrac12\big)'$, so its
conditional mean becomes $(3.5,\ 7.75,\ 11.75,\ 21.5,\ 29.5)$. Every cell
moves, because the period-2 outcomes of cohort $\ell$ enter both the
comparison for cohort $k$ in period $2$ and the estimate of cohort
$\ell$'s unit effects. The CALSA estimates,
by contrast, keep the conditional means $(4,8,12)$ for cohort $k$, whose
comparison uses $U$ alone, and they move to $21$ and $29$ for cohort
$\ell$, whose base period is period $2$.

The violation thus moves every saturated estimate by part of its size and
cohort $\ell$'s CALSA estimates by all of it. Which comparison suffers less
depends on where parallel trends fails.

\end{document}